\pdfoutput=1
\documentclass[a4paper,onecolumn,10pt,unpublished]{quantumarticle}
\pdfoutput=1
\usepackage[T1]{fontenc}
\usepackage[utf8]{inputenc}
\usepackage{amsmath,amssymb,mathtools}
\usepackage{amsthm}
\usepackage{booktabs,array,tabularx}
\usepackage{microtype}
\usepackage[numbers,sort&compress]{natbib}
\usepackage{hyperref}
\hypersetup{colorlinks=true,linkcolor=blue,citecolor=blue,urlcolor=blue}

\usepackage{enumitem}
\usepackage{tikz}
\usetikzlibrary{arrows.meta,positioning}
\usepackage{float}
\newfloat{algorithm}{tbp}{loa}[section]
\floatname{algorithm}{Algorithm}

\newtheorem{theorem}{Theorem}[section]
\newtheorem{lemma}[theorem]{Lemma}
\newtheorem{proposition}[theorem]{Proposition}
\newtheorem{corollary}[theorem]{Corollary}
\theoremstyle{definition}
\newtheorem{definition}[theorem]{Definition}

\newtheorem{protocol}[theorem]{Protocol}
\theoremstyle{remark}
\newtheorem{remark}[theorem]{Remark}
\theoremstyle{plain}
\newtheorem{mainthm}{Theorem}

\newcommand{\F}{\mathbb F}
\newcommand{\Z}{\mathbb Z}
\newcommand{\R}{\mathbb R}
\newcommand{\cP}{\mathcal P}

\newcommand{\STAB}{\mathrm{STAB}}
\newcommand{\degnc}{\deg_{\mathrm{nc}}}

\begin{document}
\raggedbottom

% \title{What stabilizer entropy knows about the diagonal Clifford hierarchy}
\title{Identifying Diagonal Clifford-Hierarchy Levels
from Stabilizer R\'enyi Entropy}

\author{Hsueh-Hao Lu}
\email{hsuehhao-lu@g.ecc.u-tokyo.ac.jp}
\affiliation{Department of Applied Physics, Graduate School of Engineering, The University of Tokyo, Bunkyo-ku, Tokyo 113-8656, Japan}
\affiliation{RIKEN Center for Quantum Computing (RQC), Wako, Saitama 351-0198, Japan}

\author{En-Jui Kuo}
\email{kuoenjui@nycu.edu.tw}
\affiliation{Department of Electrophysics, National Yang Ming Chiao Tung University, Hsinchu, Taiwan, R.O.C.}

\begin{abstract}
Can stabilizer R\'enyi entropy reveal the Clifford-hierarchy
level of an unknown diagonal gate? We study this question
using known stabilizer probes, with one application of the
gate per output state and exact access to the resulting
entropy. For every fixed stabilizer probe on at least four qubits,
we show that diagonal gates at different hierarchy levels
can produce outputs with identical global Pauli moments
of every integer order. Varying the probe changes the
answer: the second stabilizer R\'enyi entropies of uniform
superpositions over affine lines, planes, and cubes,
recorded together with their supports, determine every
non-Clifford hierarchy level exactly. Levels at most two
remain indistinguishable. These probes also determine
all stabilizer-input second-entropy responses for arbitrary
diagonal unitaries, and support dimension three is
necessary in general.

We further give an adaptive randomized identification
algorithm that requires no prior bound on the hierarchy
level. Its query complexity is linear in the number of
qubits at fixed level and error tolerance, with a doubly
exponential dependence on the level. Finally, in a richer
observation model that retains individual Pauli expectation
values, we express higher Gowers norms through signed
Pauli correlations and obtain two-sided hierarchy criteria
for full-support stabilizer probes. The identification
guarantees concern exact responses; efficient classical
decoding and finite-shot guarantees without an additional
precision bound remain open.
\end{abstract}

\maketitle

\begingroup
\hypersetup{linkcolor=black}
\tableofcontents
\endgroup

% ===========================================================================
\section{Introduction}
\label{sec:introduction}
% ===========================================================================
The Clifford hierarchy and quantum magic describe two
aspects of non-Clifford quantum computation.
The hierarchy organizes gates into discrete levels
according to their conjugation action on Pauli operators,
a structure motivated by gate teleportation
~\cite{Gottesman1999}.
Magic quantifies the nonstabilizer resources carried by
quantum states, including the resource states used to
implement non-Clifford gates
~\cite{BravyiKitaev2005,Veitch2014,LiuWinter2022ManyBodyMagic}.
Their connection raises a natural question:
does a gate at a higher hierarchy level produce more
magic?
A hierarchy level is an algebraic property of a gate,
whereas the magic of its output depends on both the gate
and the input. Understanding their relationship therefore
requires specifying which inputs are used and which
notion of magic is observed.

Different measures of magic offer different ways to
investigate this relationship.
The robustness of magic quantifies a state's
nonstabilizerness through an optimization over stabilizer
decompositions and has an operational interpretation
in classical simulation
~\cite{HowardCampbell2017}.
Evaluating this optimization becomes demanding as the
number of qubits grows.
Stabilizer R\'enyi entropies instead quantify magic
through moments of Pauli expectation values
\cite{Leone2022,HaugPiroli2023Monotones}.
They avoid the optimization over stabilizer decompositions,
and their underlying moments can be estimated using
randomized measurements or Bell-measurement protocols
~\cite{OlivieroEtAl2022MeasureMagic,HaugLeeKim2024}.
This makes them natural observables for studying the
magic generated by an unknown operation.
However, their accessibility does not establish whether
they retain the discrete hierarchy level of that operation.

We study this question for diagonal gates in the Clifford
hierarchy, whose levels are characterized by the degree
and dyadic precision of their phase polynomials
\cite{Cui2017,RengaswamyCalderbankPfister2019}.
Even in this setting, higher level need not mean greater
output magic.
The single-qubit gate
$U_m=\operatorname{diag}(1,e^{2\pi i/2^m})$
has intrinsic level $m$, yet $U_m|+\rangle$ approaches
the stabilizer state $|+\rangle$ as $m$ increases,
and its second stabilizer R\'enyi entropy tends to zero.
Thus the magnitude of the magic does not order
hierarchy levels.
This still leaves open a different possibility:
although one output magic value need not indicate the level,
its dependence on a controlled choice of input may
retain enough information to identify it.
We therefore ask:
\begin{center}
\emph{Can the intrinsic Clifford-hierarchy level of an unknown
diagonal gate be identified from the second stabilizer R\'enyi
entropies of its outputs on chosen stabilizer inputs?}
\end{center}

A connection with higher-order Fourier analysis provides
a route to studying this question~\cite{Labib2022,BuGuJaffe2025}.
The second stabilizer R\'enyi entropy of a pure state
is determined by the Gowers $U^3$ norm of its normalized
wavefunction
~\cite{ArunachalamDutt2025,TarabungaEtAl2025}.
Gowers norms measure higher-order correlations that
detect polynomial structure~\cite{Gowers2001Szemeredi,GreenTao2008U3,TaoZiegler2012}. For a diagonal gate acting on a uniform superposition
over an affine subspace, the output wavefunction records
the gate's phase restricted to that subspace.
The entropy response therefore gives access to averaged
phase correlations on a chosen support.
This connects the observable in our model to the
polynomial structure underlying the diagonal Clifford
hierarchy.

In this work, we treat the gate as a black box: in each query we
prepare a known stabilizer state as a probe, apply the unknown
diagonal gate exactly once, and read out a single number, the second
stabilizer R\'enyi entropy of the output
(Fig.~\ref{fig:observation-model}). 

For every fixed stabilizer probe on at least four qubits,
even the complete collection of global Pauli moments can
fail to distinguish gates at different hierarchy levels
(Theorem~\ref{thm:main-results-fixed-probe}).
Allowing the probe to vary changes the answer.
The second stabilizer R\'enyi entropies of uniform
superpositions over affine lines, planes, and cubes,
recorded together with their supports, determine every
non-Clifford level exactly
(Theorem~\ref{thm:main-results-identification}).
The Clifford levels remain indistinguishable.

We further give an adaptive randomized procedure that
identifies the level without a prior upper bound.
At fixed level and error tolerance, its number of exact
response queries is linear in the number of qubits
(Theorem~\ref{thm:main-results-randomized}).
These results show that hierarchy information can be
recovered from the dependence of a scalar response on
the chosen input. We next specify the observation model
and state the main results.

\subsection{Model Description}
\label{subsec:intro-model}

We consider the finite Clifford hierarchy and treat the unknown
operation as a black box. The black box is promised to be an
$n$-qubit diagonal unitary which has the form
\begin{equation}
    U_\theta
    =\sum_{b\in\mathbb F_2^n}
       e^{2\pi i\theta(b)}|b\rangle\langle b|,
    \qquad
    \theta:\mathbb F_2^n\longrightarrow\mathbb R/\mathbb Z,
    \label{eq:main-results-diagonal-gate}
\end{equation}
where the phase function is unknown.
For hierarchy identification, we promise that $U_\theta$ belongs
to some finite level of the diagonal Clifford hierarchy. Its
intrinsic level $k(U_\theta)$, the smallest level that contains it,
is unknown. No circuit description, access to the phase values $\theta(b)$,
or upper bound on the hierarchy level is supplied.

In each query, we can only prepare a known stabilizer state
$|\psi\rangle$, called the probe state, apply $U_\theta$ to it once,
and obtain the exact second stabilizer R\'enyi entropy of
$U_\theta|\psi\rangle$. We record it through the moment $F_2$,
\begin{equation}
    |\psi\rangle
    \ \xrightarrow{\ U_\theta\ }\
    U_\theta|\psi\rangle
    \ \longmapsto\
    F_2(U_\theta|\psi\rangle),
    \qquad
    F_2(\varphi)
    :=\sum_{P\in\mathcal P_n}
       |\langle\varphi|P|\varphi\rangle|^4,
    \label{eq:main-results-response-model}
\end{equation}
where $\mathcal P_n=\{I,X,Y,Z\}^{\otimes n}$ is the set of $n$-qubit
Pauli operators. Thus $F_2(\varphi)$ is the fourth-power sum of the
Pauli expectation values of $\varphi$; we refer to it as the
\emph{$F_2$ moment}. The entropy is $M_2=n-\log_2F_2$, so the two carry
the same information. In this paper, we call the value
$F_2(U_\theta|\psi\rangle)$ the \emph{response} to the probe
$|\psi\rangle$, and we record each query as the labelled pair
$(|\psi\rangle,F_2(U_\theta|\psi\rangle))$. The table of all such
pairs is the \emph{response data}. 
Our task is to determine the intrinsic level whenever
$k(U_\theta)\geq3$, while treating all gates with
$k(U_\theta)\leq2$ as a single class.
This distinction is unavoidable because every diagonal
Clifford gate gives the same response on every stabilizer
probe.

The algorithm may choose each stabilizer probe adaptively
using the responses to earlier queries.
Access to the unknown gate is restricted to preparing
outputs of the form $U_\theta|\psi\rangle$, with one
application of $U_\theta$ per prepared output.
We do not allow inverse or controlled access, repeated
applications to the same state, or coherent reuse of an
output in a subsequent query.

\begin{figure}[t]
\centering
\begin{tikzpicture}[>=Latex,
  box/.style={draw, rounded corners=2pt, minimum height=10mm, minimum width=24mm,
              align=center, font=\small, inner sep=4pt},
  lab/.style={font=\footnotesize, align=center}]
\node[box] (probe) {known stabilizer probe\\ $|A\rangle$, $A\subseteq\mathbb F_2^n$ affine};
\node[box, right=8mm of probe, fill=black!8, thick] (gate) {unknown diagonal gate\\ $U_\theta$, one use};
\node[box, right=8mm of gate] (meas) {scalar readout\\ $F_2(U_\theta|A\rangle)$};
\node[box, right=8mm of meas] (data) {labelled datum\\ $\bigl(A,\,R_U(A)\bigr)$};
\draw[->, thick] (probe) -- (gate);
\draw[->, thick] (gate) -- (meas);
\draw[->, thick] (meas) -- (data);
\node[lab, below=3mm of gate, text width=46mm] (excl)
  {not available: $U_\theta^\dagger$, powers $U_\theta^{\,p}$,
   controlled-$U_\theta$, coherent reuse, circuit or phase values};
\draw[->, dashed] (data.north) -- ++(0,6mm) -| (probe.north)
  node[lab, pos=0.25, above] {adaptive choice of the next probe};
\end{tikzpicture}
\caption{The single-query observation model. Each query applies the
unknown gate once to a known pure stabilizer probe and returns one exact
Clifford-invariant scalar, the $F_2$ moment (equivalently the
second stabilizer R\'enyi entropy). The probe label is retained; the
individual Pauli expectations are not. Queries are counted, not measurement shots.}
\label{fig:observation-model}
\end{figure}
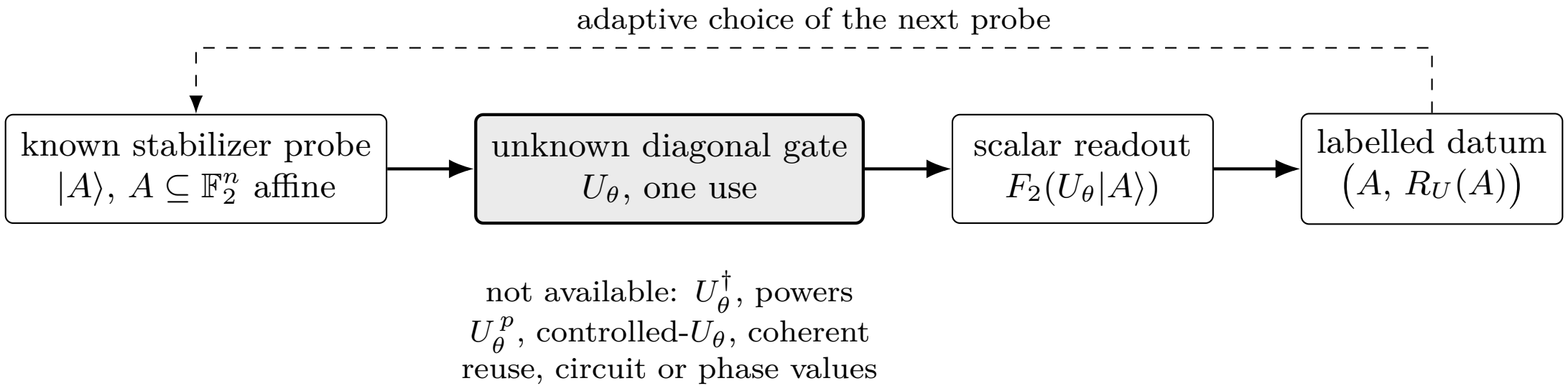

One query returns the exact response associated with
one chosen probe. This idealization separates the
information available to the algorithm from the physical
cost of obtaining it. Estimating a response generally
requires many independently prepared outputs, each using
one application of $U_\theta$; our query bound does not
count these copies.
\footnote{%
The $F_2$ moment admits a representation as the
expectation value of a four-copy observable~\cite{Leone2022}.
Its experimental estimation requires repeated state
preparation; the measurement scheme and number of copies
depend on the estimator and desired accuracy.
See Refs.~\cite{OlivieroEtAl2022MeasureMagic,HaugLeeKim2024}
for estimation protocols.
Our query bound counts exact response requests and does
not bound this experimental cost.}
Figure~\ref{fig:observation-model} summarizes the observation model.
The precise model is specified formally in
Sec.~\ref{subsec:single-use-model}.

Our observation model is motivated by both fault-tolerant
quantum computation and restricted quantum-information
protocols. In fault-tolerant settings, stabilizer states
are comparatively inexpensive to prepare, whereas
non-Clifford gates generally require additional resources~\cite{BravyiKitaev2005,BeverlandEtAl2020LowerBounds}.
This motivates identifying an unknown gate's hierarchy
level using only one forward application per stabilizer
probe. The setting also admits a communication-inspired
interpretation: Alice prepares a stabilizer probe, Bob
applies the unknown gate once and returns the output,
and Alice estimates its scalar response.
This interface provides access to output states without
requiring coherent control of Bob's operation.
Quantum communication experiments provide a related
motivation for studying restricted interfaces between
state preparation, processing, and measurement
~\cite{kretschmer2025demonstrating}.

We distinguish two restrictions in this model.
First, access is forward-only: the user is not supplied
with $U_\theta^\dagger$.
The role of inverse access in quantum query complexity
~\cite{TangWright2025Inverses} motivates treating this
restriction explicitly.
Second, each output is prepared using a single application
of $U_\theta$ to a known stabilizer input.
Repeated applications to the same state would give access
to powers of the gate and hence to a different family of
responses. We instead ask how much can be learned by
varying the input while keeping this preparation procedure
fixed. Multiple independently prepared outputs may be
used to estimate each response.

\subsection{Main Results}
\label{subsec:models-main-results}
We state the main results using uniform stabilizer probes
on affine subspaces.
For every nonempty affine subspace
$A\subseteq\mathbb F_2^n$, define
\begin{equation}
    |A\rangle
    :=|A|^{-1/2}\sum_{b\in A}|b\rangle,
    \qquad
    R_U(A):=F_2(U|A\rangle).
    \label{eq:main-results-affine-response}
\end{equation}
Here and throughout, an \emph{affine subspace of dimension $q$} is a coset
$A=a+V$ of a $q$-dimensional linear subspace $V\le\mathbb F_2^n$ (a
$q$-dimensional affine subspace in the language of finite geometry); lines, planes, and cubes are
the cases $q=1,2,3$. The state $|A\rangle$ is the uniform superposition over
$A$, and we call it the \emph{probe state on $A$}. Write
\begin{equation}
    \mathcal O_{\le3}(U)
    :=\bigl(R_U(A)\bigr)_{
       A\ \mathrm{affine},\
       1\le\dim A\le\min\{3,n\}},
    \qquad
    \lambda(U):=
    \begin{cases}
        \textnormal{``$k\le2$''}, & k(U)\le2,\\
        k(U), & k(U)\ge3.
    \end{cases}
    \label{eq:main-results-data-and-target}
\end{equation}
Thus $\mathcal O_{\le3}(U)$ is the list of examples $(A,R_U(A))$ over all
affine subspaces of dimension one, two, and three; we call it the
\emph{response data} of $U$. The label $A$ is part of each example. The boundary class in
$\lambda$ is unavoidable: every diagonal Clifford maps every
stabilizer input to a stabilizer state and hence gives the same
maximal response $F_2=2^n$.

For an integer $\alpha\ge2$, define the global Pauli moment~\cite{Leone2022}
\begin{equation}
F_\alpha(\psi)
  =\sum_{P\in\mathcal P_n}
    |\langle\psi|P|\psi\rangle|^{2\alpha}.
\label{eq:intro-global-pauli-moments}
\end{equation}
We first show that even knowing all these moments cannot
compensate for fixing a single probe.

\begin{mainthm}[Fixed-probe obstruction, informal]
\label{thm:main-results-fixed-probe}
For $n\ge4$ and every fixed pure stabilizer state $|\psi\rangle$,
there exist diagonal gates $U,V$ at distinct finite hierarchy
levels such that
\begin{equation}
    k(U)\ne k(V),
    \qquad
    F_\alpha(U|\psi\rangle)
    =F_\alpha(V|\psi\rangle)
    \quad\text{for every integer }\alpha\ge2.
    \label{eq:main-results-fixed-probe-collision}
\end{equation}
The gates can be chosen so that all nonzero nonconstant reduced
phase coefficients have denominator four.
\end{mainthm}

The formal statement is
\textbf{Theorem~\ref{thm:fixed-probe-no-go}}, proved in
Sec.~\ref{subsec:scalar-no-go}.
The proof separates two obstructions: a support that is a proper affine subspace can hide part of the phase, while global aggregation can erase
distinguishing Pauli-label information even for a full-support
probe.

Allowing the probe to vary changes the available information.
Our next result identifies a complete family of small-support
probes for the scalar $F_2$ response.

\begin{mainthm}[Three-dimensional probe completeness, informal]
\label{thm:main-results-completeness}
For arbitrary diagonal unitaries $U,V$, without a dyadic or
hierarchy promise,
\begin{equation}
    \begin{aligned}
    \mathcal O_{\le3}(U)=\mathcal O_{\le3}(V)
    \quad\Longleftrightarrow\quad&
    F_2(U|\psi\rangle)=F_2(V|\psi\rangle)
    &\text{for every }|\psi\rangle\in\mathrm{STAB}_n.
    \end{aligned}
    \label{eq:main-results-completeness}
\end{equation}
Moreover, support dimension three is necessary in general:
for $n\ge4$, there are gates at levels three and four whose
responses agree on every pure stabilizer probe of support
dimension at most two.
\end{mainthm}

The formal results are
\textbf{Theorem~\ref{thm:affine-three-skeleton},
Corollary~\ref{cor:all-stabilizer-three-skeleton}, and
Proposition~\ref{prop:affine-dimension-sharpness}}, proved in
Sec.~\ref{sec:affine-probes}.
The argument decomposes each affine $U^3$ response according to
the affine hull of its contributing tuples, whose dimension is
at most three. Affine incidence inversion reconstructs larger
supports, and
Proposition~\ref{prop:stabilizer-phase-reduction} reduces a
general pure stabilizer preparation to its uniform support~\cite{Stanley2011EC}.
The necessity statement concerns support dimension, rather than
the number of queries.

Completeness alone does not imply hierarchy identification.
The central inverse theorem requires additional rigidity of
finite-precision phases.

\begin{mainthm}[Hierarchy identification, informal]
\label{thm:main-results-identification}
For diagonal gates $U,V$ belonging to finite levels of the
Clifford hierarchy,
\begin{equation}
    \mathcal O_{\le3}(U)=\mathcal O_{\le3}(V)
    \quad\Longrightarrow\quad
    \lambda(U)=\lambda(V).
    \label{eq:main-results-identification}
\end{equation}
Consequently, labelled scalar responses on affine lines, planes,
and cubes determine every intrinsic non-Clifford level exactly.
Levels $k\le2$ remain one indistinguishable boundary class.
\end{mainthm}

The formal statement is
\textbf{Theorem~\ref{thm:affine-hierarchy-identifiability}},
proved in Sec.~\ref{sec:affine-identifiability}.
The proof proceeds through line reconstruction
(Lemma~\ref{lem:line-response-reconstruction}), plane compatibility
(Lemma~\ref{lem:plane-transfer} and
Proposition~\ref{prop:plane-degree-bound}), and carry-aware cube
rigidity (Proposition~\ref{prop:cube-rigidity} and
Theorem~\ref{thm:cube-separation}).
These steps rule out identical response data for gates at
different non-Clifford levels. They need not reconstruct the gate itself:
distinct gates can share the same response data and hierarchy
label.

The complete affine family is sufficient for identification,
but measuring every member is unnecessary. We next give an
adaptive procedure with a query count linear in $n$ at each
fixed intrinsic level.

\begin{mainthm}[Randomized identification without a level cap, informal]
\label{thm:main-results-randomized}
Let $U$ be an $n$-qubit finite-precision diagonal gate with unknown
intrinsic level $K=k(U)$. For every $0<\varepsilon<1$, an adaptive
randomized procedure using only single queries with exact $F_2$ readout outputs $\widehat\lambda$ satisfying
\begin{equation}
    \Pr[\widehat\lambda=\lambda(U)]\ge1-\varepsilon.
    \label{eq:main-results-randomized-success}
\end{equation}
No upper bound on $K$ is required. For $K\ge4$, the number of queries obeys
\begin{equation}
    Q(n,K,\varepsilon)
    \le Cn\bigl(K+\ln(2/\varepsilon)\bigr)\,
          2^{\,2^{K-1}},
    \label{eq:main-results-randomized-complexity}
\end{equation}
where $C$ is an absolute constant. For $K=3$, the count is
$O(n\log(2/\varepsilon))$; for $K\le2$, one query suffices.
\end{mainthm}

The formal statement is
\textbf{Theorem~\ref{thm:cap-free-randomized-identification}}.
Protocol~\ref{prot:cap-free-hierarchy} and its proof appear in
Sec.~\ref{sec:efficient-protocol}, using the one-sided tests of
Proposition~\ref{prop:protocol-one-sided-test}.
The bound has doubly exponential dependence on $K$. It counts
queries and does not establish polynomial
classical running time, finite-shot sample complexity, or
noise-robust hierarchy separation.

Finally, we retain labelled higher-order Pauli correlations.
This richer observation model gives a complementary analytic
criterion for hierarchy membership.

\begin{mainthm}[Signed Pauli--Gowers correlations, informal]
\label{thm:main-results-gowers}
For every normalized pure state $|\varphi\rangle$ and integer
$s\ge2$, an explicit signed correlation $\mathcal W_s$ of its
Hermitian Pauli expectations satisfies
\begin{equation}
    \mathcal W_s(\varphi)
    =\|f_\varphi\|_{U^{s+1}}^{\,2^{s+1}},
    \qquad
    f_\varphi(b):=2^{n/2}\langle b|\varphi\rangle.
    \label{eq:main-results-signed-gowers}
\end{equation}
At $s=2$, this reduces to
$\mathcal W_2(\varphi)=2^{-n}F_2(\varphi)$.

For a finite-level diagonal gate $U$ acting on a full-support
stabilizer probe, the associated phase-corrected correlations $\check{\mathcal G}_{s,x}$, one for each Pauli $X$-label $x$, satisfy, for every $s\ge2$,
\begin{equation}
    \check{\mathcal G}_{s,x}=1
    \quad\text{for all }x\in\mathbb F_2^n
    \quad\Longleftrightarrow\quad
    k(U)\le s.
    \label{eq:main-results-gowers-threshold}
\end{equation}
For a general stabilizer probe, a non-saturating accessible label $x$ still certifies $k(U)>s$.
\end{mainthm}

The formal identities are
\textbf{Theorems~\ref{thm:general-signed-pauli-gowers}
and~\ref{thm:pauli-response-gowers}}.
The hierarchy consequences are
\textbf{Theorems~\ref{thm:gowers-hierarchy-witness}
and~\ref{thm:full-support-gowers}}.
Their derivations and appendix proof pointers appear in
Sec.~\ref{sec:stabilizer-gowers}.
These correlations use information beyond the scalar-response
model of Eq.~\eqref{eq:main-results-response-model}.
For a probe without full support, saturation need not upper-bound
the intrinsic level, because restricting the phase can remove
its higher-level components.

\subsection{Relation to prior work}
\label{subsec:intro-prior-work}

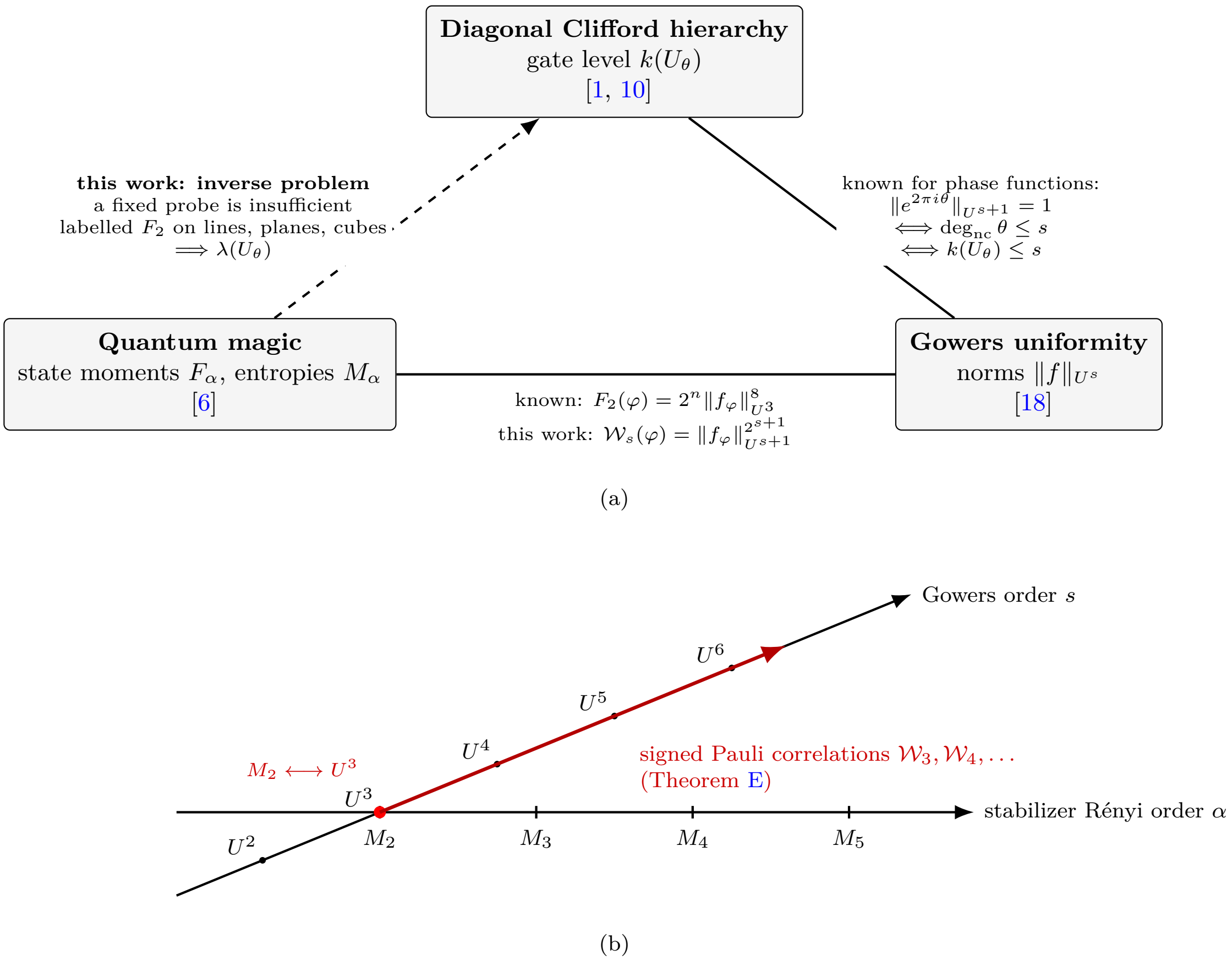
\begin{figure}[t]
\centering
\begin{tikzpicture}[
  >=Latex, font=\small, scale=0.94, transform shape,
  vert/.style={draw, rounded corners=2pt,
    align=center, inner sep=5pt, fill=black!4},
  elab/.style={font=\scriptsize,
    align=center, fill=white, inner sep=2pt}
]
% (a) Known connections and the inverse problem
\begin{scope}
\node[vert] (H) at (0,4.0)
  {\textbf{Diagonal Clifford hierarchy}\\
   gate level $k(U_\theta)$\\
   ~\cite{Gottesman1999,Cui2017}};
\node[vert] (M) at (-5.3,0)
  {\textbf{Quantum magic}\\
   state moments $F_\alpha$, entropies $M_\alpha$\\
   ~\cite{Leone2022}};
\node[vert] (G) at (5.3,0)
  {\textbf{Gowers uniformity}\\
   norms $\|f\|_{U^s}$\\
   ~\cite{TaoZiegler2012}};

\draw[thick] (M) -- (G)
  node[elab,midway,below=3pt]
  {known: $F_2(\varphi)=2^n\|f_\varphi\|_{U^3}^{8}$\\
   this work: $\mathcal W_s(\varphi)
      =\|f_\varphi\|_{U^{s+1}}^{2^{s+1}}$};

\draw[thick] (G) -- (H)
  node[elab,midway,right=5pt]
  {known for phase functions:\\
   $\|e^{2\pi i\theta}\|_{U^{s+1}}=1$\\
   $\Longleftrightarrow\deg_{\rm nc}\theta\le s$\\
   $\Longleftrightarrow k(U_\theta)\le s$};

\draw[thick,dashed,->] (M) -- (H)
  node[elab,midway,left=5pt]
  {\textbf{this work: inverse problem}\\
   a fixed probe is insufficient\\
   labelled $F_2$ on lines, planes, cubes\\
   $\Longrightarrow\lambda(U_\theta)$};

\node[font=\footnotesize] at (0,-1.6) {(a)};
\end{scope}

% (b) Order correspondence and higher-order extension
\begin{scope}[yshift=-5.6cm]
\draw[thick,->] (-5.6,0) -- (4.6,0)
  node[right,font=\footnotesize]
  {stabilizer R\'enyi order $\alpha$};

\foreach \x/\l in {
  -3/{$M_2$},-1/{$M_3$},1/{$M_4$},3/{$M_5$}
} {
  \draw[thick] (\x,-0.08) -- (\x,0.08);
  \node[below,font=\footnotesize] at (\x,-0.1) {\l};
}

\draw[thick,->] (-5.6,-1.066) -- (3.8,2.788)
  node[right,font=\footnotesize] {Gowers order $s$};

\foreach \x/\l in {
  -4.5/{$U^2$},-1.5/{$U^4$},
  0/{$U^5$},1.5/{$U^6$}
} {
  \pgfmathsetmacro{\y}{0.41*(\x+3)}
  \fill (\x,\y) circle (1.2pt);
  \node[above left=-2pt,font=\footnotesize]
    at (\x,\y) {\l};
}

\fill[red] (-3,0) circle (2.2pt);
\node[font=\footnotesize,above left=-2pt]
  at (-3,0) {$U^3$};

\node[elab,text=red!80!black,anchor=south east]
  at (-3.2,0.35)
  {$M_2\longleftrightarrow U^3$};

\draw[very thick,red!70!black,->]
  (-3,0) -- (2.2,2.132);

\node[font=\footnotesize,text=red!80!black,
      align=left,anchor=west] at (0.2,0.55)
  {signed Pauli correlations
   $\mathcal W_3,\mathcal W_4,\ldots$\\
   (Theorem~\ref{thm:main-results-gowers})};

\node[font=\footnotesize] at (0,-1.7) {(b)};
\end{scope}
\end{tikzpicture}

\caption{
(a) Connections among quantum magic, Gowers
uniformity, and the diagonal Clifford hierarchy.
The relation
$F_2(\varphi)=2^n\|f_\varphi\|_{U^3}^{8}$
has been noted in previous work
~\cite{ArunachalamDutt2025,TarabungaEtAl2025}.
Gowers saturation characterizes nonclassical
polynomial degree, which determines the level
of a finite-level diagonal gate.
Our work addresses the inverse connection:
whether the hierarchy level can be recovered
from stabilizer-entropy responses.
We show that a fixed stabilizer probe is
insufficient in general, whereas labelled
$F_2$ responses on affine lines, planes,
and cubes determine the non-Clifford level.
(b) The relation
$M_2(\varphi)=-8\log_2\|f_\varphi\|_{U^3}$
connects the second stabilizer R\'enyi entropy
to the third-order Gowers norm.
Our signed Pauli correlations extend this
correspondence to higher Gowers orders,
rather than higher global R\'enyi orders.
}
\label{fig:triangle}

\end{figure}

Figure~\ref{fig:triangle}(a) places our inverse problem at the
intersection of the diagonal Clifford hierarchy, quantum magic,
and Gowers uniformity. The intrinsic level of a diagonal gate
can be characterized through the degrees and dyadic precisions
of its phase polynomial~\cite{Cui2017}, whereas stabilizer
R\'enyi entropies quantify state magic through global Pauli
moments~\cite{Leone2022,LeoneBittel2024}.
The relation
$F_2(\varphi)=2^n\|f_\varphi\|_{U^3}^{8}$
was previously noted in
Refs.~\cite{ArunachalamDutt2025,TarabungaEtAl2025},
linking the $F_2$ moment to third-order Gowers
uniformity. Gowers saturation also characterizes
nonclassical polynomial degree~\cite{TaoZiegler2012},
while quantum higher-order Fourier analysis provides
operator-level characterizations of hierarchy
membership~\cite{BuGuJaffe2025}.

These connections motivate a different, inverse question:
which hierarchy information remains when each output state
is reduced to a single scalar magic statistic?
The scalar response of one fixed stabilizer probe can fail to
distinguish hierarchy levels, even if all its global Pauli
moments are retained. In contrast, labelled $F_2$ responses
on varying affine lines, planes, and cubes identify every
non-Clifford level under the finite-level diagonal promise.
Figure~\ref{fig:triangle}(b) illustrates a complementary
extension to higher Gowers orders using signed, labelled
Pauli correlations. These correlations belong to a richer
observation model and are not part of the scalar-response
identification protocol.

Related learning and testing protocols differ in both their
objectives and the quantum data they use.
Arunachalam et al.\ reconstruct phase polynomials from
measurements on copies of phase states, with specified degree
information~\cite{ArunachalamBravyiDuttYoder2022}.
Hinsche et al.\ test Clifford membership or proximity using
Bell-state measurements or measurements on random stabilizer
inputs~\cite{Hinsche2025CliffordTesting}.
Bao et al.\ test proximity to the third hierarchy level using
operator-uniformity estimates with $U$, $U^\dagger$, and
Pauli-derivative circuits~\cite{BaoEtAl2026}.
Table~\ref{tab:prior-work-comparison} compares the respective
promises, allowed operations, recorded data, and resource counts.

\begin{table}[t]
\centering
\footnotesize
\setlength{\tabcolsep}{3.5pt}
\renewcommand{\arraystretch}{1.15}
\begin{tabularx}{\linewidth}{@{}
  >{\raggedright\arraybackslash}p{0.15\linewidth}
  >{\hsize=0.95\hsize\linewidth=\hsize\raggedright\arraybackslash}X
  >{\hsize=1.15\hsize\linewidth=\hsize\raggedright\arraybackslash}X
  >{\hsize=0.80\hsize\linewidth=\hsize\raggedright\arraybackslash}X
  >{\hsize=1.10\hsize\linewidth=\hsize\raggedright\arraybackslash}X@{}}
\toprule
Protocol &
Unknown object and promise &
Access and measurements used &
Classical data used &
Goal and resource count \\
\midrule
Arunachalam et al.\ \cite{ArunachalamBravyiDuttYoder2022}\newline(binary, local) &
Binary phase state; supplied degree bound $d$ &
Identical state copies; $X$ measurement on one qubit and $Z$ measurements on the others &
Random partial-derivative samples $(y,\Delta_i f(y))$ &
Recover $f$ modulo a constant; $\Theta(n^d)$ copies \\
\addlinespace
Arunachalam et al.\ \cite{ArunachalamBravyiDuttYoder2022}\newline(binary, collective) &
Same binary phase-state family &
Joint pretty-good measurement on multiple copies &
Candidate polynomial label &
Recover $f$ modulo a constant; $\Theta(n^{d-1})$ copies \\
\addlinespace
Arunachalam et al.\ \cite{ArunachalamBravyiDuttYoder2022}\newline(generalized) &
$q$th-root phase state; supplied degree bound $d$ and even modulus $q$ &
Copies; $Z$ measurements and randomized single-qubit phase-basis measurements &
Derivative-exclusion constraints &
Recover $f$ modulo a constant; $O(2^d q^3 n^d\log q)$ copies \\
\addlinespace
Hinsche et al.\ \cite{Hinsche2025CliffordTesting}\newline(four-query) &
General unitary $U$; Clifford-membership or Clifford-fidelity testing &
Two preparations of $(U\otimes U)|\Phi_x\rangle$ for a random Bell label $x$; Bell measurements &
Two Bell labels and their equality indicator &
Clifford test: four calls to $U$ per trial; tolerant extension \\
\addlinespace
Hinsche et al.\ \cite{Hinsche2025CliffordTesting}\newline(single-copy) &
General unitary $U$; Clifford versus $\eta$-far promise &
Random stabilizer inputs; one $U$ per output; individual measurements in random stabilizer bases &
Outcome strings and linear-dependence statistics &
Clifford test using $\widetilde O(n/\eta^3)$ calls to $U$ \\
\addlinespace
Bao et al.$^{\dagger}$\ \cite{BaoEtAl2026}\newline(third-level) &
General unitary $U$; near/far $\mathcal C_3$ fidelity promise &
$U$, $U^\dagger$, random Weyl operators, nested derivative circuits, and swap testing; coherent amplitude estimation &
Estimate of $\lVert U\rVert_{\mathrm P^4}^{16}$ &
Tolerant $\mathcal C_3$ test: $O(\eta^{-2})$ queries by sampling, or $O(\eta^{-1})$ with amplitude estimation \\
\midrule
\textbf{This work} &
Finite-level diagonal gate;
unknown intrinsic level $K$
&
Adaptively chosen known stabilizer probes; one forward $U$ per output &
Probes and response pairs $(|\psi\rangle,F_2(U|\psi\rangle))$ &
Identify $K\ge3$ or the class $K\le2$;
randomized, success $\ge1-\varepsilon$;
$Q=2^{O(2^K)}\,n\log(2/\varepsilon)$ exact-response queries \\

\bottomrule
\end{tabularx}
\par\smallskip
\begin{minipage}{\linewidth}

\footnotesize
$^{\dagger}$Every third and fourth-level gate has the generalized semi-Clifford form
$C_1\Pi DC_2$ with $C_1,C_2$ Clifford, $\Pi$ a permutation, and $D$
diagonal~\cite{BeigiShor2008, MarcusSubramanianDallAgnol2026}. When the permutation factor is trivial and
the Clifford factors are known, our observation model sees exactly the
diagonal factor $D$ (Remark~\ref{rem:semi-clifford-reduction}), so this
case is covered by our results. The form $C_1DC_2$ does not hold for all
third and fourth-level gates~\cite{HeRobitailleTan2024}.
\end{minipage}

\caption{Comparison by protocol and observation model.
Prior-work costs count state copies or calls to the
unitary oracle; our randomized protocol counts
exact-$F_2$ response-oracle queries.
For our protocol, the shown bound applies to
$K\ge3$; the class $K\le2$ requires one query.
These are different resource units: the table
does not compare physical sample complexity
or classical running time.}
\label{tab:prior-work-comparison}
\end{table}

Our protocol differs in both the target and the information
retained. Rather than reconstructing a phase polynomial or
testing proximity to a prescribed hierarchy level, we identify
the unknown intrinsic level $K\ge3$, or report the class
$K\le2$, without a supplied upper bound on $K$.
Each query uses a chosen stabilizer probe and retains only its
label and the exact scalar response $F_2$.
In particular, the procedure requires neither $U^\dagger$ nor
the coherent operator-level derivative circuits used in some
hierarchy tests. Forward-only access is not unique to our work~\cite{Hinsche2025CliffordTesting};
the distinction lies in combining this restricted access with
scalar-response identification of an unknown level.
Our finite-level diagonal promise is also narrower than the
general-unitary settings of some testers, and our exact-response
oracle is not equivalent to ordinary measurement-outcome access.

The choice of $F_2$ nevertheless has an experimental
interpretation: the $F_2$ moment admits a four-copy
(replica) observable representation~\cite{Leone2022}, and
measurement protocols can estimate it using independently
prepared output states
~\cite{OlivieroEtAl2022MeasureMagic,HaugLeeKim2024}.
Each output copy requires only one forward application of the
unknown gate, without reconstructing its phase polynomial or
implementing its inverse. Estimating a response requires
repeated preparations and finite measurement precision;
therefore, the randomized protocol's exact-response query
bound does not imply a corresponding physical sample-complexity
or noise-robustness guarantee.

\subsection{Technical Overview}
\label{subsec:technical-overview}

Our main question is whether the hierarchy level of a diagonal
gate can be recovered from scalar responses of known stabilizer
probes. There are two obstacles. A fixed probe can fail to
distinguish gates at different levels, even when every global
Pauli moment is available. Moreover, varying the probe does not
directly reveal the phase polynomial: each response averages
many phase correlations. Our approach is to use the geometry
of the probe supports to constrain the ambiguities left by
these averages.

\paragraph{Fixed-probe indistinguishability.}
The proof of Theorem~\ref{thm:fixed-probe-no-go} separates probes
with proper support from those with full support. In the first
case, changing the diagonal phase outside the support leaves
the output state unchanged, while it can change the hierarchy
level of the gate. For full-support probes, we instead construct
level-three and level-four gates whose outputs have the same
multiset of squared Pauli expectations. Every global Pauli
moment is a power sum of this multiset, so all these moments
coincide. Finally, every full-support stabilizer state is a
diagonal Clifford applied to $|+\rangle^{\otimes n}$. Commuting
this Clifford through the unknown diagonal gate transfers the
collision to an arbitrary full-support stabilizer probe.

\paragraph{Affine completeness via Gowers uniformity.}
The starting point is the pure-state identity
\begin{equation}
    F_2(\varphi)
    =2^n\|f_\varphi\|_{U^3}^{8},
    \qquad
    f_\varphi(b)=2^{n/2}\langle b|\varphi\rangle.
    \label{eq:overview-pure-state-gowers}
\end{equation}
For the uniform probe on an affine subspace $A$, choose an
affine parametrization
$\iota_A:\mathbb F_2^q\to A$ and write
$f_A(y)=e^{2\pi i\theta(\iota_A(y))}$.
The corresponding identity is
\begin{equation}
    2^{-n}F_2(U_\theta|A\rangle)
    =\|f_A\|_{U^3}^{8}.
    \label{eq:overview-affine-gowers}
\end{equation}
These identities are stated in
Theorem~\ref{thm:pure-state-m2-u3} and
Proposition~\ref{prop:affine-f2-u3}.

Every term in the $U^3$ average involves points of the form
$y+\omega_1h_1+\omega_2h_2+\omega_3h_3$, whose affine hull has
dimension at most three. Grouping terms by their exact affine
hull therefore expresses a response on any support in terms
of contributions from points, lines, planes, and cubes.
Conversely, each contribution can be recovered from the
response on its support by subtracting the contributions
of proper affine subspaces. This inversion is an instance of the incidence-algebra
M\"obius inversion framework~\cite{Stanley2011EC}. Since point responses are fixed,
the labelled line, plane, and cube responses determine all
affine responses
(Theorem~\ref{thm:affine-three-skeleton}).
The phase of an arbitrary stabilizer probe can be removed
using a commuting diagonal Clifford, so the same data determine
every stabilizer-probe response
(Proposition~\ref{prop:stabilizer-phase-reduction}).

\paragraph{Line and plane constraints on phase ambiguities.}
Completeness of the response family does not by itself imply
that the hierarchy level is identifiable. To prove this,
suppose two gates have identical labelled responses, and
consider how their phases can differ.

For a line through $a$ and $b$, the response determines
$\cos(8\pi(\theta(a)-\theta(b)))$.
Across all lines, these values form the Gram matrix of the
unit-circle points $e^{8\pi i\theta(b)}$. Equality of the Gram
matrices determines these points up to a common rotation and
reflection. Thus, after aligning an additive constant and a
global sign, the two phases satisfy
\begin{equation}
    4\theta_1(b)=4\theta_0(b)\pmod 1,
    \qquad
    \theta_1(b)-\theta_0(b)
    \in\left\{0,\frac14,\frac12,\frac34\right\}\pmod 1.
    \label{eq:overview-line-ambiguity}
\end{equation}
This is Lemma~\ref{lem:line-response-reconstruction}.
The remaining problem is therefore to control a
quarter-valued residual phase.

Write this residual coefficientwise as
$A_H/4+A_J/2$, where $H,J$ are Boolean functions and
$A_H,A_J$ are the integer lifts of their algebraic normal
forms. Plane responses constrain the quarter-valued component.
The plane transfer identity shows that a nonzero second
Boolean difference of $H$ requires a corresponding centered
plane contribution to vanish. The restrictions on such
vanishing contributions yield
$\deg H\leq K_0-1$ when the reference gate has level
$K_0\geq3$
(Proposition~\ref{prop:plane-degree-bound}).

A further difficulty is that coefficientwise addition and
pointwise addition produce different half-valued components.
More precisely,
\begin{equation}
    \theta_1-\theta_0
    =\frac{A_H}{4}+\frac{A_J}{2}
    =\frac{H}{4}+\frac{K_{\rm pt}}{2}\pmod 1,
    \qquad
    K_{\rm pt}=J\oplus C_H,
    \qquad
    C_H=\frac{A_H-H}{2}\pmod 2.
    \label{eq:overview-carry-decomposition}
\end{equation}
Here $C_H$ records the carries created when the integer
polynomial $A_H$ is reduced to the Boolean function $H$.
These carries matter because they can change the degree
of the half-valued component. A degree bound on $H$ alone
therefore does not settle the hierarchy level.

\paragraph{Carry-aware cube rigidity and level separation.}
Assume now that the two gates have different non-Clifford
levels, with $k(U_{\theta_0})=K_0<k(U_{\theta_1})$.
The cube constraints strengthen the plane bound and,
after accounting for the carries, imply
\begin{equation}
    \deg H\leq2,
    \qquad
    \deg K_{\rm pt}>K_0.
    \label{eq:overview-cube-degrees}
\end{equation}
This is Proposition~\ref{prop:cube-rigidity}. Thus the
quarter-valued component becomes quadratic, while the
half-valued component still contains the hierarchy excess.

The second inequality localizes the obstruction: there is
an affine subspace $W$ of dimension $K_0+1$ on which
$K_{\rm pt}$ has full Boolean degree.
On a cube where its third Boolean difference is nonzero,
adding $K_{\rm pt}/2$ reverses the sign of the cube
contribution. Equality of the two responses would then
require cancellation between the contributions of
$\theta_0$ and $\theta_0+H/4$.

The central separation theorem shows that this cancellation
cannot occur on every such cube inside $W$.
It uses the level bound on $\theta_0$, the quadratic form
of $H$, and the compatibility conditions already obtained
from planes to find a cube with a nonzero contribution
that distinguishes the two gates
(Theorem~\ref{thm:cube-separation}).
This contradicts equality of the cube responses.
The Clifford boundary is handled separately by saturation
of the $U^3$ norm. Together, these arguments prove
Theorem~\ref{thm:affine-hierarchy-identifiability}.

\paragraph{Random restrictions and one-sided level tests.}
Although labelled line, plane, and cube responses
are sufficient for hierarchy identification,
querying the complete family is unnecessary.
Our randomized procedure is not restricted to
three-dimensional supports: it samples affine
subspaces of varying dimensions to test successive
candidate hierarchy bounds.
For each candidate threshold $s$, small supports
are handled by local reconstruction, while larger
supports are tested using exact arithmetic
constraints on their responses.
These constraints depend on the candidate threshold
rather than on an assumed upper bound on the
unknown gate's level.

The key quantitative fact is that a phase term violating
the candidate bound survives on a suitable random restriction
with sufficient probability. Sampling the support dimension
as well gives a test that never rejects a gate of level
at most $s$, but rejects a gate of higher level with
probability greater than $1/(4n)$ per trial
(Proposition~\ref{prop:protocol-one-sided-test}).
Repetition amplifies this probability, and a summable error
budget permits testing successive thresholds without
a prescribed level cap
(Protocol~\ref{prot:cap-free-hierarchy}).
The resulting query bound is linear in $n$ at fixed level
and fixed error probability, with doubly exponential
dependence on the level
(Theorem~\ref{thm:cap-free-randomized-identification}).
These are exact-response query bounds; they do not bound
classical computation time or finite-shot complexity.

\paragraph{Pauli–Gowers identities and hierarchy witnesses.}

Our final results consider a separate, richer observation
model that retains signed correlations among labelled
Pauli expectations, rather than only the global scalar
$F_2$ response of each probe. Fourier orthogonality converts suitable products
of these expectations into Gowers averages.
The Hermitian Pauli convention introduces label-dependent
phases, which must be included in this conversion:
omitting them generally changes the higher-order correlation.
Keeping the corresponding signs gives the arbitrary-state
identity in
Theorem~\ref{thm:general-signed-pauli-gowers}.

For a stabilizer probe, correcting also for the multiplicity
of physical Pauli labels gives
\begin{equation}
    \check{\mathcal G}_{s,x}
    =\|g_x\|_{U^s}^{2^s},
    \label{eq:overview-sector-gowers}
\end{equation}
where $g_x$ is the phase obtained from the directional
difference of $\theta$ on the probe support
(Theorem~\ref{thm:pauli-response-gowers}).
A unit-modulus phase saturates its $U^s$ norm precisely
when its nonclassical degree is at most $s-1$, consistent with the higher-order Fourier
framework for nonclassical polynomials
~\cite{TaoZiegler2012}. For a full-support probe, simultaneous saturation therefore
characterizes hierarchy membership
(Theorem~\ref{thm:full-support-gowers}).
For a smaller support, restriction can hide high-degree
terms, so non-saturation gives a lower-bound witness,
whereas saturation alone does not give an upper bound
(Theorem~\ref{thm:gowers-hierarchy-witness}).

\subsection{Discussion and Open Questions}
\label{subsec:intro-limitations}

The central implication of our results is that the information
retained by a scalar magic statistic depends on the family of
inputs used to evaluate it. Although the response of a fixed
stabilizer probe may conceal the hierarchy level, compatibility
among labelled responses on varying affine supports can recover
that level under the finite-level diagonal promise. This is a
form of property identification rather than gate reconstruction:
distinct diagonal gates may share all stabilizer-probe responses,
and diagonal Clifford gates remain indistinguishable. The
hierarchy level nevertheless remains well defined on each
response class outside the Clifford class.

\paragraph{Finite-shot identification and robustness.}
Our identification guarantees assume exact values of
$F_2(U_\theta|\psi\rangle)$. Although the $F_2$ moment
can be estimated from independently prepared output states
~\cite{OlivieroEtAl2022MeasureMagic,HaugLeeKim2024}, an
exact-response query is not a single gate use or measurement
shot. More fundamentally, finite-level diagonal gates with
unbounded dyadic precision can approach Clifford gates
arbitrarily closely, so there is no uniform positive response
gap separating hierarchy levels over the full promise class.
For fixed $n$ and a known bound on dyadic precision, the
possible responses form a finite set, allowing a positive
separation between distinct response values in principle
(Remark~\ref{rem:finite-shot-hoeffding}). Quantifying the
relevant separation, and combining it with practical $F_2$
estimators, is necessary to derive explicit sample-complexity
guarantees. A related open problem is tolerant identification
when the implemented gate only approximately satisfies the
diagonal finite-level promise.

\paragraph{Query and computational complexity.}
The randomized procedure requires no prior upper bound on the
intrinsic level $K$, and its exact-response query count is
linear in $n$ at fixed $K$ and error probability. However,
the dependence on $K$ is doubly exponential. Can the bound
be improved to $2^{O(K)}\operatorname{poly}(n,
\log(2/\varepsilon))$, or can lower bounds establish an
intrinsic cost of scalar-response access? Classical efficiency
is a separate issue: the present procedure invokes local
decoding and exact arithmetic membership tests without a
polynomial-time implementation guarantee. Finding efficient
decision procedures that avoid reconstructing compatible
phase descriptions remains open.

\paragraph{Response equivalence and identifiable properties.}
The affine-completeness theorem determines the full family
of stabilizer-probe $F_2$ responses, but not necessarily the
underlying diagonal unitary. The hierarchy-identification
theorem shows that, within the finite-level promise, distinct
non-Clifford levels cannot belong to the same response class.
A broader question is to characterize all diagonal gates with
identical labelled responses, including ambiguities within a
single level. Such a characterization may identify further
gate properties accessible without phase reconstruction.

\paragraph{Probe diversity and correlation information.}
Our two approaches retain hierarchy information in different
ways. The identification protocol varies the stabilizer
probe while recording one scalar per input; the higher-order
Pauli--Gowers criteria instead retain signed correlations
among labelled Pauli expectations. The latter use a richer
observation model and are not obtained from scalar $F_2$
responses alone. This raises a potential tradeoff between the
number and structure of probe inputs and the amount of Pauli
information retained per output. Whether selected correlations
can reduce identification costs, and how their estimation
behaves under finite sampling and noise, remain open.

\paragraph{Extensions beyond diagonal gates.}
The present inverse theorem uses the affine restrictions of
a diagonal phase function. As noted in
Remark~\ref{rem:semi-clifford-reduction}, it also applies to
a decomposition $U=C_1DC_2$ when the right Clifford factor
$C_2$ is known: it can be absorbed into the chosen probes,
while the left Clifford factor does not affect $F_2$.
Unknown right Clifford factors, nontrivial permutation
factors, and general non-diagonal hierarchy gates require
new methods beyond the affine phase geometry used here.
An open direction is to determine whether other structured
families of stabilizer probes can provide analogous
identification guarantees.

\subsection*{Organization}
\label{subsec:intro-organization}

Section~\ref{sec:setup} introduces the diagonal Clifford
hierarchy, Pauli moments and stabilizer R\'enyi entropies,
the affine structure of stabilizer probes, and the
single-query observation model.
Section~\ref{sec:scalar-bottleneck} establishes the
fixed-probe obstruction to hierarchy identification
from global Pauli moments.
Allowing the probe to vary, Section~\ref{sec:affine-probes}
expresses affine $F_2$ responses as Gowers $U^3$
correlations and proves that labelled responses on
affine lines, planes, and cubes determine every
stabilizer-input $F_2$ response, with support dimension
three necessary in general.
Under the finite-level hierarchy promise,
Section~\ref{sec:affine-identifiability} then proves
that these data identify every non-Clifford hierarchy
level, while levels $k\leq2$ remain indistinguishable.
Section~\ref{sec:efficient-protocol} constructs an
adaptive randomized identification algorithm using
one-sided threshold tests and establishes its
exact-response query bound without a prior upper
bound on the level.
Finally, Section~\ref{sec:stabilizer-gowers} considers
the richer data of signed, labelled Pauli expectations
and derives higher-order Pauli--Gowers identities and
hierarchy witnesses, including two-sided criteria
for full-support probes.
The supporting Pauli-response formulas, line and
plane identities, and carry-aware cube-rigidity proofs
appear in Appendices~\ref{app:pauli-response},
\ref{app:line-plane}, and~\ref{app:cube-rigidity},
respectively.
Appendices~\ref{app:rank-compressed}
and~\ref{app:arithmetic-protocol} provide the
rank-compressed decoder and arithmetic certificates
used by the randomized algorithm.
Appendices~\ref{app:pauli-gowers}
and~\ref{app:affine-gowers} develop the higher-order
Pauli--Gowers identities and the affine Gowers
decomposition underlying probe completeness.
% ===========================================================================

% ===========================================================================
% 
\section{Preliminaries}
\label{sec:setup}
% ===========================================================================

\subsection{Diagonal Clifford hierarchy}
\label{subsec:diagonal-hierarchy}

The Clifford hierarchy classifies gates by their action on Pauli operators under
conjugation, as motivated by fault-tolerant gate teleportation
~\cite{Gottesman1999}.  With global phases identified, let
$\mathsf P_n$ denote the $n$-qubit Pauli group and define
\begin{equation}
 \begin{split}
 \mathcal C_1&=\mathsf P_n,\\
 \mathcal C_{k+1}
 &=\{U:UPU^\dagger\in\mathcal C_k
             \text{ for every }P\in\mathsf P_n\}.
 \end{split}
 \label{eq:clifford-hierarchy}
\end{equation}
Thus $\mathcal C_2$ is the Clifford group.  We study its diagonal hierarchy,
$\mathcal D_k=\mathcal C_k\cap\{\text{diagonal unitaries}\}$, whose levels form
groups even though the full hierarchy need not do so for $k>2$
~\cite{ZengChenChuang2008,Cui2017,Anderson2024Groups}.

A diagonal gate acts through a phase function on computational basis strings:
\begin{equation}
 U_\theta=\sum_{b\in\F_2^n}e^{2\pi i\theta(b)}
                 \lvert b\rangle\langle b\rvert,
 \qquad \theta:\F_2^n\longrightarrow\R/\Z.
 \label{eq:diagonal-gate}
\end{equation}
\paragraph{Reduced Phase polynomials}
For a gate in a finite hierarchy level,
the diagonal phase admits a unique reduced
multilinear representation, modulo a constant
phase~\cite{Cui2017}.
We refer to this representation as the
\emph{reduced phase polynomial}:
\begin{equation}
 \theta(b)=\theta_0+
       \sum_{S\in\mathcal S}\frac{c_S}{2^{m_S}}M_S(b)
       \pmod 1.
 \label{eq:canonical-phase}
\end{equation}
Here $M_S(b)=\prod_{j\in S}b_j$ and $\mathcal S$ contains distinct nonempty subsets of $[n]$,
$m_S\ge1$, and $c_S$ is odd integer, chosen modulo $2^{m_S}$.  The product in $M_S$
is an ordinary product of bits.  Contributions with the same support are
combined before reducing their coefficient; zero coefficients are omitted.
Oddness is therefore a lowest-terms convention, not a restriction on the numerator.
We call $m_S$ the reduced denominator exponent,
or precision, of the term.
The coefficient $c_S/2^{m_S}$ is an element of
$\mathbb R/\mathbb Z$, and its exponential
$e^{2\pi i c_S/2^{m_S}}$ has order $2^{m_S}$.
After removing the constant phase, all phase values
are integer multiples of $2^{-m}$ for some finite
$m$. For diagonal gates, this finite dyadic precision
is equivalent to membership in a finite level of
the Clifford hierarchy~\cite{Cui2017}.

The diagonal-hierarchy characterization ~\cite{Cui2017} assigns a reduced term
the contribution $|S|+m_S-1$.  For a nonconstant phase, the intrinsic level is
\begin{equation}
 k(U_\theta)=\min\{k\ge1:U_\theta\in\mathcal C_k\}
           =\max_{S\in\mathcal S}(|S|+m_S-1).
 \label{eq:intrinsic-level}
\end{equation}
We assign $k=0$ to a scalar unitary, equivalently to the empty reduced
polynomial.  For example, the phases $b_1/2$, $b_1/4$, and $b_1/8$ give
$Z$, $S$, and $T$, at levels one, two, and three.  The phase
$b_1b_2b_3/2$ also has level three, illustrating how support size and dyadic
precision both enter the hierarchy.  The target $k(U)$ is a property of
the gate, independent of its probe.  Unless a promise is stated explicitly,
supports, degrees, precisions, and odd numerators are unknown and may differ
from term to term.

\begin{remark}[Semi-Clifford gates and the diagonal restriction]
\label{rem:semi-clifford-reduction}

Every gate in the third level of the Clifford hierarchy
admits a generalized semi-Clifford decomposition
$U=C_1\Pi DC_2$, where $C_1,C_2$ are Clifford
operators, $\Pi$ is a computational-basis permutation,
and $D$ is diagonal~\cite{BeigiShor2008}.
This characterization has recently been extended
to all gates through the fourth level
~\cite{MarcusSubramanianDallAgnol2026}.
However, the more restrictive semi-Clifford form
$U=C_1DC_2$ already fails for certain third-level
gates~\cite{HeRobitailleTan2024}, and a fifth-level
counterexample demonstrates that the generalized
semi-Clifford decomposition does not hold throughout
the entire Clifford hierarchy~\cite{deSilvaLautsch2026}.
\end{remark}

\subsection{Pauli Spectrum, Moments, and Stabilizer
R\'enyi Entropies}
\label{subsec:pauli-spectrum-moments}

To connect a gate's hierarchy level to measurable state properties, we first
fix the normalization of its Pauli responses.  Let $d=2^n$ and let
$\cP_n=\{I,X,Y,Z\}^{\otimes n}$ be the $d^2$ Hermitian representatives, without
the extra Pauli-group phases.  For a normalized pure state, write
\begin{equation}
 a_P(\psi)=\langle\psi|P|\psi\rangle\in[-1,1].
 \label{eq:pauli-expectations}
\end{equation}
We use \emph{Pauli spectrum} for the labelled vector
$\mathbf a(\psi)=(a_P(\psi))_{P\in\cP_n}$; when labels
or signs are discarded, we state that explicitly.  Pauli orthogonality gives
\begin{equation}
 \rho=\frac1d\sum_{P\in\cP_n}a_P P,\qquad
 a_I=1,\qquad \sum_{P\in\cP_n}|a_P|^2=d ,
 \label{eq:pauli-purity}
\end{equation}
where $\rho=\lvert\psi\rangle\langle\psi\rvert$.  Thus the full signed,
labelled vector determines the state.

The global Pauli moments retain only sums of
powers of the Pauli expectation values
~\cite{Leone2022}:

\begin{equation}
 F_\alpha(\psi)=\sum_{P\in\cP_n}|a_P(\psi)|^{2\alpha}.
 \label{eq:pauli-moments}
\end{equation}
We use integer orders $\alpha\ge2$, with $F_1=d$ as the purity normalization;
in particular, $F_2=\sum_P|a_P|^4$ is the fourth-power sum of the Pauli
expectation values, the $F_2$ moment of Eq.~\eqref{eq:main-results-response-model}.
A pure stabilizer state is a simultaneous eigenstate of a maximal commuting
Pauli subgroup; it has exactly $d$ unit-magnitude expectations and all others
zero.  Consequently $F_\alpha=d$ on stabilizer states, and for pure states
\begin{equation}
 1\le F_\alpha\le d,\qquad
 F_\alpha=d\ \Longleftrightarrow\ \lvert\psi\rangle\in\STAB_n .
 \label{eq:moment-faithfulness}
\end{equation}
Clifford conjugation permutes the Pauli labels up to signs, so these moments
are Clifford invariant.  They also multiply under tensor products.

The probabilities $p_P=|a_P|^2/d$ provide the normalization used in stabilizer
R\'enyi entropy ~\cite{Leone2022}; they also form the \emph{characteristic
distribution} of $\psi$ used in stabilizer testing
~\cite{GrossNezamiWalter2021,GrewalIyerKretschmerLiang2024BellDifference}, and
$F_2=d^2\sum_Pp_P^2$ is $d^2$ times its collision probability.  Taking logarithms to base two throughout,
\begin{align}
 M_\alpha(\psi)
 &=\frac{1}{1-\alpha}\log\sum_P p_P^\alpha-\log d
 \notag\\
 &=\frac{\log d-\log F_\alpha(\psi)}{\alpha-1}.
 \label{eq:stabilizer-renyi}
\end{align}
In particular,
\begin{equation}
 M_2(\psi)=\log d-\log F_2(\psi).
 \label{eq:m2-normalization}
\end{equation}
This entropy is nonnegative and vanishes exactly on pure stabilizer states.
At fixed dimension it is an invertible, decreasing logarithmic
reparametrization of $F_2$, so the two contain the same information.

\subsection{Affine Subspaces and Boolean Polynomials}
\label{subsec:affine-boolean}

The probe supports and phase restrictions used below are
described by affine subspaces of $\mathbb F_2^n$.
Vector addition in $\mathbb F_2^n$ is coordinatewise XOR.
We use $\oplus$ when emphasizing addition of Boolean
function values, and ordinary addition for integer-valued
expressions.

\paragraph{Affine subspaces.}
An affine subspace, or affine flat, is a set
$A=a+V$, where $V\le\mathbb F_2^n$ is a linear subspace.
Its dimension is $\dim V$, and $V$ is its direction space.
If $u_1,\ldots,u_q$ form a basis of $V$, then
\begin{equation}
    A=
    \left\{
        a+\sum_{i=1}^q t_i u_i:
        t\in\mathbb F_2^q
    \right\},
    \qquad |A|=2^q.
    \label{eq:prelim-affine-flat}
\end{equation}
Equivalently, $A=\{a+Mt:t\in\mathbb F_2^q\}$,
where the columns of $M$ are the chosen basis vectors.
The origin $a$ and basis are not unique.

Flats of dimensions one, two, and three are called
affine lines, planes, and cubes, respectively.
They contain two, four, and eight points.
For example, a plane has the form
\[
    \{a,\ a+u,\ a+v,\ a+u+v\},
\]
where $u,v$ are linearly independent.
These dimensions refer to the affine support in
$\mathbb F_2^n$, not to the number of physical qubits:
a direction vector may involve any of the $n$ coordinates.

\paragraph{Boolean polynomials and integer lifts.}
Every Boolean function $H:\mathbb F_2^n\to\mathbb F_2$
has a unique algebraic normal form (ANF), whose coefficients can be recovered by
M\"obius inversion on the Boolean lattice
~\cite{Stanley2011EC}.
\begin{equation}
    H(b)=
    \bigoplus_{S\subseteq[n]}h_S M_S(b),
    \qquad
    h_S\in\mathbb F_2,
    \qquad M_\varnothing=1.
    \label{eq:prelim-boolean-anf}
\end{equation}
For nonzero $H$, its Boolean algebraic degree is
$\deg H=\max\{|S|:h_S=1\}$; we set $\deg 0=-\infty$.
An affine Boolean function has degree at most one,
and we use ``quadratic'' to mean degree at most two.

The restriction of $H$ to an affine flat $A=a+\operatorname{im}M$
is represented in affine coordinates by $t\mapsto H(a+Mt)$.
Its degree is independent of the chosen affine coordinates.
Affine restriction cannot increase Boolean degree, and an
invertible affine change of coordinates preserves it.

We distinguish the Boolean function $H$ from its
\emph{integer ANF lift}
\begin{equation}
    A_H(b):=\sum_{S\subseteq[n]}h_S M_S(b),
    \label{eq:prelim-integer-anf-lift}
\end{equation}
where the coefficients and bits are interpreted as integers.
Thus $A_H\bmod2=H$, but $A_H$ and $H$ need not agree as
integer-valued functions. The lift is taken in the specified
coordinates. When a Boolean function appears in an ordinary
arithmetic expression, its values are interpreted as $0$ or $1$.

This distinction matters for phases with denominator four.
For example, if $H(b)=b_1\oplus b_2$, then
\begin{equation}
    \frac{A_H(b)}4
    =\frac{b_1+b_2}{4}
    =\frac{H(b)}4+\frac{b_1b_2}{2}.
    \label{eq:prelim-boolean-carry}
\end{equation}
Replacing integer addition by Boolean addition can therefore
introduce a half-valued phase. The carry decomposition used
in Sec.~\ref{subsec:plane-response} keeps track of this effect.

\paragraph{Finite differences and active flats.}
For a Boolean function $H$, define its difference in direction
$v$ by
\begin{equation}
\Delta_vH(b):=H(b)\oplus H(b+v).
    \label{eq:prelim-boolean-difference}
\end{equation}
For nonconstant $H$, taking a difference lowers its degree
by at least one, unless the result vanishes identically.
More generally, $\deg H\le d$ if and only if every
$(d+1)$-fold Boolean difference vanishes. This finite-difference characterization also underlies
the theory of low-degree testing and Reed--Muller
codes~\cite{AlonEtAl2005ReedMuller,
Samorodnitsky2007LowDegree}.

For a $j$-dimensional affine flat
$A=a+\operatorname{span}\{u_1,\ldots,u_j\}$, define its
\emph{affine parity} by
\begin{equation}
\sigma_j(H;A)
:=\bigoplus_{b\in A}H(b)
=\Delta_{u_1}\cdots\Delta_{u_j}H(a).
    \label{eq:prelim-affine-parity}
\end{equation}
The parity is independent of the chosen origin and basis.
We call $A$ \emph{$H$-active} if $\sigma_j(H;A)=1$,
and write
\begin{equation}
    \operatorname{Act}_j(H)
    :=\{A:\ A\text{ is an affine }j\text{-flat},
                 \ \sigma_j(H;A)=1\}.
    \label{eq:prelim-active-flats}
\end{equation}
Thus an active line has different values at its two endpoints,
while an active plane or cube contains an odd number of points
at which $H=1$.

In affine coordinates on $A$, the parity
$\sigma_j(H;A)$ is exactly the coefficient of
$t_1\cdots t_j$ in the ANF of $H|_A$.
Indeed, summing a monomial over all $t\in\mathbb F_2^j$
gives zero modulo two unless it contains every coordinate.
Consequently, for $j\ge1$,
\begin{equation}
    A\in\operatorname{Act}_j(H)
    \quad\Longleftrightarrow\quad
    \deg(H|_A)=j.
    \label{eq:prelim-active-full-degree}
\end{equation}
In particular, $\deg H\ge j$ if and only if
$H$ has an active $j$-flat.

We use $\Delta_v$ for differences of both Boolean
functions and phase functions, with arithmetic in
the corresponding codomain. For Boolean functions
it denotes XOR; for phases in $\mathbb R/\mathbb Z$
it denotes subtraction modulo one. To account for the dyadic precision of
$\mathbb R/\mathbb Z$-valued phase functions,
we use the nonclassical polynomial degree
defined through iterated additive differences,
following Tao and Ziegler
~\cite{TaoZiegler2012}.

\begin{definition}[Nonclassical degree]
\label{def:nonclassical-degree}
Let $\theta:\mathbb F_2^d\to\mathbb R/\mathbb Z$.
Using the convention
\begin{equation}
    \Delta_h\theta(y)
    :=\theta(y)-\theta(y+h)\pmod1,
    \label{eq:nonclassical-difference}
\end{equation}
define $\deg_{\rm nc}\theta$ to be the least integer
$t\geq0$ such that
\begin{equation}
    \Delta_{h_1}\cdots\Delta_{h_{t+1}}\theta(y)=0
    \pmod1
    \qquad
    \text{for all }y,h_1,\ldots,h_{t+1}\in\mathbb F_2^d.
    \label{eq:nonclassical-degree-definition}
\end{equation}
If no such integer exists, set $\deg_{\rm nc}\theta=\infty$.
For $f(y)=e^{2\pi i\theta(y)}$, write
$\deg_{\rm nc}f:=\deg_{\rm nc}\theta$.
This degree is unchanged by adding a constant to $\theta$.
\end{definition}

\subsection{Stabilizer Normal Form and Affine Supports}
\label{subsec:stabilizer-normal-form}

The computational-basis support of a state $|\psi\rangle$ is
\begin{equation}
    \operatorname{supp}(\psi)
    :=\{b\in\mathbb F_2^n:\langle b|\psi\rangle\ne0\}.
    \label{eq:stabilizer-support-definition}
\end{equation}
For a pure stabilizer state, this support is an affine subspace,
the nonzero amplitudes have equal magnitude, and their phases
have the following form.

\begin{lemma}[Stabilizer normal form {\cite{DehaeneDeMoor2003}}]
\label{lem:stabilizer-normal-form}
Every pure $n$-qubit stabilizer state can be written as
\begin{equation}
    |\psi\rangle
    =
    e^{i\gamma}2^{-q/2}
    \sum_{y\in\mathbb F_2^q}
    i^{\sum_{j=1}^q t_jy_j}
    (-1)^{\sum_{1\le j<k\le q}\kappa_{jk}y_jy_k}
    |a+My\rangle,
    \label{eq:stabilizer-normal-form}
\end{equation}
where $0\le q\le n$, $a\in\mathbb F_2^n$,
$M\in\mathbb F_2^{n\times q}$ has rank $q$,
$t_j\in\mathbb Z_4$, and $\kappa_{jk}\in\mathbb F_2$.
The affine map $y\mapsto a+My$ is evaluated over $\mathbb F_2$;
the exponents of $i$ and $-1$ are evaluated modulo four and
modulo two, respectively.
Conversely, every state of this form is a pure stabilizer state.
\end{lemma}

We refer to Eq.~\eqref{eq:stabilizer-normal-form} as the
\emph{stabilizer normal form}. Its affine support is
\begin{equation}
    A=a+\operatorname{im}M,
    \qquad
    \dim A=q,
    \qquad
    |\langle b|\psi\rangle|=2^{-q/2}
    \quad(b\in A).
    \label{eq:stabilizer-affine-support}
\end{equation}
We call $q$ the \emph{support dimension}.
The state has \emph{full support} when $q=n$, and
\emph{proper support} when $q<n$.
The support $A$ is determined by the state, although its
parametrization by $a$ and $M$ need not be unique.

For any nonempty affine subspace $A$, define the
\emph{uniform affine stabilizer state}
\begin{equation}
    |A\rangle
    :=|A|^{-1/2}\sum_{b\in A}|b\rangle.
    \label{eq:prelim-uniform-affine-state}
\end{equation}
It is the special case of
Eq.~\eqref{eq:stabilizer-normal-form} with all phase
coefficients equal to zero. When $q=0$, the sum contains
one term and $|A\rangle$ is a computational-basis state.

A consequence used below is that the phase of any stabilizer
state can be generated by a diagonal Clifford on the full
register.

\begin{corollary}[Diagonal Clifford representation]
\label{cor:stabilizer-diagonal-clifford}
If $|\psi\rangle$ is a pure stabilizer state with support $A$,
there exist an $n$-qubit diagonal Clifford $D$ and a global
phase $\gamma$ such that
\begin{equation}
    |\psi\rangle=e^{i\gamma}D|A\rangle.
    \label{eq:stabilizer-diagonal-clifford}
\end{equation}
In particular, every full-support stabilizer state satisfies
\begin{equation}
    |\psi\rangle=e^{i\gamma}D|+\rangle^{\otimes n}.
    \label{eq:stabilizer-full-support-clifford}
\end{equation}
\end{corollary}

\begin{proof}
Extend the columns of $M$ to a basis of $\mathbb F_2^n$.
The resulting invertible affine change of coordinates is
implemented by a Clifford computational-basis permutation $C$
such that
\begin{equation}
    C|a+My\rangle=|y\rangle|0\rangle^{\otimes(n-q)}.
    \label{eq:stabilizer-affine-coordinates}
\end{equation}
In these coordinates, the phase in
Eq.~\eqref{eq:stabilizer-normal-form} is generated by
\begin{equation}
    D_q
    :=
    \prod_{j=1}^q S_j^{t_j}
    \prod_{1\le j<k\le q}\mathrm{CZ}_{jk}^{\kappa_{jk}},
    \qquad
    S=\operatorname{diag}(1,i).
    \label{eq:stabilizer-coordinate-clifford}
\end{equation}
Hence
$D=C^\dagger(D_q\otimes I_{2^{n-q}})C$
has the required action.
It is Clifford because each factor is Clifford, and it is
diagonal because $C$ permutes computational-basis states.
For $q=0$, take $D=I$.
\end{proof}

\subsection{Single-query observation model}
\label{subsec:single-use-model}

Probe preparation and gate access must be specified separately from the
statistic recorded.  Known stabilizer states provide a classically tractable
reference family, prepared with Clifford circuits ~\cite{Aaronson2004}.
In the single-query model, one prepares an $n$-qubit stabilizer probe,
applies the unknown diagonal gate once, and extracts the specified statistic
of the output.  
For the identification problem studied here this is
\begin{equation}
 \lvert\psi\rangle\in\STAB_n
 \ \xrightarrow{\ U\ {\rm once}\ }\ U\lvert\psi\rangle
 \ \longmapsto\ F_2(U\lvert\psi\rangle).
 \label{eq:single-use-setting}
\end{equation}
Only $n$ and the chosen probe are known; a circuit description of $U$ or
access to its phase values is not supplied.

\emph{Single query} means one ordinary occurrence of $U$ \emph{per prepared probe
state}, not one occurrence over the entire experiment.  Many queries and classical processing of their labelled responses are allowed.
The model excludes $U^2$, $U^{2^r}$ for $r\ge1$, $U^\dagger$, controlled-$U$,
and coherent reuse or interleaving with a second occurrence of $U$ on the
same output.  It does not supply parallel multi-register calls $U^{\otimes q}$
as one use.  The later protocol records only global $F_2$, with neither
individual Pauli expectations nor Pauli-label-resolved moments as extra data.

Our identifiability statements use an \emph{noiseless model}: each query returns the exact real value of $F_2$.  Physically estimating this nonlinear
statistic generally requires many independently prepared outputs
~\cite{OlivieroEtAl2022MeasureMagic,HaugLeeKim2024}, each
containing its own single application of $U$.  A count of queries is
therefore not a measurement-shot bound.  Exact identifiability also does not
by itself establish noise robustness, efficient estimation, or polynomial-time
classical reconstruction.
% ===========================================================================

\section{Impossibility of Hierarchy Identification from a Fixed Probe}
\label{sec:scalar-bottleneck}

We first ask whether a single stabilizer input can reveal the
intrinsic hierarchy level of an unknown diagonal gate. To establish
a stronger obstruction than failure of the $F_2$ moment alone,
we allow access to every integer-order global Pauli moment of
the output. For a fixed pure stabilizer state $|\psi\rangle$, define
\begin{equation}
    \mathcal O_\psi^{\mathrm{glob}}(U)
    :=
    \bigl(F_\alpha(U|\psi\rangle)\bigr)_{\alpha=2,3,\ldots}.
    \label{eq:fixed-probe-global-observation}
\end{equation}
These data retain the power sums of the squared Pauli expectations,
but discard their labels and signs. The following theorem shows
that no choice of a single stabilizer probe makes these data
sufficient for universal hierarchy identification.

\begin{theorem}[Fixed-probe global-moment no-go]
\label{thm:fixed-probe-no-go}
Let $n\ge4$. For every pure stabilizer state
$|\psi\rangle\in\mathrm{STAB}_n$, there exist diagonal gates
$U,V$ whose reduced phase polynomials have all coefficients
in $\{1/4,3/4\}$, such that
\begin{equation}
    k(U)\ne k(V),
    \qquad
    \mathcal O_\psi^{\mathrm{glob}}(U)
    =\mathcal O_\psi^{\mathrm{glob}}(V).
    \label{eq:fixed-probe-no-go}
\end{equation}
Thus the complete global Pauli-moment profile of any single
fixed stabilizer probe does not determine the intrinsic
hierarchy level on this gate family.
\end{theorem}

The colliding pair may depend on the probe: the theorem has
quantifiers $\forall|\psi\rangle\,\exists U,V$.
Its proof uses two constructions. For a probe with proper affine
support, the gates can differ outside that support and produce
identical output states. For a full-support probe, we instead
construct different-level gates whose outputs have identical
global moments. We begin with the latter construction.

\subsection{A Four-Qubit Collision}
\label{subsec:scalar-no-go}
Consider the phase polynomials
\begin{align}
    f_A(b)
    &=b_1+b_1b_2+b_1b_3+b_1b_4,
    \label{eq:collision-phase-A}\\
    f_B(b)
    &=b_1+b_1b_4+b_2b_4+b_3b_4+b_1b_2b_3,
    \label{eq:collision-phase-B}
\end{align}
evaluated modulo four, and define
\begin{equation}
    U_q
    :=\sum_{b\in\mathbb F_2^4}
       i^{f_q(b)}|b\rangle\langle b|,
    \qquad q\in\{A,B\}.
    \label{eq:collision-gates}
\end{equation}
All nonzero reduced coefficients of the phases $f_q/4$ have
denominator four. Their maximal monomial degrees are two and
three, respectively, so the diagonal-hierarchy characterization
gives
\begin{equation}
    k(U_A)=3,
    \qquad
    k(U_B)=4.
    \label{eq:collision-levels}
\end{equation}

\begin{lemma}[Identical moments at different hierarchy levels]
\label{lem:four-qubit-moment-collision}
The states $|\phi_q\rangle:=U_q|+\rangle^{\otimes4}$ have the same
multiset of squared Hermitian Pauli expectations,
\begin{equation}
    \bigl\{\!\bigl\{
       |\langle\phi_q|P|\phi_q\rangle|^2:
       P\in\mathcal P_4
    \bigr\}\!\bigr\}
    =
    \bigl\{\!\bigl\{
       1^{\times1},\,
       (1/4)^{\times28},\,
       (1/16)^{\times128},\,
       0^{\times99}
    \bigr\}\!\bigr\}.
    \label{eq:plus-collision-spectrum}
\end{equation}
Consequently, for every integer $\alpha\ge2$,
\begin{equation}
    F_\alpha(\phi_A)=F_\alpha(\phi_B)
    =1+28\,4^{-\alpha}+128\,16^{-\alpha}.
    \label{eq:plus-collision-moments}
\end{equation}
\end{lemma}

\begin{proof}
For $x,z\in\mathbb F_2^4$, use the Hermitian representative
$P(x,z)=i^{\langle x,z\rangle_{\mathbb Z}}X^xZ^z$.
Expanding $|\phi_q\rangle$ in the computational basis gives
\begin{equation}
    |\langle\phi_q|P(x,z)|\phi_q\rangle|^2
    =
    \frac1{256}
    \left|
       \sum_{b\in\mathbb F_2^4}
       (-1)^{z\cdot b}
       i^{f_q(b)-f_q(b\oplus x)}
    \right|^2.
    \label{eq:collision-pauli-evaluation}
\end{equation}
Substituting Eqs.~\eqref{eq:collision-phase-A}
and~\eqref{eq:collision-phase-B} into this finite sum yields
the following counts over the $256$ pairs $(x,z)$:
\begin{center}
\begin{tabular}{c|rrrr}
    Squared expectation & $1$ & $1/4$ & $1/16$ & $0$\\
    \hline
    $|\phi_A\rangle$ & $1$ & $28$ & $128$ & $99$\\
    $|\phi_B\rangle$ & $1$ & $28$ & $128$ & $99$
\end{tabular}
\end{center}
The counts resolved by $X$-label are given in
Appendix~\ref{subsec:app-collision-counts}.
Taking the $\alpha$th power of each squared expectation and
summing proves Eq.~\eqref{eq:plus-collision-moments}.
\end{proof}

In particular, both states have $F_2=13/4$ and hence the same
second stabilizer R\'enyi entropy. The input has full
computational-basis support, so this collision cannot be
attributed to an unobserved part of the phase. It arises because
global moments retain only the multiset of squared Pauli
expectations.

\subsection{Proof for Arbitrary Stabilizer Probes}
\label{subsec:fixed-probe-proof}

We now extend the obstruction to every pure stabilizer input.

\begin{proof}[Proof of Theorem~\ref{thm:fixed-probe-no-go}]
Let $B\subseteq\mathbb F_2^n$ be the computational-basis support
of $|\psi\rangle$. By Lemma~\ref{lem:stabilizer-normal-form}, the
computational-basis support $B$ of $|\psi\rangle$ is an
affine subspace.
We distinguish two cases.

\smallskip
\noindent
\emph{Case 1: $B$ is a proper affine subspace.}
Since $|B|\le2^{n-1}$ and $n\ge4$, there is a nonzero
$c\notin B$. Define the indicator polynomial
\begin{equation}
    \delta_c(b)
    :=
    \prod_{j:c_j=1}b_j
    \prod_{j:c_j=0}(1-b_j).
    \label{eq:fixed-probe-indicator}
\end{equation}
It vanishes on $B$, and its multilinear expansion has degree
$n$ with every nonzero coefficient equal to $1$ or $-1$.

Choose $j_*$ with $c_{j_*}=1$, and choose distinct
$p,q\ne j_*$. Set
\begin{equation}
    f(b):=b_p+b_pb_q,
    \qquad
    g(b):=f(b)+\delta_c(b).
    \label{eq:fixed-probe-hidden-phases}
\end{equation}
Every monomial of $\delta_c$ contains $b_{j_*}$, whereas
neither monomial of $f$ does. Thus their monomial supports
are disjoint, and every nonzero coefficient of $g$ is odd.
The diagonal gates with phases $f/4$ and $g/4$ therefore
belong to $\mathfrak G_{n,2}^{\mathrm{diag}}$ and satisfy
\begin{equation}
    k(U_{f/4})=3,
    \qquad
    k(U_{g/4})=n+1,
    \qquad
    U_{f/4}|\psi\rangle=U_{g/4}|\psi\rangle.
    \label{eq:fixed-probe-proper-support}
\end{equation}
Their output states, and hence all their global moments,
are identical.

\smallskip
\noindent
\emph{Case 2: $B=\mathbb F_2^n$.}
The full-support stabilizer normal form gives a diagonal
Clifford $D$ and a global phase $\gamma$ such that
\begin{equation}
    |\psi\rangle=e^{i\gamma}D|+\rangle^{\otimes n}.
    \label{eq:fixed-probe-full-support-form}
\end{equation}
Extend the four-qubit gates of
Lemma~\ref{lem:four-qubit-moment-collision} by identities:
\begin{equation}
    \widetilde U_q:=U_q\otimes I_{2^{n-4}},
    \qquad q\in\{A,B\}.
    \label{eq:collision-spectator-extension}
\end{equation}
These gates remain in $\mathfrak G_{n,2}^{\mathrm{diag}}$
and retain levels three and four. Since $D$ commutes with
$\widetilde U_q$, Clifford invariance and tensor
multiplicativity give
\begin{align}
    F_\alpha(\widetilde U_q|\psi\rangle)
    &=
    F_\alpha(\widetilde U_q|+\rangle^{\otimes n})
    \nonumber\\
    &=
    2^{n-4}F_\alpha(U_q|+\rangle^{\otimes4}).
    \label{eq:fixed-probe-full-support-moments}
\end{align}
The final expression is the same for $q=A,B$ by
Eq.~\eqref{eq:plus-collision-moments}.
This proves the theorem in both cases.
\end{proof}

The theorem also rules out universal identification from any
quantity determined by the same global moment profile, including
the corresponding stabilizer R\'enyi entropies. It does not
assert that a fixed probe contains no hierarchy information:
it establishes that distinct levels can produce identical data.

\begin{remark}[Global moments of the Choi state]
\label{rem:choi-moment-collision}
The nonstabilizerness of Choi states has
been studied as a resource governing
the verification of unitary quantum
processes~\cite{LeoneOlivieroHamma2023Fidelity}.
Moreover, entangled stabilizer inputs
provide a natural setting for quantifying
the magic generated by unitary operations
~\cite{HouCaoYang2026MagicInjection}.

Nevertheless, the four-qubit collision also persists if one records global
moments of the normalized Choi state.
For a diagonal $n$-qubit gate,
\begin{equation}
    |J_U\rangle
    :=2^{-n/2}\sum_b e^{2\pi i\theta(b)}|b,b\rangle
    =
    C_{\mathrm{copy}}
    \bigl(U|+\rangle^{\otimes n}\otimes|0\rangle^{\otimes n}\bigr),
    \label{eq:choi-plus-encoding}
\end{equation}
where $C_{\mathrm{copy}}$ consists of CNOTs from the first
register to the second. Therefore
\begin{equation}
    F_\alpha(J_U)=2^nF_\alpha(U|+\rangle^{\otimes n}),
    \qquad
    M_\alpha(J_U)=M_\alpha(U|+\rangle^{\otimes n}).
    \label{eq:choi-plus-moments}
\end{equation}
Thus Choi encoding followed by global-moment readout does not
distinguish the pair in
Lemma~\ref{lem:four-qubit-moment-collision}.
\end{remark}

To obtain a positive identification result, we next vary the
input while retaining its label. For a uniform affine
stabilizer state $|A\rangle$, the recorded datum is
\begin{equation}
    R_U(A):=F_2(U|A\rangle).
    \label{eq:labelled-response-preview}
\end{equation}
Section~\ref{sec:affine-probes} shows that responses on affine
supports of dimension at most three determine every
stabilizer-input $F_2$ response.
Section~\ref{sec:affine-identifiability} then proves that,
for diagonal gates belonging to a finite level of the
Clifford hierarchy, this labelled family identifies
every non-Clifford hierarchy level.
\section{Completeness of Three-Dimensional Stabilizer Probes}
\label{sec:affine-probes}

Section~\ref{sec:scalar-bottleneck} shows that a fixed stabilizer
probe does not suffice for universal hierarchy identification.
We now allow the input to vary and ask which probes are needed
to determine all stabilizer-input $F_2$ responses.

We show that uniform affine stabilizer states supported on
lines, planes, and cubes suffice. The argument has three steps:
the response to a stabilizer state depends only on its support;
the response on an affine support is a Gowers $U^3$ correlation;
and each term in this correlation lies in an affine subspace
of dimension at most three. We then show that supports of
dimension at most two do not suffice.

Throughout this section, $U_\vartheta$ may be an arbitrary
diagonal unitary. Membership in a finite level of the Clifford
hierarchy is not assumed. Here and in the following sections we
write $\vartheta$ for a generic diagonal phase function; it plays
the same role as $\theta$ in Eq.~\eqref{eq:diagonal-gate}, and the
two symbols denote the same kind of object.

\subsection{Reduction to Uniform Affine Stabilizer States}
\label{subsec:uniform-affine-reduction}

We first show that the global Pauli moments of the output
depend only on the affine support of the stabilizer input.

\begin{proposition}[Stabilizer-probe phase reduction]
\label{prop:stabilizer-phase-reduction}
If $|\psi\rangle$ is a pure stabilizer state with computational-basis
support $A$, there is a diagonal Clifford $D$ on all $n$ qubits such that
$|\psi\rangle=e^{i\gamma}D|A\rangle$. Consequently, for every diagonal $U$,
\begin{equation}
 F_\alpha(U|\psi\rangle)=F_\alpha(U|A\rangle)
 \qquad(\alpha\ge2).
 \label{eq:stabilizer-probe-moment-reduction}
\end{equation}
Indeed, their complete multisets of squared Hermitian Pauli expectations
agree.
\end{proposition}

\begin{proof}
By Corollary~\ref{cor:stabilizer-diagonal-clifford},
$|\psi\rangle=e^{i\gamma}D|A\rangle$ for a diagonal
Clifford $D$. Since $U$ and $D$ commute,
\begin{equation}
    U|\psi\rangle=e^{i\gamma}DU|A\rangle.
    \label{eq:stabilizer-phase-reduction-commutation}
\end{equation}
Clifford conjugation permutes Hermitian Pauli operators
up to signs. Thus $U|\psi\rangle$ and $U|A\rangle$
have the same multiset of squared Pauli expectations,
and hence the same global Pauli moments.
\end{proof}

It therefore suffices to consider the uniform affine
stabilizer states $|A\rangle$ defined in
Eq.~\eqref{eq:prelim-uniform-affine-state}.
For the remainder of this section, we study the response
$R_{U_\vartheta}(A)=F_2(U_\vartheta|A\rangle)$ as a function
of the affine support $A$.

% \subsection{Second stabilizer R\'enyi entropy and Gowers \texorpdfstring{$U^3$}{U3} structure}
\subsection{Affine Responses as Gowers
\texorpdfstring{$U^3$}{U3} Correlations}
\label{subsec:m2-u3-structure}

We write $e(t):=\exp(2\pi i t)$.

To compare responses on different affine supports, we need
an expression that makes their dependence on the support
explicit. The known relation between $F_2$ and the Gowers
$U^3$ norm provides such an expression.

The $F_2$ moment has an established higher-order Fourier
interpretation ~\cite{ArunachalamDutt2025,TarabungaEtAl2025}. For
$f:\F_2^q\to\mathbb C$, our normalized convention is
\begin{equation}
 \begin{aligned}
 \|f\|_{U^3}^8
 &:=\mathbb E_{y,h_1,h_2,h_3\in\F_2^q}\\[-1mm]
 &\quad\prod_{\omega\in\{0,1\}^3}
       \mathcal C^{|\omega|}f(y+\omega\cdot h),
 \end{aligned}
 \label{eq:u3-definition}
\end{equation}
where $\mathcal C$ denotes complex conjugation. Averages include zero
and linearly dependent directions.

\begin{theorem}[Pure-state $M_2$--$U^3$ identity]
\label{thm:pure-state-m2-u3}
For any normalized pure state
$|\varphi\rangle=\sum_b\varphi(b)|b\rangle$, put
\begin{equation}
 f_\varphi(b):=\sqrt{2^n}\,\varphi(b),
 \qquad \mathbb E_b|f_\varphi(b)|^2=1.
 \label{eq:normalized-wavefunction}
\end{equation}
Then
\begin{equation}
 \begin{aligned}
 F_2(\varphi)&=2^n\|f_\varphi\|_{U^3}^8,\\
 M_2(\varphi)&=-8\log_2\|f_\varphi\|_{U^3}.
 \end{aligned}
 \label{eq:general-pure-state-m2-u3}
\end{equation}
\end{theorem}
\begin{proof}
Set $D_xf(b)=f(b)\overline{f(b+x)}$ and
$\widehat h(z)=2^{-n}\sum_b h(b)(-1)^{z\cdot b}$. The Hermitian Pauli
convention gives
\begin{equation}
 \langle\varphi|P(x,z)|\varphi\rangle
 =i^{\langle x,z\rangle_{\mathbb Z}}\widehat{D_xf_\varphi}(z).
 \label{eq:general-state-pauli-walsh}
\end{equation}
The unit-modulus prefactor disappears from the fourth power of the
magnitude. Fourier orthogonality and the Gowers derivative recursion yield
\begin{equation}
 \begin{aligned}
 F_2(\varphi)
 &=\sum_x\sum_z|\widehat{D_xf_\varphi}(z)|^4\\
 &=\sum_x\|D_xf_\varphi\|_{U^2}^4
 =2^n\|f_\varphi\|_{U^3}^8 .
 \end{aligned}
 \label{eq:pure-state-u3-proof}
\end{equation}
The definition of $M_2$ proves the second identity.
\end{proof}

We now apply this identity to a uniform affine stabilizer
state. Let $A=a+V$ have dimension $q$, and let
$M\in\mathbb F_2^{n\times q}$ have columns forming a basis
of $V$. Define
\begin{equation}
    f_{\vartheta,A}(y)
    :=e^{2\pi i\vartheta(a+My)},
    \qquad y\in\mathbb F_2^q.
    \label{eq:restricted-phase-function}
\end{equation}
This function records the phase of the output on the
chosen affine support.

\begin{proposition}[Affine $F_2$--$U^3$ correspondence]
\label{prop:affine-f2-u3}
For every nonempty affine $A=a+V\subseteq\F_2^n$ and every phase
$\vartheta:\F_2^n\to\mathbb R/\mathbb Z$,
\begin{equation}
 F_2(U_\vartheta|A\rangle)
 =2^n\|f_{\vartheta,A}\|_{U^3}^8,
 \label{eq:affine-f2-u3}
\end{equation}
and
\begin{equation}
 M_2(U_\vartheta|A\rangle)
 =-8\log_2\|f_{\vartheta,A}\|_{U^3}.
 \label{eq:affine-m2-u3}
\end{equation}
\end{proposition}
\begin{proof}
If $q=\dim A$, the normalized amplitude function
$f_{U_\vartheta|A\rangle}$ is
$\sqrt{2^{n-q}}\,1_Ae(\vartheta)$. A Gowers tuple contributes only when
$b\in A$ and all three directions lie in $V$. This event has probability
$2^{-4(n-q)}$, which cancels the eight amplitude factors
$2^{4(n-q)}$. The remaining average is the normalized Gowers average
on $A$. Apply Theorem~\ref{thm:pure-state-m2-u3}.
\end{proof}

\subsection{Completeness of Lines, Planes, and Cubes}
\label{subsec:affine-completeness}

We now show that responses on lines, planes, and cubes
determine the response on every affine support.
The key observation is that each tuple in the $U^3$
correlation spans an affine subspace of dimension at most three.

Write $\rho_\vartheta(A)=F_2(U_\vartheta|A\rangle)/2^n$. Clearing the
four averaging denominators gives
\begin{equation}
 \begin{aligned}
 G_\vartheta(A)&:=|A|^4\rho_\vartheta(A)\\
 &=\sum_{\substack{b\in A\\h_1,h_2,h_3\in V}}
                    W_\vartheta(b;h_1,h_2,h_3),
 \end{aligned}
 \label{eq:G-affine-response}
\end{equation}
where
\begin{equation}
 W_\vartheta(b;\mathbf h)
 :=\prod_{\omega\in\{0,1\}^3}
         e\big((-1)^{|\omega|}\vartheta(b+\omega\cdot\mathbf h)\big).
 \label{eq:affine-gowers-summand}
\end{equation}
Although a tuple has eight corners, their affine hull is
$b+\operatorname{span}\{h_1,h_2,h_3\}$, of dimension at most three.
For $B=b_0+V_B$, define its exact-hull contribution by
\begin{equation}
 P_\vartheta(B):=
 \sum_{\substack{b\in B,\ \mathbf h\in V_B^3\\
                 \operatorname{span}\{h_1,h_2,h_3\}=V_B}}
                         W_\vartheta(b;\mathbf h).
 \label{eq:affine-exact-hull-primitive}
\end{equation}
This definition depends only on $B$ and $\vartheta|_B$. In particular,
$P_\vartheta(\{b\})=1$, and $P_\vartheta(B)=0$ if $\dim B>3$.
The contributions are real, but need not be nonnegative.

\begin{theorem}[Line--plane--cube completeness]
\label{thm:affine-three-skeleton}
For an arbitrary diagonal phase, the complete labelled affine $F_2$
response function is determined exactly by its values on lines, planes,
and cubes. More precisely, for every affine $A$,
\begin{equation}
 G_\vartheta(A)=
 \sum_{\substack{B\subseteq A,\ B\ {\rm affine}\\\dim B\le3}}
                   P_\vartheta(B).
 \label{eq:primitive-decomposition}
\end{equation}
For $\dim B\le3$, its contribution is recovered recursively by
\begin{equation}
 P_\vartheta(B)=G_\vartheta(B)
       -\sum_{\substack{C\subsetneq B\\C\ {\rm affine}}}P_\vartheta(C),
 \label{eq:affine-primitive-recursion}
\end{equation}
or explicitly by
\begin{equation}
 \begin{aligned}
 P_\vartheta(B)&=\sum_{\substack{C\subseteq B\\C\ {\rm affine}}}
                   (-1)^r2^{r(r-1)/2}G_\vartheta(C),\\
 r&=\dim B-\dim C .
 \end{aligned}
 \label{eq:affine-primitive-inversion}
\end{equation}
Thus equality on all labelled lines, planes, and cubes is equivalent to
equality on every affine support. The result holds for
arbitrary diagonal unitaries.
\end{theorem}
\begin{proof}
Partition the tuples in Eq.~\eqref{eq:G-affine-response} by their unique
affine hull. This proves Eq.~\eqref{eq:primitive-decomposition}, including
all degenerate directions. Recursion subtracts the proper hulls.
The interval $[C,B]$ is the lattice of subspaces of $V_B/V_C$; its
M\"obius coefficient is $(-1)^r2^{r(r-1)/2}$. Appendix~\ref{app:affine-gowers}
proves this coefficient and gives closed reconstruction formulas for
higher-dimensional responses. Point responses are the known constant
$2^n$, so need no measurement.
\end{proof}

The dimension cutoff here reflects the three Gowers directions, rather than
the number of physical qubits. The decomposition is an elementary
incidence consequence of the known identity; its significance here is
the exact comparison of observation families. 
More precisely, the decomposition shows that the
$F_2$ response on any affine subspace is determined
by the responses on its affine lines, planes, and cubes. Boolean Gowers norms
and their hyperplane restrictions have also been studied in
Ref.~\cite{KumarMandalGangopadhyay2023}.
The decomposition does not assert
injectivity of the phase or of a hierarchy label.

Combining Theorem~\ref{thm:affine-three-skeleton} with
Proposition~\ref{prop:stabilizer-phase-reduction} gives
completeness for all pure stabilizer inputs.

\begin{corollary}[Completeness for pure stabilizer inputs]
\label{cor:all-stabilizer-three-skeleton}
For a single diagonal unitary, the family of all global $F_2$ responses
to pure stabilizer inputs contains exactly the information in the complete labelled
family of line, plane, and cube responses.
\end{corollary}
Every entry in the larger family reduces to its support, and every
small probe state $|A\rangle$ is itself a stabilizer state. The result
covers arbitrary known stabilizer preparation followed by one ordinary
use of the diagonal gate. It does not cover nonstabilizer inputs or
interleaved uses. Proposition~\ref{prop:stabilizer-phase-reduction}
holds for every global moment, but line--plane--cube completeness is
claimed only for $F_2$.

\subsection{Necessity of Three-Dimensional Supports}
\label{subsec:affine-support-necessity}

We now show that responses on lines and planes alone
do not determine all stabilizer-input $F_2$ responses.

\begin{proposition}[Sharpness of support dimension three]
\label{prop:affine-dimension-sharpness}
For $n\ge4$, let $U$ and $V$ have phases
$\vartheta_U=b_1b_2b_3/2$ and
$\vartheta_V=b_1b_2b_3b_4/2$. Their intrinsic levels are three and four.
Every pure stabilizer probe with support dimension at most two gives
$F_2(U|\psi\rangle)=F_2(V|\psi\rangle)=2^n$. On
$B=\{(b_1,b_2,b_3,0,\ldots,0)\}$, however,
\begin{equation}
 F_2(U|B\rangle)=\frac{11}{32}2^n,
 \qquad F_2(V|B\rangle)=2^n.
 \label{eq:affine-dimension-sharpness}
\end{equation}
\end{proposition}
\begin{proof}
A Boolean function on at most two binary coordinates has degree at most
two. Both restricted half-valued phases therefore generate encoded
diagonal Cliffords. Phase reduction extends this observation to every
stabilizer phase on the same support. On $B$, $V$ is the identity and
$U$ is CCZ. For a linearly independent triple of directions, the
third derivative of $b_1b_2b_3$ is one; for a dependent triple it is
zero. There are $8|\mathrm{GL}(3,2)|=8\cdot168=1344$ negative terms
out of $8^4=4096$. Thus
$\rho_{\vartheta_U}(B)=(4096-2\cdot1344)/4096=11/32$.
This CCZ value also appears in Bu--Gu--Jaffe
~\cite[Example 33]{BuGuJaffe2025}.
\end{proof}
Thus responses on supports of dimension at most two do
not determine all stabilizer-input $F_2$ responses.
Together with
Corollary~\ref{cor:all-stabilizer-three-skeleton}, this
shows that support dimension three is sufficient and,
in general, necessary. This statement concerns support
dimension rather than the number of probes.

The next section asks what these responses reveal about
the gate. For diagonal gates belonging to a finite level
of the Clifford hierarchy, we show that they determine
every non-Clifford hierarchy level.

\section{Identifying the Hierarchy Level from Stabilizer Entropy}
\label{sec:affine-identifiability}

Section~\ref{sec:affine-probes} shows that responses on
affine lines, planes, and cubes determine every
stabilizer-input $F_2$ response. We now ask whether these
data determine the intrinsic hierarchy level of the gate.
Throughout this section, the unknown diagonal gate is
assumed to belong to a finite level of the Clifford
hierarchy.

For $0\le q\le n$, let
\begin{equation}
    \mathfrak A_q(n)
    :=
    \{A\subseteq\mathbb F_2^n:
      A\text{ is affine and }\dim A=q\},
    \qquad
    \mathfrak A_{\le3}(n)
    :=
    \bigcup_{q=1}^{\min\{3,n\}}\mathfrak A_q(n).
    \label{eq:affine-probe-families}
\end{equation}
Using the uniform affine stabilizer states defined in
Eq.~\eqref{eq:prelim-uniform-affine-state}, the response data of
Eq.~\eqref{eq:main-results-data-and-target} is the labelled
response family
\begin{equation}
    \mathcal O_{\le3}(U)
    =
    \bigl(F_2(U|A\rangle)\bigr)_
    {A\in\mathfrak A_{\le3}(n)}.
    \label{eq:affine-response-family}
\end{equation}
Each value is associated with its known support $A$ and
is obtained in the observation model of
Sec.~\ref{subsec:single-use-model}.

Every diagonal Clifford gives the same response
$F_2=2^n$ on every stabilizer input. The levels $k\le2$
therefore form a single indistinguishable class in this
model. Accordingly, our target is the hierarchy label
\begin{equation}
    \lambda(U)
    :=
    \begin{cases}
        \textnormal{``$k\le2$''}, & k(U)\le2,\\
        k(U), & k(U)\ge3.
    \end{cases}
    \label{eq:hierarchy-label}
\end{equation}

Let $\mathfrak G_n^{\rm diag}$ denote the set of
$n$-qubit diagonal gates belonging to a finite level
of the Clifford hierarchy.

\begin{theorem}[Hierarchy identification from affine responses]
\label{thm:affine-hierarchy-identifiability}
For any $U,V\in\mathfrak G_n^{\rm diag}$,
\begin{equation}
    \mathcal O_{\le3}(U)=\mathcal O_{\le3}(V)
    \quad\Longrightarrow\quad
    \lambda(U)=\lambda(V).
    \label{eq:affine-hierarchy-injective}
\end{equation}
Thus the labelled responses on affine lines, planes,
and cubes determine every non-Clifford hierarchy level
exactly, while levels $k\le2$ remain one class.
\end{theorem}

Theorem~\ref{thm:affine-hierarchy-identifiability} identifies
the hierarchy label, rather than the gate itself.
Distinct gates can have identical response data.
Moreover, the theorem concerns exact identifiability;
it does not provide a bound on the classical cost of
recovering the label. We prove it by excluding identical
response data for gates with different hierarchy labels.

\subsection{Proof Strategy}
\label{subsec:identification-proof-strategy}

We prove Theorem~\ref{thm:affine-hierarchy-identifiability}
by showing that two gates with identical labelled responses
must have the same hierarchy label.

We first separate the Clifford class. Every diagonal Clifford
maps stabilizer inputs to stabilizer states and therefore
gives $F_2=2^n$ on every probe. Conversely, suppose a diagonal
gate has the same line, plane, and cube responses as a
diagonal Clifford. By
Corollary~\ref{cor:all-stabilizer-three-skeleton}, its response
on $|+\rangle^{\otimes n}$ is also $2^n$.
The output is therefore a stabilizer state with full support.
Corollary~\ref{cor:stabilizer-diagonal-clifford} then gives
\begin{equation}
    U|+\rangle^{\otimes n}
    =e^{i\gamma}D|+\rangle^{\otimes n}
    \label{eq:identification-clifford-boundary}
\end{equation}
for a diagonal Clifford $D$. Since both operators are diagonal
and $|+\rangle^{\otimes n}$ has a nonzero amplitude on every
computational-basis state, $U=e^{i\gamma}D$.
Thus the response data separate the class $k\le2$ from all
non-Clifford levels, although they cannot distinguish levels
within that class.

It remains to exclude distinct non-Clifford levels.
Suppose, towards a contradiction, that two diagonal gates
satisfy
\begin{equation}
    \mathcal O_{\le3}(U_{\vartheta_0})
    =
    \mathcal O_{\le3}(U_{\vartheta_1}),
    \qquad
    3\le K_0:=k(U_{\vartheta_0})
       <k(U_{\vartheta_1}).
    \label{eq:hypothetical-cross-level-collision}
\end{equation}
We use their reduced phase polynomials to track which
coefficient differences could account for the higher level.
The proof imposes the constraints from lines, planes,
and cubes in turn.

\paragraph{Lines determine the phase modulo quarter values.}
A line response determines the cosine of a difference of
$4\vartheta$. Taken over all labelled lines, these values
form a Gram matrix of points on the unit circle.
They therefore determine $4\vartheta$ up to a common sign
and an additive constant
(Lemma~\ref{lem:line-response-reconstruction}).
These transformations preserve the hierarchy level and
the response data, so we may align the two phases such that
\begin{equation}
    4\vartheta_1(b)=4\vartheta_0(b)\pmod1
    \qquad\text{for every }b\in\mathbb F_2^n.
    \label{eq:proof-strategy-line-alignment}
\end{equation}
Their remaining difference consequently takes values in
$\{0,1/4,1/2,3/4\}$. In particular, the line responses fix
the monomial supports and denominator exponents of all
reduced coefficients with denominator at least eight.

\paragraph{Planes constrain the remaining coefficient differences.}
We next consider the coefficients that differ by an odd
multiple of $1/4$. Plane responses impose a compatibility
condition on the Boolean function recording these
monomials. Proposition~\ref{prop:plane-degree-bound}
bounds its degree by $K_0-1$.
Thus the corresponding monomials with coefficient $1/4$
have hierarchy contributions at most $K_0$.
Any remaining hierarchy excess must involve the
half-valued coefficient difference.

This coefficientwise conclusion must be related carefully
to the pointwise phase difference. Replacing an integer
sum of monomials by its Boolean sum can produce carries
that contribute additional multiples of $1/2$.
The proof keeps track of these carries when passing to
the cube constraints.

\paragraph{Cubes exclude a difference in hierarchy level.}
Equality of the cube responses imposes a further condition
on the pointwise residual phase.
Proposition~\ref{prop:cube-rigidity} shows that the Boolean
function describing the quarter-valued component is at
most quadratic, while the Boolean function describing
the half-valued component, including the carry, has degree
greater than $K_0$.

Theorem~\ref{thm:cube-separation} then finds an affine cube
on which these residual components violate the condition
required by equal responses. This contradicts
Eq.~\eqref{eq:hypothetical-cross-level-collision} and
excludes distinct non-Clifford levels.

Table~\ref{tab:affine-response-roadmap} summarizes these
three steps, which are established in the following subsections.

\begin{table}[t]
\centering
\small
\renewcommand{\arraystretch}{1.2}
\begin{tabularx}{\linewidth}{@{}>{\raggedright\arraybackslash}p{0.13\linewidth}
                               >{\raggedright\arraybackslash}p{0.17\linewidth}
                               >{\raggedright\arraybackslash}X
                               >{\raggedright\arraybackslash}X@{}}
\toprule
Probe family & Part of the phase difference it controls & What the responses determine & What remains, and its role in the proof \\
\midrule
Lines ($\dim A=1$) &
terms of precision $2^{-m}$ with $m\ge3$ &
$4\vartheta$ up to a global sign and an additive constant
(Lemma~\ref{lem:line-response-reconstruction}); hence the supports and
precisions of all high-precision terms &
after fixing the sign and the constant, two colliding phases differ by a
quarter-valued function $\vartheta_1-\vartheta_0\in\tfrac14\mathbb Z/\mathbb Z$ \\
\addlinespace
Planes ($\dim A=2$) &
quarter-valued part ($m=2$) &
compatibility conditions on the quarter-valued difference
(Lemma~\ref{lem:plane-transfer}); its Boolean degree is bounded
(Proposition~\ref{prop:plane-degree-bound}) &
a half-valued difference ($m=1$) may remain and could still raise the
level \\
\addlinespace
Cubes ($\dim A=3$) &
half-valued part ($m=1$) &
third-order compatibility conditions; the quarter-valued part is forced
to be quadratic while the half-valued part keeps high degree
(Proposition~\ref{prop:cube-rigidity}) &
a level-changing half-valued difference violates cube compatibility on
some three-dimensional subspace (Theorem~\ref{thm:cube-separation}); no
cross-level collision survives \\
\bottomrule
\end{tabularx}
\caption{Roles of the line, plane, and cube responses in the proof of
Theorem~\ref{thm:affine-hierarchy-identifiability}. Two finite-precision phases
$\vartheta_0,\vartheta_1$ with identical labelled responses are assumed, and
each row removes one part of their possible difference, ordered by dyadic
precision $2^{-m}$. Carries between the quarter-valued and half-valued parts
are tracked throughout (Sec.~\ref{subsec:cube-response}).}
\label{tab:affine-response-roadmap}
\end{table}
% ===========================================================================
\subsection{Constraints from Line Responses}
\label{subsec:line-response}
% ===========================================================================

We first consider affine lines.  Over $\mathbb F_2^n$, every line consists
of two distinct points,
\begin{equation}
    L=\{a,b\},
    \qquad a\neq b .
\end{equation}
Thus the complete family of line responses contains one labelled scalar
for every unordered pair of computational-basis points.

For later use, define
\begin{equation}
    g(b):=4\vartheta(b)\pmod 1 .
    \label{eq:g-four-theta}
\end{equation}
Specializing Eq.~\eqref{eq:G-affine-response} to a line gives
\begin{equation}
    G_\vartheta(L)
    =
    14
    +
    2\cos\!\left[
        2\pi\bigl(g(b)-g(a)\bigr)
    \right],
    \label{eq:line-G-response}
\end{equation}
or, equivalently,
\begin{equation}
    F_2(U_\vartheta|L\rangle)
    =
    2^{n-3}
    \left\{
        7+
        \cos\!\left[
            2\pi\bigl(g(b)-g(a)\bigr)
        \right]
    \right\}.
    \label{eq:line-F2-response}
\end{equation}
Hence the line response does not reveal an oriented phase difference;
rather, it determines its cosine.

This apparent loss of orientation is the only global ambiguity at the
level of $g$.

\begin{lemma}[Reconstruction from labelled line responses]
\label{lem:line-response-reconstruction}
Let $U_\vartheta$ be a diagonal gate belonging to a finite
level of the Clifford hierarchy, and let $g=4\vartheta$.  The complete labelled family
\begin{equation}
    \left(
        F_2(U_\vartheta|L\rangle)
    \right)_{L\in\mathfrak A_1(n)}
\end{equation}
determines $g$ as a function modulo one up to
\begin{equation}
    g(b)\longmapsto
    \varepsilon g(b)+\beta,
    \qquad
    \varepsilon\in\{+1,-1\},
    \label{eq:line-global-ambiguity}
\end{equation}
where $\beta\in\mathbb R/\mathbb Z$ is independent of $b$.

Consequently, if
\begin{equation}
    \vartheta(b)
    =
    \vartheta_0
    +
    \sum_{\varnothing\neq S\subseteq[n]}
    \lambda_S M_S(b),
    \qquad
    \lambda_S=\frac{c_S}{2^{m_S}},
    \label{eq:line-canonical-phase}
\end{equation}
is its reduced phase polynomial, up to the constant
$\vartheta_0$, with $c_S$ odd, then the line responses
determine, up to the same common sign,
\begin{equation}
    4\lambda_S\pmod1
    \qquad
    \text{for every nonempty }S.
    \label{eq:line-coefficient-mod-quarter}
\end{equation}
In particular, they determine
\begin{equation}
    \left\{
        (S,m_S):
        m_S\geq3
    \right\},
    \label{eq:high-resolution-sector}
\end{equation}
and therefore every hierarchy contribution
$|S|+m_S-1$ arising from this high-precision part.
\end{lemma}

\begin{proof}
For every $b\in\mathbb F_2^n$, introduce the unit vector
\begin{equation}
    v_b
    :=
    \bigl(
        \cos 2\pi g(b),
        \sin 2\pi g(b)
    \bigr)
    \in\mathbb R^2 .
    \label{eq:line-circle-vector}
\end{equation}
Equation~\eqref{eq:line-G-response} determines
\begin{equation}
    v_a\cdot v_b
    =
    \cos\!\left[
        2\pi(g(b)-g(a))
    \right]
    \label{eq:line-Gram-entry}
\end{equation}
for every pair $a\neq b$; the diagonal entries are
$v_b\cdot v_b=1$.  The labelled line responses therefore determine the
complete Gram matrix of the collection $\{v_b\}$.

Two collections of vectors with the same Gram matrix are related by an
isometry on their linear span, which may be extended to an orthogonal
transformation in $O(2)$.  An element of $O(2)$ acting on the unit circle
is either a rotation or a rotation followed by a reflection.  These two
possibilities give
\begin{equation}
    g(b)\mapsto\varepsilon g(b)+\beta\pmod1,
\end{equation}
where $\varepsilon=\pm1$, which proves
Eq.~\eqref{eq:line-global-ambiguity}.

The additive constant affects only the global phase.  The reduced coefficients of
$g=4\vartheta$ can then be recovered by
M\"obius inversion on the Boolean lattice
of subsets of $[n]$
~\cite{Stanley2011EC}. For every nonempty
support $S$, Boolean M\"obius inversion of the reconstructed function
$g=4\vartheta$ therefore determines
\begin{equation}
    4\lambda_S\pmod1
\end{equation}
up to the same common sign.

If $m_S\geq3$, then
\begin{equation}
    4\lambda_S
    =
    \frac{c_S}{2^{m_S-2}}
    \pmod1 ,
    \label{eq:four-lambda-reduction}
\end{equation}
and, because $c_S$ is odd, this fraction is already reduced.  Its
denominator therefore determines $m_S$ uniquely.  Conversely,
\begin{equation}
    4\lambda_S=0\pmod1
    \qquad
    \text{for }m_S\leq2 .
    \label{eq:line-low-resolution-invisible}
\end{equation}
Hence the nonzero terms in the reduced phase polynomial
of $4\vartheta$ correspond precisely to those of
$\vartheta$ with $m_S\ge3$, proving
Eq.~\eqref{eq:high-resolution-sector}.
\end{proof}

When the high-precision part is nonempty, it is convenient to define
its maximal hierarchy contribution by
\begin{equation}
    K_{\geq3}(\vartheta)
    :=
    \max_{\substack{S\neq\varnothing\\m_S\geq3}}
    \bigl(|S|+m_S-1\bigr).
    \label{eq:K-high-resolution}
\end{equation}
Lemma~\ref{lem:line-response-reconstruction} shows that
$K_{\geq3}$ is completely fixed by the line responses.  Notice that
$K_{\geq3}$ refers to the terms of reduced precision $m_S\geq3$;
it need not equal the hierarchy level of the full gate, because the
maximum may instead be attained by a sufficiently high-degree term with
$m_S=1$ or $m_S=2$.

\begin{remark}[What the line responses do not reconstruct]
\label{rem:line-numerators}
The line responses determine
$\lambda_S$ only modulo $1/4$, up to the common sign in
Eq.~\eqref{eq:line-global-ambiguity}.  They therefore do not determine
the original odd numerator $c_S$ in general.  For example,
$\frac{1}{16}z$ and $\frac{5}{16}z$
have the same image after multiplication by four modulo one:
\begin{equation}
    4\left(\frac{1}{16}\right)
    \equiv
    4\left(\frac{5}{16}\right)
    \equiv
    \frac14
    \pmod1 .
\end{equation}
This ambiguity is immaterial for hierarchy identification, since both
coefficients have the same reduced precision.
\end{remark}

We now return to the hypothetical cross-level collision introduced above.
Suppose
\begin{equation}
    \mathcal O_{\le3}(U_{\vartheta_0})
    =
    \mathcal O_{\le3}(U_{\vartheta_1}) .
\end{equation}
Their line responses are therefore identical.  By
Lemma~\ref{lem:line-response-reconstruction}, after applying the harmless
global sign and additive-constant freedom to one candidate, we may choose
representatives satisfying
\begin{equation}
    4\vartheta_1(b)
    =
    4\vartheta_0(b)
    \pmod1
    \qquad
    \text{for every }b\in\mathbb F_2^n .
    \label{eq:line-aligned-phases}
\end{equation}
Thus their residual difference
\begin{equation}
    \delta\vartheta
    :=
    \vartheta_1-\vartheta_0
\end{equation}
obeys
\begin{equation}
    4\,\delta\vartheta(b)=0\pmod1 ,
\end{equation}
and is therefore pointwise quarter-valued,
\begin{equation}
    \delta\vartheta(b)
    \in
    \left\{
        0,\frac14,\frac12,\frac34
    \right\}
    \pmod1 .
    \label{eq:quarter-valued-residual}
\end{equation}

The line responses have therefore removed every ambiguity visible in the
high-precision part.  Any remaining cross-level collision must be
carried by the quarter- and half-valued components that are annihilated
by multiplication by four.  The plane responses provide the next
constraint on this residual ambiguity.

% ===========================================================================

\subsection{Constraints from Plane Responses}
\label{subsec:plane-response}
% ===========================================================================

We continue with the aligned phases from
Eq.~\eqref{eq:line-aligned-phases}.
The plane responses constrain the remaining
quarter-valued difference.
\begin{equation}
    4\vartheta_1(b)
    =
    4\vartheta_0(b)
    \pmod 1
    \qquad
    \forall b\in\mathbb F_2^n .
    \label{eq:plane-line-alignment}
\end{equation}
Write their reduced phase polynomials as
\begin{equation}
    \vartheta_j(b)
    =
    \vartheta_{j,0}
    +
    \sum_{\varnothing\neq S\subseteq[n]}
    \lambda^{(j)}_S M_S(b),
    \qquad j\in\{0,1\}.
    \label{eq:plane-canonical-phases}
\end{equation}
Since Boolean M\"obius inversion is integral,
Eq.~\eqref{eq:plane-line-alignment} implies
\begin{equation}
    \lambda^{(1)}_S-\lambda^{(0)}_S
    \in
    \left\{
        0,\frac14,\frac12,\frac34
    \right\}
    \pmod1
    \label{eq:quarter-coefficient-difference}
\end{equation}
for every nonempty support $S$.

We isolate the denominator-four part of this residual by defining
\begin{equation}
    h_S
    :=
    \begin{cases}
        0,
        &
        \lambda^{(1)}_S-\lambda^{(0)}_S
        \in\{0,\frac12\}\pmod1,
        \\[1mm]
        1,
        &
        \lambda^{(1)}_S-\lambda^{(0)}_S
        \in\{\frac14,\frac34\}\pmod1 ,
    \end{cases}
    \label{eq:hS-def}
\end{equation}
and the Boolean function
\begin{equation}
    H(b)
    :=
    \bigoplus_{\varnothing\neq S\subseteq[n]}
    h_S M_S(b).
    \label{eq:quarter-selector}
\end{equation}

The Boolean function $H$ records which monomial
coefficients differ by an odd multiple of $1/4$.
To use this coefficient information in the response
identities, we must distinguish ordinary addition of
monomials from Boolean addition.

For example,
\begin{equation}
    \frac{b_1+b_2}{4}
    =
    \frac{b_1\oplus b_2}{4}
    +\frac{b_1b_2}{2}
    \pmod1.
    \label{eq:quarter-phase-carry-example}
\end{equation}
Thus replacing an ordinary sum by its Boolean sum
introduces a half-valued carry.

After removing the relative constant, write each
coefficient difference as
\begin{equation}
    \lambda_S^{(1)}-\lambda_S^{(0)}
    =\frac{h_S}{4}+\frac{j_S}{2}\pmod1,
    \qquad h_S,j_S\in\{0,1\}.
    \label{eq:residual-coefficient-bits}
\end{equation}
Define the integer-valued polynomials
\begin{equation}
    A_H(b):=\sum_S h_SM_S(b),
    \qquad
    A_J(b):=\sum_S j_SM_S(b).
    \label{eq:residual-integer-polynomials}
\end{equation}
Then
$\delta\vartheta=A_H/4+A_J/2\pmod1$,
whereas $H=A_H\bmod2$.
Writing $J=A_J\bmod2$, define
\begin{equation}
    C_H:=\frac{A_H-H}{2}\bmod2,
    \qquad
    K_{\rm pt}:=J\oplus C_H.
    \label{eq:pointwise-carry-definition}
\end{equation}
Here Boolean functions are interpreted as taking values
in $\{0,1\}$ when used in ordinary arithmetic.
We therefore obtain the pointwise decomposition
\begin{equation}
    \delta\vartheta
    =\frac{H}{4}+\frac{K_{\rm pt}}{2}\pmod1.
    \label{eq:pointwise-residual-decomposition}
\end{equation}
The function $K_{\rm pt}$ includes both the original
half-valued coefficient difference and the carry.
The symbol $K_{\rm pt}$ denotes a Boolean function on
$\mathbb F_2^n$; it is not an integer and is distinct from the
intrinsic hierarchy levels $K$ and $K_0$.
Further details appear in Lemma~\ref{lem:app-carry}.

Recall the affine parity from
Eq.~\eqref{eq:prelim-affine-parity}:
\begin{equation}
    \sigma_q(F;B)=\bigoplus_{b\in B}F(b).
    \label{eq:sigma-q-def}
\end{equation}
For a plane $A$, the condition $\sigma_2(H;A)=1$
means that $A$ is $H$-active, or equivalently that
$H|_A$ has a nonzero quadratic term.

Let $P_\vartheta(A)$ be the contribution defined in
Eq.~\eqref{eq:affine-exact-hull-primitive}. For a plane $A$, subtract the phase-independent background
and define the \emph{centered plane contribution}

\begin{equation}
    Q_2^\vartheta(A)
    :=
    P_\vartheta(A)-96 .
    \label{eq:centered-plane-primitive}
\end{equation}

The effect of the residual denominator-four component on this quantity is
particularly simple.

\begin{lemma}[Plane transfer]
\label{lem:plane-transfer}
Let $\vartheta_0$ and $\vartheta_1$ satisfy
Eq.~\eqref{eq:plane-line-alignment}, and let $H$ be the Boolean function defined in
Eq.~\eqref{eq:quarter-selector}. Then, for every affine plane
$A\subseteq\mathbb F_2^n$,
\begin{equation}
    Q_2^{\vartheta_1}(A)
    =
    (-1)^{\sigma_2(H;A)}
    Q_2^{\vartheta_0}(A).
    \label{eq:plane-transfer}
\end{equation}
The residual half-valued component does not affect the centered plane
contribution.
\end{lemma}

The transfer law shows that the plane response retains only one bit of the
quarter-valued modification: whether its affine parity on the plane is
even or odd.  Since the two candidates have identical labelled affine
responses, their plane contributions coincide.  Hence
\begin{equation}
    Q_2^{\vartheta_1}(A)
    =
    Q_2^{\vartheta_0}(A),
\end{equation}
and Eq.~\eqref{eq:plane-transfer} immediately gives
\begin{equation}
    \sigma_2(H;A)=1
    \quad\Longrightarrow\quad
    Q_2^{\vartheta_0}(A)=0 .
    \label{eq:plane-compatibility}
\end{equation}

We call a plane satisfying $\sigma_2(H;A)=1$ an
\emph{$H$-active plane}.  Equation~\eqref{eq:plane-compatibility}
therefore states that every $H$-active plane must have a vanishing
centered contribution.  This is the plane-compatibility condition.

Importantly, Eq.~\eqref{eq:plane-compatibility} does not reconstruct the
function $H$.  Rather, it restricts which Boolean functions can remain
compatible with the observed plane responses.  The resulting global
constraint is the following.

\begin{proposition}[Degree bound from plane compatibility]
\label{prop:plane-degree-bound}
Let $H:\mathbb F_2^n\rightarrow\mathbb F_2$ satisfy
\begin{equation}
    \sigma_2(H;A)=1
    \quad\Longrightarrow\quad
    Q_2^\vartheta(A)=0
    \label{eq:plane-bound-hypothesis}
\end{equation}
for every affine plane $A$.

If the high-precision part of $\vartheta$ is nonempty, then
\begin{equation}
    \deg H
    \leq
    K_{\geq3}(\vartheta)-1 .
    \label{eq:plane-degree-high}
\end{equation}
If the high-precision part is empty, then
\begin{equation}
    \deg H\leq1 .
    \label{eq:plane-degree-empty}
\end{equation}
Here $\deg H$ denotes the algebraic degree of the Boolean function $H$.
\end{proposition}

The proof uses the exact normal form of a vanishing plane contribution
together with the dyadic parity constraints inherited from the
line-reconstructed function $4\vartheta$.  We defer these technical
steps to Theorem~\ref{thm:app-plane-degree} in
Appendix~\ref{app:line-plane}. Apply it to the high-precision part
alone, which has the same $4\vartheta$; when that part is empty,
$4\vartheta$ is constant and no plane has vanishing centered
contribution $Q_2^\vartheta(A)=0$.

We now apply Proposition~\ref{prop:plane-degree-bound} to the
hypothetical cross-level collision
\begin{equation}
    3\leq
    K_0:=k(U_{\vartheta_0})
    <
    k(U_{\vartheta_1}).
    \label{eq:plane-cross-level}
\end{equation}
If the high-precision part of $\vartheta_0$ is nonempty, then it
consists entirely of canonical terms already present in the lower-level
candidate, and therefore
\begin{equation}
    K_{\geq3}(\vartheta_0)\leq K_0 .
\end{equation}
Equation~\eqref{eq:plane-degree-high} gives
\begin{equation}
    \deg H\leq K_0-1 .
\end{equation}
If the high-precision part is empty,
Eq.~\eqref{eq:plane-degree-empty} instead gives
$\deg H\leq1\leq K_0-1$.  Thus in either case,
\begin{equation}
    \deg H\leq K_0-1 .
    \label{eq:plane-H-final-bound}
\end{equation}

A canonical quarter-valued term
    $\frac{1}{4}M_S$
has reduced dyadic precision $m=2$ and therefore contributes
\begin{equation}
    |S|+m-1
    =
    |S|+1
\end{equation}
to the diagonal Clifford-hierarchy level.  Since every support selected
by $H$ satisfies $|S|\leq\deg H$, Eq.~\eqref{eq:plane-H-final-bound}
implies
\begin{equation}
    |S|+1
    \leq K_0 .
\end{equation}

Thus the monomials selected by $H$, when assigned
coefficient $1/4$, contribute at most level $K_0$.
Any remaining hierarchy excess must involve the
half-valued coefficient difference.

The cube responses act on the pointwise decomposition
in Eq.~\eqref{eq:pointwise-residual-decomposition}.
The next step therefore accounts for the carry when
relating this coefficientwise conclusion to the degree
of $K_{\rm pt}$.
% ===========================================================================
% \subsection{Cube responses: elimination of the residual half-valued ambiguity}
\subsection{Separation by Cube Responses}
\label{subsec:cube-response}
% ===========================================================================
We now use cube responses to constrain the pointwise
residual in Eq.~\eqref{eq:pointwise-residual-decomposition}. Our goal is to find a cube whose response must differ
between the two candidate gates.

For any Boolean function $F$ and affine cube $C$, the cube contribution obeys
the half-phase transfer rule
\begin{equation}
    P_{\vartheta+F/2}(C)
    =
    (-1)^{\sigma_3(F;C)}
    P_\vartheta(C).
    \label{eq:cube-half-transfer}
\end{equation}
Thus $\sigma_3(F;C)$ controls the sign acquired by the cube contribution
under a pointwise half-valued phase.

Applying Eq.~\eqref{eq:cube-half-transfer} to the two candidates remaining
after the line and plane reductions, equality of their labelled cube
responses implies
\begin{equation}
    P_{\vartheta_0}(C)
    =
    (-1)^{\sigma_3(K_{\rm pt};C)}
    P_{\vartheta_0+H/4}(C),
    \label{eq:cube-collision-identity}
\end{equation}
for every affine cube $C$. Here the common half-valued component of the two phases cancels from the
relative comparison.  Equation~\eqref{eq:cube-collision-identity} is the
remaining compatibility condition imposed by identical cube responses.

There are two local branches.  If $\sigma_3(K_{\rm pt};C)=0$, then
\begin{equation}
    P_{\vartheta_0}(C)
    =
    P_{\vartheta_0+H/4}(C),
\end{equation}
whereas if $\sigma_3(K_{\rm pt};C)=1$, then
\begin{equation}
    P_{\vartheta_0}(C)
    =
    -
    P_{\vartheta_0+H/4}(C).
    \label{eq:K-active-cube-condition}
\end{equation}
We call a cube with $\sigma_3(K_{\rm pt};C)=1$ \emph{$K_{\rm pt}$-active}.  On such a cube,
Eq.~\eqref{eq:K-active-cube-condition} is equivalently
\begin{equation}
    P_{\vartheta_0}(C)
    +
    P_{\vartheta_0+H/4}(C)
    =
    0 .
    \label{eq:K-active-collision}
\end{equation}
Consequently, it is enough to exhibit a single $K_{\rm pt}$-active cube for which
this sum is nonzero.

Before doing so, the cube constraints provide one further rigidity
property that is not available from the plane responses alone.

\begin{proposition}[Cube rigidity]
\label{prop:cube-rigidity}
Assume that the labelled line, plane, and cube responses of
$U_{\vartheta_0}$ and $U_{\vartheta_1}$ coincide and that
\begin{equation}
    3\leq
    K_0:=k(U_{\vartheta_0})
    <
    k(U_{\vartheta_1}) .
    \label{eq:cube-cross-level}
\end{equation}
Then the residual functions obtained above satisfy
\begin{equation}
    \deg H\leq2,
    \qquad
    \deg K_{\rm pt}>K_0 .
    \label{eq:cube-rigidity-degrees}
\end{equation}
In particular, the quarter-valued residual is at most quadratic, whereas
the hierarchy excess remains present in the pointwise half-valued
residual.
\end{proposition}

The first conclusion strengthens the plane bound
$\deg H\leq K_0-1$: compatibility with the cube responses
forces the Boolean function $H$ to have degree at most two.
The second conclusion states
that the conversion to the pointwise half-valued residual does not remove
the high-degree component responsible for the assumed hierarchy excess.
The residual degree bounds, including the $K_0=3$
carry-rank restriction, are established in the first
part of the proof of Theorem~\ref{thm:app-identification}
in Appendix~\ref{app:cube-rigidity}.

The inequality $\deg K_{\rm pt}>K_0$ allows the remaining ambiguity to be localized.
There exists an affine subspace of dimension $K_0+1$, $W\subseteq\mathbb F_2^n$
such that
\begin{equation}
    \sigma_{K_0+1}(K_{\rm pt};W)=1 .
    \label{eq:critical-flat}
\end{equation}
Equivalently, the restriction $K_{\rm pt}|_W$ has full Boolean degree $K_0+1$.
We refer to $W$ as a \emph{critical subspace}.  Restriction to $W$ cannot
increase the hierarchy level, so
\begin{equation}
    k(U_{\vartheta_0|_W})\leq K_0 ,
\end{equation}
while $H|_W$ remains quadratic and continues to satisfy the plane
compatibility condition.

The final ingredient is the following separation result.

\begin{theorem}[Cube separation on a critical subspace]
\label{thm:cube-separation}
Let $W$ be an affine subspace of dimension $K_0+1$ with $K_0\geq3$.  Suppose that
\begin{equation}
    k(U_{\vartheta|_W})\leq K_0,
\end{equation}
that $H|_W$ is quadratic and satisfies
\begin{equation}
    \sigma_2(H;A)=1
    \quad\Longrightarrow\quad
    Q_2^\vartheta(A)=0
\end{equation}
for every affine plane $A\subseteq W$, and that
\begin{equation}
    \sigma_{K_0+1}(K_{\rm pt};W)=1 .
\end{equation}
Then there exists an affine cube $C\subseteq W$ such that
\begin{equation}
    \sigma_3(K_{\rm pt};C)=1,
    \qquad
    P_\vartheta(C)+P_{\vartheta+H/4}(C)\neq0 .
    \label{eq:separating-cube}
\end{equation}
\end{theorem}

Theorem~\ref{thm:cube-separation} is the nontrivial rigidity statement in
the cube stage.  Its proof combines the affine geometry of the cube
contributions with the dyadic restrictions imposed by
$k(U_\vartheta)\leq K_0$.  The complete argument is Theorem~\ref{thm:app-robust} in
Appendix~\ref{app:cube-rigidity}.

We can now exclude the hypothetical cross-level collision.  Apply
Theorem~\ref{thm:cube-separation} to the critical subspace
$W$ of Eq.~\eqref{eq:critical-flat}.  It yields a cube $C\subseteq W$
for which
\begin{equation}
    \sigma_3(K_{\rm pt};C)=1
\end{equation}
and
\begin{equation}
    P_{\vartheta_0}(C)
    +
    P_{\vartheta_0+H/4}(C)
    \neq0 .
    \label{eq:separation-nonzero}
\end{equation}
However, because the two gates were assumed to have identical labelled
cube responses, Eq.~\eqref{eq:K-active-collision} requires on the same
cube
\begin{equation}
    P_{\vartheta_0}(C)
    +
    P_{\vartheta_0+H/4}(C)
    =
    0 ,
    \label{eq:separation-zero}
\end{equation}

This is a contradiction. Together with the Clifford case
established in
Sec.~\ref{subsec:identification-proof-strategy}, this
completes the proof of
Theorem~\ref{thm:affine-hierarchy-identifiability}.

The theorem establishes identification from the complete
labelled response family. The next section gives an
adaptive randomized procedure with a query bound that
is linear in the register size at each fixed hierarchy
level.
% ===========================================================================
\section{A Randomized Algorithm for Hierarchy Identification}
\label{sec:efficient-protocol}
% ===========================================================================

Theorem~\ref{thm:affine-hierarchy-identifiability} shows that
the complete family of line, plane, and cube responses
determines the non-Clifford hierarchy level. We now ask
how many exact responses are needed to identify this level
without querying the entire family.

Our algorithm tests candidate levels $s=3,4,\ldots$ in
increasing order, after first checking whether the gate
is Clifford. At each threshold, it samples random affine
supports and looks for a response that excludes every
gate of level at most $s$. Such a rejection is conclusive;
failure to reject in one trial is not. Repeating the test
makes premature termination unlikely.

The resulting algorithm requires no prior upper bound
on the hierarchy level. For a gate of level $K$, its
query count is linear in $n$ at fixed $K$ and error
tolerance, with a doubly exponential dependence on $K$.
The precise guarantee is stated in
Theorem~\ref{thm:cap-free-randomized-identification}.

Throughout this section, a query returns the exact global
$F_2$ response of a chosen stabilizer probe, as in
Sec.~\ref{subsec:single-use-model}. Each output state uses
one application of $U_\vartheta$. We also assume that
the exact responses admit the algebraic equality
comparisons used below. The complexity bound counts
these response queries; it does not bound classical
running time or the number of experimental shots.

\subsection{Random Restrictions and One-Sided Tests}
\label{subsec:randomized-level-tests}

Let $s\geq3$ be a candidate hierarchy level. A \emph{one-sided level test}, a test with perfect completeness in the language of property testing ~\cite{MontanaroDeWolf2013Survey,Hinsche2025CliffordTesting}, may either reject the hypothesis $k(U_\vartheta)\leq s$ or leave it
unresolved, but must never reject a gate that actually belongs to level
at most $s$. To construct such a test, we choose an affine dimension
$q\in\{1,\ldots,n\}$ uniformly at random and then sample a uniformly random affine subspace of dimension $q$ $B\subseteq\mathbb F_2^n$. The test either queries $B$ directly or queries its
affine subflats, depending on $s$ and $q$.
For a direct query on $B$, we use the rescaled response
introduced in Eq.~\eqref{eq:G-affine-response},
\begin{equation}
    G_\vartheta(B)
    :=2^{4q-n}F_2(U_\vartheta|B\rangle).
    \label{eq:protocol-rescaled-response}
\end{equation}
The prefactor is known from the chosen dimension; evaluating $G_\vartheta(B)$
requires only the permitted global $F_2$ datum. Although Eq.~\eqref{eq:affine-closed-reconstruction} also reconstructs
this response from small subflats, the protocol measures the chosen
support directly. Algebraic completeness alone gives no smaller
query count or finite-shot guarantee.

The intuition behind the sampling is that a high-level phase must
contain a nonclassical contribution that survives on some affine
support. More precisely, if $k(U_\vartheta)>s$, one can select a
reduced dyadic precision $m$ and a Boolean degree $\delta$ for which a
random affine subspace of dimension $\delta$ restricts to a phase with an odd top-degree numerator with
probability greater than $1/4$. Choosing the dimension uniformly first
therefore reaches such a subspace with probability greater than
$1/(4n)$. Neither $m$ nor $\delta$ is known to the algorithm; they
enter only the correctness proof.

\subsection{Certificates for Rejecting a Candidate Level}
\label{subsec:protocol-rejection-certificates}

We now describe how a sampled support can certify that
the hierarchy level exceeds $s$. For $s\geq4$, the test
uses two methods: exact identification of the restricted
level on small supports, and an arithmetic constraint
on a single response on large supports. The thresholds
$s=2$ and $s=3$ are handled separately.

\paragraph{Small supports: local identification.}
On a low-dimensional affine subspace, we reconstruct the
restricted hierarchy label directly.

The rank-compressed affine
decoder, applied to the restriction of $U_\vartheta$ to a $q$-dimensional affine subspace,
recovers its hierarchy label from at most
\begin{equation}
    A(q)=
    \begin{cases}
      1, & q=1,\\
      6, & q=2,\\
      5\cdot2^q-3q-2\binom q2-6, & q\geq3
    \end{cases}
    \ \leq\ 5\cdot2^q
    \label{eq:protocol-local-decoder-cost}
\end{equation}
queries. These queries probe affine subflats of $B$,
implemented on the original $n$-qubit register; every prepared output
contains one ordinary application of $U_\vartheta$. The local decoder
uses the quantitative plane-rank rigidity of the affine responses,
in addition to the identifiability theorem proved above.

Appendix~\ref{app:rank-compressed} proves the universal defect bound
and supplies the adaptive decoder and every query count.
Appendix~\ref{app:arithmetic-protocol} proves the restriction, lattice, exclusion, and unconditional level-three certificates.
% Exact access here includes a representation permitting algebraic
% equality comparisons with explicitly specified candidates.

\paragraph{Large supports: arithmetic exclusion.}

On a \emph{high-dimensional subspace}, a single response admits a different test. For
$s\geq4$ put
\begin{equation}
    L_s:=2^{s-1}, \qquad
    \zeta_{2^s}:=e^{2\pi i/2^s}.
\end{equation}
If $q\geq L_s$, every level-$\leq s$ dyadic phase $\beta$ restricted
to $B$ satisfies the cyclotomic divisibility condition
\begin{equation}
    G_\beta(B)\in256\,\mathbb Z[\zeta_{2^s}].
    \label{eq:protocol-low-level-lattice}
\end{equation}
Conversely, suppose the restricted phase can be written
\begin{equation}
    \begin{aligned}
        \vartheta|_B=\alpha_B+H_B/2^m,
        \quad \degnc\alpha_B\leq s,\quad
        \sum_{b\in B}H_B(b)\equiv1\pmod2.
    \end{aligned}
    \label{eq:protocol-activated-decomposition}
\end{equation}
with an integer-valued $H_B$.  Here $\deg_{\rm nc}$ denotes nonclassical degree,
defined in Definition~\ref{def:nonclassical-degree}. The same arithmetic analysis gives
\begin{equation}
    G_\vartheta(B)\notin256\,\mathbb Z[\zeta_{2^s}].
    \label{eq:protocol-large-flat-exclusion}
\end{equation}
Thus one scalar response on a high-dimensional subspace with such a restriction excludes
\emph{every} level-$\leq s$ candidate, without reconstructing the
unknown phase. The proof uses divisibility of low-degree dyadic
exponential sums, together with trace congruences for low-precision
perturbations and a valuation bound for higher precisions.

For an exact decision rule, the lattice condition can be replaced by
membership in the finite, publicly specified set
\begin{equation}
\begin{aligned}
    \mathcal V_{q,s}:=\biggl\{\,
       &256\sum_{j=0}^{2^{s-1}-1}v_j\zeta_{2^s}^{\,j}\in\mathbb R:\\[-1mm]
       &v_j\in\mathbb Z,\quad256|v_j|\leq2^{4q}\,\biggr\}.
\end{aligned}
    \label{eq:protocol-finite-cyclotomic-set}
\end{equation}
Every level-$\leq s$ response on a subspace with $q\geq L_s$ lies in
$\mathcal V_{q,s}$, whereas a response satisfying
Eq.~\eqref{eq:protocol-large-flat-exclusion} lies outside it.
Membership can be decided by finite exact comparisons, although no
efficient classical implementation is asserted.

As a concrete example, take $s=4$, $B=\mathbb F_2^8$, and
$\alpha(b)=\sum_{i=1}^8 b_i/16$. This is a level-four phase.
Adding the eight-body term $\prod_i b_i/2$ raises its level to eight.
For these two phases the rescaled responses happen to be integers, with
\begin{equation}
    G_\alpha(B)\equiv0,\qquad
    G_{\alpha+\prod_i b_i/2}(B)\equiv128
    \pmod{256}.
    \label{eq:protocol-eight-qubit-example}
\end{equation}
Thus a single exact scalar on this subspace rules out every level-four
candidate for the latter gate. For general dyadic phases $G$ need not
be an integer, which is why Eq.~\eqref{eq:protocol-finite-cyclotomic-set}
uses an algebraic set rather than an ordinary integer congruence.

\paragraph{The Clifford and level-three tests.}
The first two hierarchy thresholds are treated separately. At $s=2$,
a single full-support probe $|+\rangle^{\otimes n}$ gives
\begin{equation}
    F_2(U_\vartheta|+\rangle^{\otimes n})=2^n
    \quad\Longleftrightarrow\quad k(U_\vartheta)\leq2.
    \label{eq:protocol-clifford-test}
\end{equation}
For $s=3$, the appropriate one-response certificate on a randomly
chosen $q$-dimensional affine subspace is the integrality condition
\begin{equation}
    2^{2q-n}F_2(U_\vartheta|B\rangle)\in\mathbb Z.
    \label{eq:protocol-level-three-test}
\end{equation}
This condition always holds at level at most three; for every
higher-level phase, a random subspace violates it with probability greater
than $1/(4n)$. The distinct level-three test is needed because the
high-dimensional divisibility bound in
Eq.~\eqref{eq:protocol-low-level-lattice} applies only for $s\geq4$.

\paragraph{The combined test.}
\begin{proposition}[Randomized one-sided level test]
\label{prop:protocol-one-sided-test}
Fix $s\geq3$. Sample $q$ and $B$ as above. If $s=3$, reject when
Eq.~\eqref{eq:protocol-level-three-test} fails. If $s\geq4$, use
the local affine decoder and reject when its label exceeds $s$ for
$q<L_s$; for $q\geq L_s$, reject when
$G_\vartheta(B)\notin\mathcal V_{q,s}$.
Then
\begin{align}
    k(U_\vartheta)\leq s
    &\ \Longrightarrow\ \Pr(\mathrm{reject})=0,
    \notag\\
    k(U_\vartheta)>s
    &\ \Longrightarrow\ \Pr(\mathrm{reject})>\frac1{4n}.
    \label{eq:protocol-one-sided-guarantee}
\end{align}
Each trial uses one query at $s=3$, and at most
\begin{equation}
    q_s(n)\leq
    \max\!\left\{1,A\bigl(\min\{n,L_s-1\}\bigr)\right\}
    \leq 5\cdot2^{\,2^{s-1}-1}+1
    \label{eq:protocol-trial-cost}
\end{equation}
queries for $s\geq4$.
\end{proposition}

\begin{proof}
Restriction cannot increase the hierarchy level. A low-level gate
therefore passes the local decoder, the integrality test at $s=3$,
and the high-dimensional lattice test at $s\geq4$ with certainty. For a gate
above level $s$, the restriction argument gives a dimension $\delta$
for which an independently sampled $\delta$-dimensional affine subspace has the decomposition
\eqref{eq:protocol-activated-decomposition} and a restricted level
above $s$ with probability greater than $1/4$. The sampler chooses
$q=\delta$ with probability $1/n$. If $\delta<L_s$, the exact local
decoder detects the excess; otherwise
Eq.~\eqref{eq:protocol-large-flat-exclusion} detects it. At $s=3$
the integrality certificate gives the same rejection probability.
The query bound follows from Eq.~\eqref{eq:protocol-local-decoder-cost}.
\end{proof}

\subsection{Identification without a prior bound on the level}
\label{subsec:protocol-cap-free-identification}

A rejection is conclusive, but an inconclusive trial does not certify
membership: the random subspace may simply have missed the high-level
part of the phase. We therefore repeat each threshold test and scan
the levels in increasing order.

\begin{protocol}[Randomized hierarchy identification]
\label{prot:cap-free-hierarchy}
The inputs are $n$ and an error tolerance $0<\varepsilon\leq1/2$.
\begin{enumerate}
    \item \emph{Clifford test.} Perform the test in
    Eq.~\eqref{eq:protocol-clifford-test}. If it accepts, return the
    label ``$k\leq2$'' and stop.
    \item \emph{Hierarchy scan.} For $s=3,4,\ldots$, choose
    \begin{equation}
        \eta_s:=\varepsilon2^{1-s},\qquad
        R_s:=\left\lceil4n\ln(1/\eta_s)\right\rceil .
        \label{eq:protocol-repetitions}
    \end{equation}
    Run $R_s$ independent trials of
    Proposition~\ref{prop:protocol-one-sided-test}.
    \item \emph{Decision.} If at least one trial rejects, proceed
    to threshold $s+1$. Otherwise return $s$ and stop.
\end{enumerate}
\end{protocol}

\begin{algorithm}[t]
\caption{Randomized hierarchy identification without a level bound
(pseudo-code for Protocol~\ref{prot:cap-free-hierarchy}).}
\label{alg:cap-free}
\small
\textbf{Input:} register size $n$; error tolerance $0<\varepsilon\le1/2$;
single-query access to $U_\vartheta$ with exact $F_2$ readout.\\
\textbf{Output:} $\widehat\lambda\in\{\text{``$k\le2$''},3,4,\ldots\}$.
\begin{enumerate}[leftmargin=2.2em,itemsep=1pt,label=\arabic*:]
\item prepare $|+\rangle^{\otimes n}$, apply $U_\vartheta$, record $F_2$;
      \textbf{if} $F_2=2^n$ \textbf{return} ``$k\le2$''
      \hfill$\triangleright$ Eq.~\eqref{eq:protocol-clifford-test}
\item \textbf{for} $s=3,4,\ldots$ \textbf{do}
\item \quad $\eta_s\leftarrow\varepsilon2^{1-s}$;\quad
      $R_s\leftarrow\lceil4n\ln(1/\eta_s)\rceil$;\quad
      $\mathrm{rejected}\leftarrow\mathrm{false}$
\item \quad \textbf{for} $r=1,\ldots,R_s$ \textbf{do}
\item \quad\quad \textbf{if} \textsc{OneSidedTest}$(s)$ = reject
      \textbf{then} $\mathrm{rejected}\leftarrow\mathrm{true}$; \textbf{break}
\item \quad \textbf{if not} rejected \textbf{then return} $s$
\end{enumerate}
\medskip
\textbf{procedure} \textsc{OneSidedTest}$(s)$
\hfill$\triangleright$ Proposition~\ref{prop:protocol-one-sided-test}
\begin{enumerate}[leftmargin=2.2em,itemsep=1pt,label=\arabic*:]
\item sample $q$ uniformly from $\{1,\ldots,n\}$, then a uniformly random
      affine subspace of dimension $q$ $B\subseteq\mathbb F_2^n$
\item \textbf{if} $s=3$: prepare $|B\rangle$, apply $U_\vartheta$ once,
      record $F_2$;
      \textbf{return} reject \textbf{iff} $2^{2q-n}F_2\notin\mathbb Z$
      \hfill$\triangleright$ Eq.~\eqref{eq:protocol-level-three-test}
\item \textbf{else if} $q<L_s=2^{s-1}$: run the local affine decoder on
      the subflats of $B$ (at most $A(q)$ queries, Appendix~\ref{app:rank-compressed});
      \textbf{return} reject \textbf{iff} its label exceeds $s$
\item \textbf{else}: prepare $|B\rangle$, apply $U_\vartheta$ once,
      record $G_\vartheta(B)=2^{4q-n}F_2$;
      \textbf{return} reject \textbf{iff} $G_\vartheta(B)\notin\mathcal V_{q,s}$
      \hfill$\triangleright$ Eq.~\eqref{eq:protocol-finite-cyclotomic-set}
\end{enumerate}
\end{algorithm}

\begin{theorem}[Randomized identification without a level bound]
\label{thm:cap-free-randomized-identification}
Let $U_\vartheta$ be an $n$-qubit diagonal gate belonging
to a finite level of the Clifford hierarchy, with $n\geq1$,
and let $0<\varepsilon\leq1/2$.
Protocol~\ref{prot:cap-free-hierarchy} uses only single queries with exact $F_2$ readout and requires no supplied bound on
$K:=k(U_\vartheta)$. It outputs the correct hierarchy label
\begin{equation}
    \Pr\!\left[\widehat\lambda=\lambda(U_\vartheta)\right]
    \geq1-\varepsilon.
    \label{eq:protocol-success-probability}
\end{equation}
For $K\geq4$ its number of queries obeys
\begin{equation}
    Q(n,K,\varepsilon)
    \leq Cn\bigl(K+\ln(2/\varepsilon)\bigr)
        2^{\,2^{K-1}}
    \label{eq:protocol-explicit-query-bound}
\end{equation}
for an absolute constant $C$. In particular,
\begin{equation}
    Q(n,K,\varepsilon)
    =2^{O(2^K)}\,n\log(2/\varepsilon).
    \label{eq:protocol-query-complexity}
\end{equation}
For $K=3$ the count is $O(n\log(2/\varepsilon))$, and for
$K\leq2$ one query suffices.
\end{theorem}

\begin{proof}
For $K\leq2$, the first test is exact. Let $K\geq3$.
At any threshold $3\leq s<K$, each independent trial rejects with
probability greater than $1/(4n)$. By
Eq.~\eqref{eq:protocol-repetitions}, the probability that all its
$R_s$ trials miss the hierarchy excess is at most
\begin{equation}
    \left(1-\frac1{4n}\right)^{R_s}
    \leq e^{-R_s/(4n)}\leq\eta_s.
\end{equation}
The test at $s=K$ never rejects, so the protocol halts no later than
that threshold. An incorrect output requires a false acceptance at
some $s<K$, whose total probability is bounded by
\begin{equation}
    \sum_{s=3}^{K-1}\eta_s\leq\varepsilon.
\end{equation}
Finally, the number of trials at level $s$ is
$O(n(s+\log(1/\varepsilon)))$; combining this with
Eq.~\eqref{eq:protocol-trial-cost} and summing through $s=K$
gives Eqs.~\eqref{eq:protocol-explicit-query-bound} and
\eqref{eq:protocol-query-complexity}.
\end{proof}

For each fixed intrinsic level $K$, the exact-response query count grows
linearly with $n$, instead of requiring the full nonadaptive family of
affine lines, planes, and cubes. The price is a doubly exponential
dependence on $K$; the protocol does \emph{not} establish a
$2^{O(K)}\operatorname{poly}(n)$ bound, polynomial classical running time,
or finite-shot robustness. Algorithm~\ref{alg:cap-free} gives the
procedure in pseudo-code.

\begin{remark}[Finite-shot version under a precision promise]
\label{rem:finite-shot-hoeffding}
Proposition~\ref{prop:protocol-one-sided-test} compares an exact response
with a finite candidate set. Suppose that, in addition to the finite-precision
promise, the reduced precision of every monomial is bounded by a known
$m_{\max}$. Then the responses on a $q$-dimensional affine subspace take values in a finite set,
and the minimum distance $\gamma=\gamma(n,q,m_{\max})>0$ between a rejected
and an accepted value is a fixed positive number. If each query is replaced by an estimator $\widehat F_2$ with range in an interval of length
$L$, obtained from $N$ independently prepared outputs
~\cite{OlivieroEtAl2022MeasureMagic,HaugLeeKim2024}, Hoeffding's inequality \cite{Hoeffding1963}
gives $\Pr[|\widehat F_2-F_2|\ge\gamma/2]\le2\exp(-N\gamma^2/(2L^2))$, so
$N\ge(2L^2/\gamma^2)\ln(2Q/\delta)$ shots per query make all $Q$
decisions of Protocol~\ref{prot:cap-free-hierarchy} agree with the
noiseless decisions except with probability $\delta$, by a union bound.
The success probability becomes $1-\varepsilon-\delta$. Without a
precision bound no such $\gamma$ exists: the gates
$\mathrm{diag}(1,e^{2\pi i/2^m})$ have levels $m$ and responses on
$|+\rangle$ within $O(4^{-m})$ of the Clifford value, so the gap is not
bounded below uniformly over the promise class. We do not pursue the
dependence of $\gamma$ on $(n,q,m_{\max})$ here.
\end{remark}

% ===========================================================================
\section{Signed Pauli--Gowers Correlations
and Hierarchy Witnesses}
\label{sec:stabilizer-gowers}

The preceding sections considered global Pauli moments of the
output states. We now retain the labelled Pauli expectation
values and use their higher-order correlations to construct
hierarchy witnesses.

Fix a known pure stabilizer probe $|\psi\rangle$ and write
\begin{equation}
    |\phi\rangle:=U_\vartheta|\psi\rangle.
    \label{eq:gowers-output-state}
\end{equation}
The data considered in this section are the individual
Hermitian Pauli expectations of $|\phi\rangle$, including
their signs and both Pauli labels $x$ and $z$.
This is a richer observation model than access to a global
Pauli moment.

We first express suitable correlations of these responses
as Gowers norms of phase derivatives restricted to the
probe's support. Their saturation then yields a one-sided
hierarchy witness for an arbitrary stabilizer probe and
a two-sided hierarchy criterion for a full-support probe.
These quantities depend on the chosen probe and Pauli
labels; they are not Clifford-invariant magic monotones.

Let $L\subseteq\mathbb F_2^{2n}$ be the stabilizer label space of
$|\psi\rangle$, and let $B=a+V$ be its computational-basis support,
as in Lemma~\ref{lem:app-response}. Let the stabilizer probe contain
$r$ independent pure-$Z$ constraints and write
\begin{equation}
    \ell:=n-r .
\end{equation}
The accessible $X$-labels form
$L_X:=\pi_X(L)=V$, where $\pi_X$ projects a label $(x,z)$ onto $x$;
by Lemma~\ref{lem:app-response}, the output has the same
computational-basis support $B$ for every accessible $x$.
For every $x\in L_X$, write $B_x:=B$ and choose the
representative $b_x:=a$.
Choose a full-column-rank matrix
$M:\mathbb F_2^\ell\rightarrow\mathbb F_2^n$
with image $V$.  The diagonal phase enters the operators with $X$-label $x$ only through
the restricted directional derivative
\begin{equation}
    g_x(y)
    :=
    \exp\!\left[
        2\pi i\,
        \Delta_x\vartheta(b_x+My)
    \right],
    \qquad
    y\in\mathbb F_2^\ell ,
    \label{eq:restricted-derivative-gx}
\end{equation}
where
\begin{equation}
    \Delta_x\vartheta(b)
    :=
    \vartheta(b)-\vartheta(b\oplus x)
    \pmod1 .
\end{equation}

Thus each accessible $X$-label $x$ probes a phase derivative restricted to
an affine slice of the original phase polynomial.

% ---------------------------------------------------------------------------
\subsection{Gowers Functionals from Pauli Responses}
\label{subsec:pauli-gowers}
% ---------------------------------------------------------------------------

For the Hermitian Pauli representative
\begin{equation}
    P(x,z)
    :=
    i^{\langle x,z\rangle_{\mathbb Z}}X^xZ^z ,
\end{equation}
write
\begin{equation}
    a_{x,z}
    :=
    \langle\phi|P(x,z)|\phi\rangle .
\end{equation}
It is convenient to remove the known Hermitian-representative phase and
define
\begin{equation}
    \check a_{x,z}
    :=
    i^{-\langle x,z\rangle_{\mathbb Z}}a_{x,z}
    =
    \langle\phi|X^xZ^z|\phi\rangle .
    \label{eq:rephased-pauli-response}
\end{equation}
This rephasing requires no additional information about the unknown gate:
the multiplying phase is determined entirely by the known Pauli label.

For $s\geq2$, let $\mathcal Z_s$ denote the set of Pauli-label
$s$-cubes
\begin{equation}
 \begin{aligned}
 \mathcal Z_s:=\{(z_\omega)_\omega:\ 
 &\bigoplus_\omega z_\omega=0,\\
 &\bigoplus_{\omega:\omega_j=1}z_\omega=0\
 (1\le j\le s)\}.
 \end{aligned}
 \label{eq:pauli-label-cube}
\end{equation}

For a complex number $c$, define
\begin{equation}
    c^{[\omega]}
    :=
    \begin{cases}
        c, & |\omega|\ {\rm even},\\
        \overline c, & |\omega|\ {\rm odd}.
    \end{cases}
\end{equation}
The phase-corrected Pauli-response Gowers functional is
\begin{equation}
    \check{\mathcal G}_{s,x}
    :=
    2^{-r(2^s-s-1)}
    \sum_{(z_\omega)\in\mathcal Z_s}
    \prod_{\omega\in\{0,1\}^s}
    \check a_{x,z_\omega}^{[\omega]} .
    \label{eq:rephased-gowers-functional}
\end{equation}

The normalization compensates exactly for the multiplicity introduced by
the $r$ pure-$Z$ stabilizer constraints.  The resulting quantity is
identical to the normalized Gowers norm of the restricted phase
derivative.

\begin{theorem}[Pauli-response Gowers identity]
\label{thm:pauli-response-gowers}
For every stabilizer probe, every $x\in L_X$, and every integer
$s\geq2$,
\begin{equation}
    \check{\mathcal G}_{s,x}
    =
    \|g_x\|_{U^s}^{\,2^s}.
    \label{eq:pauli-gowers-identity}
\end{equation}
\end{theorem}

Here the normalized Gowers norm is
\begin{equation}
    \|f\|_{U^s}^{\,2^s}
    :=
    \mathbb E_{y,h_1,\ldots,h_s}
    \prod_{\omega\in\{0,1\}^s}
    f(y+\omega\cdot h)^{[\omega]} .
    \label{eq:normalized-gowers}
\end{equation}

Theorem~\ref{thm:pauli-response-gowers} is proved in
Proposition~\ref{prop:app-support-gowers}. It follows from the exact
affine/Walsh Pauli response.  The map from physical $Z$ labels to Walsh
frequencies is surjective, and each admissible Gowers-frequency cube has
exactly
\begin{equation}
    2^{r(2^s-s-1)}
\end{equation}
physical lifts.  After the known Pauli phases are removed, the constrained
product therefore reduces exactly to the Fourier representation of
$\|g_x\|_{U^s}^{2^s}$.

The rephasing in Eq.~\eqref{eq:rephased-pauli-response} is essential at
higher order.  If instead one defines the analogous functional
$\mathcal G_{s,x}$ directly from the Hermitian coefficients $a_{x,z}$,
then
\begin{equation}
    \mathcal G_{s,x}
    =
    \check{\mathcal G}_{s,x},
    \qquad
    s=2,3,
    \label{eq:hermitian-low-order}
\end{equation}
but no such identity holds in general at higher order.  In particular,
the Hermitian construction already fails at $s=4$.  The obstruction is
the residual factor
\begin{equation}
    i^{
        \sum_\omega
        (-1)^{|\omega|}
        \langle x,z_\omega\rangle_{\mathbb Z}
    },
\end{equation}
which is identically unity for the constrained cubes at $s=2,3$ but need
not be unity at $s=4$.  Equation~\eqref{eq:pauli-gowers-identity}
therefore refers throughout to the phase-corrected response
$\check{\mathcal G}_{s,x}$.

The second-order case connects this construction directly with the Pauli
moment used in the preceding sections.  For $s=2$, the constraints in
Eq.~\eqref{eq:pauli-label-cube} force all four Pauli labels to coincide,
so
\begin{equation}
    \check{\mathcal G}_{2,x}
    =
    \mathcal G_{2,x}
    =
    2^{-r}F_2^{(x)}
    =
    \|g_x\|_{U^2}^{4},
    \label{eq:gowers-s2-bridge}
\end{equation}
where
\begin{equation}
    F_2^{(x)}
    :=
    \sum_{z\in\mathbb F_2^n}|a_{x,z}|^4
\end{equation}
is the fixed-$X$-label moment, the $F_2$ moment restricted to $X$-label $x$.
Thus the familiar $F_2$ moment is the lowest-order member of a hierarchy of
phase-sensitive Gowers response functionals.

% ---------------------------------------------------------------------------
\subsection{Hierarchy Witnesses on Restricted Supports}
\label{subsec:activated-hierarchy}
% ---------------------------------------------------------------------------

We now apply the nonclassical degree from
Definition~\ref{def:nonclassical-degree}
to the restricted phase derivatives.

For a unit-modulus function $f$, the saturation property
of the Gowers norm gives~\cite{TaoZiegler2012}
\begin{equation}
    \|f\|_{U^s}=1
    \quad\Longleftrightarrow\quad
    \deg_{\rm nc}f\leq s-1.
    \label{eq:gowers-saturation}
\end{equation}
Indeed, the Gowers average consists of unit-modulus
products, and it equals one precisely when every
corresponding $s$-fold phase difference vanishes.

For a nonconstant term in a reduced phase polynomial,
\begin{equation}
    \deg_{\rm nc}
    \left(
        \frac{c}{2^m}M_S
    \right)
    =
    |S|+m-1 ,
    \qquad
c\ {\rm odd},\qquad m\geq1,\qquad S\neq\varnothing,
    \label{eq:nonclassical-hierarchy}
\end{equation}
which is exactly its contribution to the diagonal
Clifford-hierarchy level ~\cite{TaoZiegler2012,Cui2017}.  The relevant degree in
Eq.~\eqref{eq:gowers-saturation} is therefore the
\emph{nonclassical degree}, not the ordinary Boolean degree.

For a general stabilizer probe, however, the restriction to $B_x$ may
remove high-level monomials.  We therefore distinguish the intrinsic
hierarchy level of the gate from the level actually visible to the chosen probe.

\begin{definition}[Restricted hierarchy level]
\label{def:activated-level}
For a fixed stabilizer probe $|\psi\rangle$, define
\begin{equation}
 k_\psi(U_\vartheta):=
 1+\max_{\substack{x\in L_X\\g_x\ {\rm nonconstant}}}
           \deg_{\rm nc}g_x .
 \label{eq:activated-level}
\end{equation}
If every $g_x$ is constant, define $k_\psi(U_\vartheta)=0$.

\end{definition}

Affine restriction cannot increase nonclassical degree,
and taking a directional derivative lowers every positive
finite degree by at least one.
Consequently,
\begin{equation}
    k_\psi(U_\vartheta)
    \leq
    k(U_\vartheta).
    \label{eq:activated-less-intrinsic}
\end{equation}

This gives an immediate hierarchy witness.

\begin{theorem}[Gowers hierarchy witness]
\label{thm:gowers-hierarchy-witness}
Let $s\geq2$.  For every stabilizer probe,
\begin{equation}
    k(U_\vartheta)\leq s
    \quad\Longrightarrow\quad
    \check{\mathcal G}_{s,x}=1
    \qquad
    \forall x\in L_X .
    \label{eq:gowers-forward-hierarchy}
\end{equation}
Equivalently, if
\begin{equation}
    \check{\mathcal G}_{s,x}<1
\end{equation}
for at least one accessible label $x$, then
\begin{equation}
    s
    <
    k_\psi(U_\vartheta)
    \leq
    k(U_\vartheta).
    \label{eq:gowers-lower-bound}
\end{equation}
\end{theorem}

Thus non-saturation gives a one-sided, probe-dependent certificate that
the diagonal gate lies above level $s$.  Universal saturation on a
general stabilizer probe does \emph{not} provide the converse bound.

The reason is geometric.  A stabilizer probe samples the phase only on
its support, and this restriction can freeze an intrinsically
high-level monomial.  For example, consider
\begin{equation}
    \vartheta(b_1,b_2)
    =
    \frac{b_1b_2}{4},
\end{equation}
which defines a level-three diagonal gate.  On the probe
$|+\rangle\otimes|0\rangle$, the accessible support satisfies $b_2=0$,
so the phase restricts to zero.  Every restricted derivative $g_x$ is
therefore constant and every Gowers order saturates despite the intrinsic
level being three.  The Gowers witness detects the level of the restriction to the chosen support, not automatically the hierarchy of the
unrestricted gate.

\subsection{Hierarchy Identification from Full-Support Probes}
\label{subsec:full-support-witnesses}

For a full-support stabilizer probe the intrinsic and restricted thresholds agree for $s\ge2$. When
$r=0$, the support is the entire computational basis,
\begin{equation}
    B_x=\mathbb F_2^n,
    \qquad
    L_X=\mathbb F_2^n,
\end{equation}

The restricted derivatives are the actual directional derivatives of
$\vartheta$.  In this case the Gowers criterion becomes two-sided.

\begin{theorem}[Intrinsic hierarchy from a full-support probe]
\label{thm:full-support-gowers}
Suppose $r=0$.  Then, for every $s\geq2$,
\begin{equation}
    \check{\mathcal G}_{s,x}=1
    \quad
    \forall x\in\mathbb F_2^n
    \quad\Longleftrightarrow\quad
    k(U_\vartheta)\leq s .
    \label{eq:full-support-gowers-equivalence}
\end{equation}
Consequently, whenever $k(U_\vartheta)\geq2$,
\begin{equation}
    k(U_\vartheta)
    =
    \min
    \left\{
        s\geq2:
        \check{\mathcal G}_{s,x}=1
        \ \forall x
    \right\}.
    \label{eq:gowers-threshold-level}
\end{equation}
\end{theorem}

The equivalence follows from
Eq.~\eqref{eq:pauli-gowers-identity} and
Eq.~\eqref{eq:gowers-saturation}: all directional
derivatives of $\vartheta$ have nonclassical degree
at most $s-1$ if and only if $\vartheta$ has
nonclassical degree at most $s$.

The threshold in Eq.~\eqref{eq:gowers-threshold-level} does not resolve
the levels below two: every gate with $k\leq2$ already saturates all
orders $s\geq2$.  This low-level degeneracy is distinct from the
support-freezing obstruction of a general stabilizer probe.

The higher-order Gowers criterion also clarifies the scope
of Theorem~\ref{thm:fixed-probe-no-go}. The latter concerns
global Pauli moments, which discard the labels and phase
relations of the underlying Pauli expectations.  By
contrast, the phase-corrected functionals
$\check{\mathcal G}_{s,x}$ retain higher-order correlations
at each Pauli $X$-label. For example, the four-qubit gates $U_A$ and $U_B$
introduced in Sec.~\ref{subsec:scalar-no-go} have identical
global moments at every R\'enyi order but hierarchy levels
three and four.  Consequently,
\begin{equation}
    \check{\mathcal G}_{3,x}
    (U_A|+\rangle^{\otimes4})=1
    \qquad\forall x,
\end{equation}
whereas
\begin{equation}
    \check{\mathcal G}_{3,x}
    (U_B|+\rangle^{\otimes4})<1
    \qquad\text{for some }x.
\end{equation}
Thus, the same full-support output states that cannot be
distinguished by their global Pauli-moment profiles become
distinguishable when higher-order, label-resolved correlations are retained.  The scalar no-go theorem is
therefore an information-compression obstruction, rather
than a prohibition on hierarchy witnesses constructed
from Pauli expectation values.

\subsection{A Signed Gowers Identity for Arbitrary Pure States}
\label{subsec:general-signed-gowers}
The preceding construction uses the affine support of a
stabilizer probe. A related signed identity holds for
arbitrary pure states and expresses a Gowers norm of the
wavefunction in terms of labelled Pauli expectations.
We use the set $\mathcal Z_s$ defined in
Eq.~\eqref{eq:pauli-label-cube}.

\begin{theorem}[Signed identity for arbitrary pure states]
\label{thm:general-signed-pauli-gowers}
For any normalized pure state $|\varphi\rangle$, let
$f_\varphi(b)=2^{n/2}\varphi(b)$ and let $a_{x,z}$ be its ordinary
Hermitian Pauli expectations. For $s\ge2$ define
\begin{align}
 E_x(\mathbf z)&=\sum_\omega(-1)^{|\omega|}
                 \langle x,z_\omega\rangle_{\mathbb Z},\\
 \mathcal W_s(\varphi)&=2^{-n}\sum_x\sum_{\mathbf z\in\mathcal Z_s}
       (-1)^{E_x(\mathbf z)/2}\prod_\omega a_{x,z_\omega}.
\end{align}
The exponent $E_x$ is even, and
$\mathcal W_s(\varphi)=\|f_\varphi\|_{U^{s+1}}^{2^{s+1}}$.
At $s=2$ this is $2^{-n}F_2(\varphi)$.
\end{theorem}
Theorem~\ref{thm:app-general-gowers} proves this identity.
Proposition~\ref{prop:app-support-gowers} relates its ambient
normalization to the support-normalized fixed-$x$
construction in Sec.~\ref{subsec:pauli-gowers}.

\section*{Acknowledgements}
EJK acknowledges financial support from the National Science and Technology
Council (NSTC) of Taiwan under Grant No.~NSTC~114-2112-M-A49-036-MY3.
HHL acknowledges financial support from the Japan Science and Technology
Agency (JST) SPRING program (Grant No.~JPMJSP2108) and JST ASPIRE
(Grant No.~JPMJAP2513).
HHL thanks Yasunobu Nakamura and Yasunari Suzuki for their guidance,
support, and helpful discussions.

\subsection*{AI disclosure}
Throughout this work we used generative LLM's to brainstorm ideas, outline
proof ideas, outline proof drafts, edit text, and verify the proofs. All
authors take responsibility of the work presented here.

\subsection*{Author contributions}
HHL carried out most of the theoretical work. HHL and EJK discussed the proofs and shaped the research direction. 

\appendix
\section{Pauli Responses and Moment Identities}
\label{app:pauli-response}
\label{subsec:affine-pauli-response}
Throughout the appendices, $e(t)=\exp(2\pi it)$ and phases take values in
$\mathbb R/\mathbb Z$. Boolean differences are over $\mathbb F_2$; differences
of phases are additive modulo one. Nonconstant dyadic coefficients are reduced
before their resolutions are assigned. We use the established normal form
\cite{TaoZiegler2012,Cui2017}: a reduced term $cM_S/2^m$, $c$ odd, has
nonclassical degree $|S|+m-1$. The largest such weight is the intrinsic
diagonal hierarchy level, with constant phases disregarded.

\subsection{Stabilizer Supports and Exact Pauli Responses}

\begin{lemma}[Stabilizer support and response]
\label{lem:app-response}
Let $|\psi\rangle$ be a pure $n$-qubit stabilizer state,
and let $L\subseteq\mathbb F_2^{2n}$ be its Lagrangian
label space. Put
$P(x,z)=i^{\langle x,z\rangle_{\mathbb Z}}X^xZ^z$.
The commuting group $\{\pm P(u):u\in L\}$ has a character
$\chi$ giving the eigenvalues on the state; $\chi(-I)=-1$.
Choose a basis $(0,z_i)$, $1\le i\le r$, for its pure-$Z$ labels and write
$\chi(Z^{z_i})=(-1)^{h_i}$. Then
\begin{align*}
 B&=\{b:z_i\cdot b=h_i\ (1\le i\le r)\}=a+V,\\
 V&=\langle z_1,\ldots,z_r\rangle^\perp .
\end{align*}
The accessible $X$ labels are precisely $V$, and
$|\psi(b)|^2=2^{-(n-r)}1_B(b)$.
For $x\in V$ choose $z_x$ with $(x,z_x)\in L$, put
$\gamma_x=\chi(P(x,z_x))i^{-\langle x,z_x\rangle_{\mathbb Z}}$,
and choose $M:\mathbb F_2^{n-r}\to V$ invertible onto its image.
For $|\phi\rangle=U_\vartheta|\psi\rangle$, write
$a_{x,z}:=\langle\phi|P(x,z)|\phi\rangle$. Then
\begin{align}
 a_{x,z}&=\nu_{x,z}\widehat g_x(M^T(z+z_x)),\label{eq:app-response}\\
 g_x(y)&=e(\vartheta(a+My)-\vartheta(a+My+x)),\nonumber\\
 \nu_{x,z}&=i^{\langle x,z\rangle_{\mathbb Z}}
             \gamma_x(-1)^{(z+z_x)\cdot a}.\nonumber
\end{align}
Here the Walsh transform is normalized by $2^{-(n-r)}$.
Each Walsh frequency has $2^r$ physical $z$ labels. For $x\notin V$,
all responses vanish.
\end{lemma}
\begin{proof}
The pure-$Z$ eigenrelations impose the equations defining $B$.
Isotropy gives $\pi_XL\subseteq V$, and
$\dim\pi_XL=n-r=\dim V$, proving equality.
For $(x,z_x)\in L$, the eigenrelation at $b+x$ gives
\[
 \psi(b+x)=\chi(P(x,z_x))i^{\langle x,z_x\rangle_{\mathbb Z}}
                       (-1)^{z_x\cdot b}\psi(b).
\]
Thus magnitudes are equal on each orbit of $V$. Normalization and the
pure-$Z$ constraints give the asserted support and magnitude.
Multiplying the eigenrelation by its conjugate as needed yields
$\psi(b)\overline{\psi(b+x)}
=2^{-(n-r)}\gamma_x(-1)^{z_x\cdot b}$ on $B$.
Substitution into the expectation of $P(x,z)$ proves
\eqref{eq:app-response}. If $x\notin V$, the supports $B$ and $B+x$
are disjoint. Finally $M^T$ is surjective and has kernel dimension $r$.
Different choices of $z_x$ only change the displayed reference phases,
not the physical responses.
\end{proof}

\subsection{Walsh Representation and Fixed-Label Moments}

Equation~\eqref{eq:app-response} separates the response
into three ingredients: the gate contributes a directional
phase difference, the stabilizer probe restricts it to
its affine support, and the Pauli $Z$ label selects a
Walsh frequency. The known factor $\nu_{x,z}$ has unit
modulus and therefore disappears from the absolute moments.

Since $M$ has rank $n-r$, each Walsh frequency has exactly
$2^r$ physical $z$-labels. Writing $\ell=n-r$, the moments
at a fixed accessible $X$-label $x$ therefore satisfy
\begin{equation}
    F_\alpha^{(x)}
    :=
    \sum_{z\in\F_2^n}|a_{x,z}|^{2\alpha}
    =
    2^r
    \sum_{\xi\in\F_2^\ell}
    |\widehat g_x(\xi)|^{2\alpha}.
    \label{eq:sector-moment-walsh}
\end{equation}
In particular,
\begin{equation}
    2^{-r}F_2^{(x)}
    =
    \sum_{\xi}
    |\widehat g_x(\xi)|^4
    =
    \|g_x\|_{U^2}^{4}.
    \label{eq:sector-f2-u2}
\end{equation}
Thus the affine structure appearing in the exact Pauli expectation values is
inherited directly by the $F_2$ moment.
\subsection{The \texorpdfstring{$F_2$}{F2} Moment and the Gowers
\texorpdfstring{$U^3$}{U3} Norm}

\begin{proposition}[Pure-state $F_2$ moment]
\label{prop:app-f2}
For any normalized complex wavefunction $\psi$ on $\mathbb F_2^n$, let
$d=2^n$ and $f=\sqrt d\,\psi$. Then
\[
 F_2(\psi)=d\|f\|_{U^3}^8.
\]
For a uniform phase state on an affine set $A$, the factor is still the
ambient $d$:
$F_2(U_\vartheta|A\rangle)=d\|e(\vartheta|_A)\|_{U^3(A)}^8$.
\end{proposition}

\begin{proof}
The pure-state identity is
Theorem~\ref{thm:pure-state-m2-u3}.
The affine-support identity is
Proposition~\ref{prop:affine-f2-u3}.
\end{proof}
\subsection{Detailed Counts for the Four-Qubit Collision}
\label{subsec:app-collision-counts}

We give the detailed Pauli-spectrum counts underlying
Lemma~\ref{lem:four-qubit-moment-collision}.
The extension to arbitrary stabilizer probes is proved
in Sec.~\ref{subsec:fixed-probe-proof}.

Let $f_A$ and $f_B$ be the phase polynomials in
Eqs.~\eqref{eq:collision-phase-A}
and~\eqref{eq:collision-phase-B}.
For $f\in\{f_A,f_B\}$, define
\begin{equation}
    t_f(x,z)
    :=
    i^{\langle x,z\rangle_{\mathbb Z}}
    \sum_{b\in\mathbb F_2^4}
    i^{f(b)-f(b+x)}(-1)^{z\cdot b}.
    \label{eq:app-collision-integer-sum}
\end{equation}
This quantity is real, and the corresponding squared
Pauli expectation is $t_f(x,z)^2/256$.

For each fixed $x$, the entries below count the
$z$-labels for which $t_f(x,z)^2$ equals
$256$, $64$, $16$, and $0$, respectively.
We encode $x$ as an integer with its first coordinate
as the least significant bit. Each row gives the counts
for each individual $x$ in the indicated class.

\begin{center}
\begin{tabular}{c c c}
\toprule
$x$ & $f_A$ counts & $f_B$ counts\\
\midrule
$0$ & $(1,0,0,15)$ & $(1,0,0,15)$\\
odd $x$ & $(0,0,16,0)$ & $(0,2,8,6)$\\
$2,4,6,10,12,14$ & $(0,4,0,12)$ & $(0,2,8,6)$\\
$8$ & $(0,4,0,12)$ & $(0,0,16,0)$\\
\bottomrule
\end{tabular}
\end{center}

The sums can be evaluated exactly by applying the
Walsh--Hadamard butterfly
$(u,v)\mapsto(u+v,u-v)$ to the length-$16$ vector
$(i^{f(b)-f(b+x)})_b$, followed by multiplication by
$i^{\langle x,z\rangle_{\mathbb Z}}$.
All intermediate values are Gaussian integers.

Summing over all $x$ gives, for both states, the
multiset of squared Pauli expectations
\begin{equation}
    \bigl\{\!\bigl\{
    1^{\times1},\,
    (1/4)^{\times28},\,
    (1/16)^{\times128},\,
    0^{\times99}
    \bigr\}\!\bigr\}.
    \label{eq:app-collision-spectrum}
\end{equation}
Consequently, every integer-order global Pauli moment
agrees, as stated in
Eq.~\eqref{eq:plus-collision-moments}.
\section{Affine Line and Plane Response Identities}
\label{app:line-plane}
This appendix derives the line and plane response formulas
used in Secs.~\ref{subsec:line-response}
and~\ref{subsec:plane-response}, and proves the degree
bound underlying Proposition~\ref{prop:plane-degree-bound}.

We use the rescaled response $G_\vartheta(A)$ and the
exact-hull contribution $P_\vartheta(A)$ defined in
Eqs.~\eqref{eq:G-affine-response}
and~\eqref{eq:affine-exact-hull-primitive}.
For $A=a+V$, the former sums over basepoints $b\in A$
and directions $h_1,h_2,h_3\in V$; the latter retains
only tuples whose affine hull is exactly $A$.
Equation~\eqref{eq:affine-primitive-recursion} recovers
these contributions from the measured responses.

\subsection{Line and Plane Response Formulas}
\begin{lemma}[Line and plane contributions]
\label{lem:app-primitives}
A point has contribution $1$. On a line $\{a,b\}$,
\[
 P_\vartheta(\{a,b\})=12+2\cos(8\pi(\vartheta(b)-\vartheta(a))).
\]
On a plane with vertices $b_0,b_1,b_2,b_3$, set $s_i=e(2\vartheta(b_i))$,
$z_i=s_i^2$, and $Q_\vartheta=P_\vartheta-96$.
Here $\vartheta_i:=\vartheta(b_i)$,
$Q_\vartheta(A)=Q_2^\vartheta(A)$ in the notation of
Eq.~\eqref{eq:centered-plane-primitive}, and
$e_2(z_0,z_1,z_2,z_3):=\sum_{0\le i<j\le3}z_i z_j$.
Then
\begin{align}
 Q_\vartheta&=24\sum_{\{i,j\}|\{k,l\}}
 \cos(4\pi(\vartheta_i+\vartheta_j-\vartheta_k-\vartheta_l))
 \label{eq:app-plane}\\
 &=12\,\frac{e_2(z_0,z_1,z_2,z_3)}{s_0s_1s_2s_3}.\nonumber
\end{align}
The sum runs over the three unordered complementary partitions.
For Boolean $H,J$ and their integer ANF lifts,
\[
 Q_{\vartheta+A_H/4+A_J/2}(A)
       =(-1)^{\sigma_2(H;A)}Q_\vartheta(A),
\]
where $\sigma_j(F;A)=\sum_{b\in A}F(b)\pmod2$.
\end{lemma}
\begin{proof}
For a line, the seven nonzero direction triples at each of its two
basepoints give twelve constants and two conjugate fourth differences.
For a plane there are $4^3-3\cdot2^3+2=42$ spanning direction triples.
Twenty-four contain a zero direction or have a vanishing third
difference and contribute $4\cdot24=96$.
The other eighteen give the three complementary partitions, each with
coefficient $24$. Pair complementary terms in $e_2$ to obtain the
second expression. Adding a quarter lift multiplies each $z_i$ by one
and the denominator by $(-1)^{\sum_i A_H(b_i)}$.
The half lift leaves numerator and denominator unchanged.
\end{proof}

\begin{lemma}[Circle Gram reconstruction]
\label{lem:app-gram}
The labelled line responses determine $g=4\vartheta$ up to
$g\mapsto\varepsilon g+\beta$, $\varepsilon=\pm1$.
They do not determine the quarter- or half-valued part
of $\vartheta$.
\end{lemma}
\begin{proof}
The extracted cosines are the Gram matrix of the unit vectors
$(\cos(2\pi g(b)),\sin(2\pi g(b)))$.
Two real matrices with the same Gram matrix differ by an orthogonal
map on their spans: define the map on linear combinations of their
columns; equality of Gram matrices makes it well-defined and isometric.
Extend it to $\mathbb R^2$. Rotations and reflections give the displayed
ambiguities, including the rank-one case. Thus a single choice works
globally, rather than independent choices for individual lines.
The coefficients of the reduced phase polynomial of $g$
follow from integer multilinear M\"obius inversion.
For a nonzero reduced coefficient $c/2^m$ with $c$ odd,
multiplication by four lowers the denominator exponent
from $m$ to $m-2$ when $m\geq3$, and annihilates the
coefficient modulo one when $m=1$ or $m=2$.
\end{proof}

\subsection{Boolean Degree and Active Affine Subspaces}
We record the Boolean tools used in the rigidity proofs.
Write $\operatorname{Act}_j(F)$ for the affine $j$-flats on which
$\sigma_j(F)=1$, and $\operatorname{RM}_t$ for Boolean functions of
degree at most $t$ (including constants).

\begin{lemma}[Boolean support rigidity and intersection]
\label{lem:app-boolean}
If $\operatorname{Act}_j(G)\subseteq\operatorname{Act}_j(F)$, then
$\deg G\le\max(\deg F,j-1)$. If also $\deg G\ge j$, then
$\deg(F\oplus G)\le j-1$.
If $\deg F,\deg G\ge j$, their active $j$-flat families intersect.
A full-degree function on $r$ variables has an active $j$-flat in
every independent $j$ directions, for $j\le r$.
\end{lemma}
\begin{proof}
For $j=1$, if $G$ is nonconstant, inclusion of its opposite-value
edges forces $F=G+c$: compare every point to a point in the other
$G$ fibre. The intersection assertion at $j=1$ follows because a
subset of $\mathbb F_2^2$ meeting both coordinate fibres contains
two points differing in both coordinates.

Induct on $j$. A flat containing direction $v$ is a $(j-1)$-flat
in the quotient for $\Delta_vF,\Delta_vG$. To prove the degree bound,
if $\deg G>\max(\deg F,j-1)$ choose a coordinate direction reducing
its degree by exactly one, and apply the inductive degree bound.
For the stronger assertion, induction says every $v$ belongs to
one of the additive subgroups
\begin{align*}
 A&=\{v:\deg\Delta_vG\le j-2\},\\
 B&=\{v:\deg\Delta_v(F\oplus G)\le j-2\}.
\end{align*}
These are subgroups because
$\Delta_{u+v}=\Delta_u+\Delta_v+\Delta_u\Delta_v$ in characteristic
two and differentiation cannot increase degree.
The subgroup $A$ is proper when $\deg G\ge j$.
A group cannot be the union of two proper subgroups: take an element
in each difference and add them. Hence $B$ is the whole group, which
implies $\deg(F\oplus G)\le j-1$ by coordinate differentiation.
If there is no common active flat, induction instead says that every
$v$ lies in $\{v:\deg\Delta_vF\le j-2\}$ or its analogue for $G$,
two proper subgroups, giving the same contradiction.
Finally an invertible change of variables preserves a nonzero
degree-$r$ coefficient; differentiating in independent $j$ coordinate
directions leaves a nonzero degree-$(r-j)$ coefficient.
\end{proof}

\subsection{Vanishing Plane Contributions and the Degree Bound}

For $g=4\vartheta$, we call an affine plane $A$
\emph{erased} if $Q_\vartheta(A)=0$.
By Eq.~\eqref{eq:app-plane}, this is equivalent to
\begin{equation}
    e_2\bigl((e(g(b)))_{b\in A}\bigr)=0.
    \label{eq:app-erased-plane}
\end{equation}
Thus the plane-compatibility condition in
Eq.~\eqref{eq:plane-compatibility} says that every
$H$-active plane is erased.

\begin{lemma}[Normal Form for Vanishing Plane Contributions]
\label{lem:app-plane-normal}
Four roots of unity of power-of-two order satisfy $e_2(z)=0$ if and
only if, after relabelling,
\[
 (z_0,z_1,z_2,z_3)=\lambda(1,-1,\eta,\eta^{-1}).
\]
Consequently, if $z_i=e(G_i/2^M)$, $M\ge2$, then $\sum_iG_i$ is even.
For $g=\beta+F/2$, a plane is erased exactly when $\sigma_2(F)=1$.
\end{lemma}
\begin{proof}
For $\zeta$ of order $2^M$, its minimal polynomial is
$X^{2^{M-1}}+1$. Thus a zero sum of six roots consists of antipodal
pairs: each exponent class modulo $2^{M-1}$ has equal positive and
negative multiplicities. Apply this to the six edge products $z_iz_j$.
A paired pair sharing a vertex gives an antipodal vertex pair.
If no pair shares a vertex, all pairs are complementary edges.
The three complementary-product equations imply $z_i=\pm\lambda$
and that the product of their signs is negative; again there is an
antipodal pair. Write it as $\lambda,-\lambda$. The remaining equation
is $z_kz_l=\lambda^2$, proving the normal form and its converse.
The total product is $-\lambda^4$, whose numerator is even for $M\ge2$.
For signs $z_i=\pm1$, the normal form is equivalent to an odd number
of negative signs.
\end{proof}

\begin{theorem}[Plane degree bound]
\label{thm:app-plane-degree}
Let $\phi$ be a reduced phase polynomial with
$k(U_\phi)\leq K$, where $K\geq3$, and let
$H:\mathbb F_2^n\to\mathbb F_2$.
If every $H$-active plane is erased for $g=4\phi$,
then $\deg H\leq K-1$.
\end{theorem}
\begin{proof}
Suppose otherwise and restrict to an active $r$-flat, $r=K$:
$D=H|_W$ has full degree $r$. Put $L=K-2$, so $g$ has
nonclassical degree at most $L$. If $g$ is constant, no plane is
erased and $D$ is affine, a contradiction.
Choose its largest nonconstant reduced denominator $2^M$.
For $M=1$, write $g=\beta+F/2$ with $\deg F\le L$.
Lemma~\ref{lem:app-plane-normal} and
Lemma~\ref{lem:app-boolean} already contradict $\deg D=r$.

For $M\ge2$, its top numerator bit $P$ has degree at most $L-M+1$.
The normal form makes every $D$-active plane $P$-inactive.
The intersection lemma forces $P$ affine. It is nonconstant by
maximality of $M$. Choose coordinates $(x,y)$ with $P=x$ and write
\[
 g(x,y)=x/2^M+h_x(y)/2^{M-1}.
\]
The Boolean function $B=(h_0-h_1)\bmod2$ has degree at most
$L-M+1=r-M-1$: its coefficients come from the next digit's terms
containing $x$, and fixing $x$ removes one degree.
Write $D=D_0(y)\oplus xE(y)$, where $\deg E=r-1$.

If $M\ge3$, examine the crossing plane with vertices
$(0,y),(0,y+v),(1,y),(1,y+v)$ whenever $\Delta_vE(y)=1$.
Over $\mathbb Q(\zeta_{2^{M-1}})$, its $e_2$ splits into even
and odd powers of $\zeta_{2^M}$. The odd part is
$(z_{00}+z_{01})(z_{10}+z_{11})$; it must vanish.
If the first pair is antipodal, then
$\Delta_vh_0=2^{M-2}\pmod {2^{M-1}}$, an even integer.
The even part
$z_{00}z_{01}+z_{10}z_{11}=0$ forces
$h_1(y)+h_1(y+v)$ odd, since
$\zeta_{2^M}^2$ has odd exponent in the second product.
Thus $\Delta_v B=1$; interchanging the two pairs gives the same
conclusion. Edge support rigidity forces $B=E+c$, contradicting
their degrees.

If $M=2$, one of $D_0,D_0\oplus E$ has degree $r-1$.
On that slice $g$ is half-valued up to a constant, with Boolean
numerator of degree at most $L=r-2$. Erased-plane inclusion and the
Boolean degree bound contradict the slice degree $r-1$.
These cases exhaust the possible denominators.
\end{proof}

\section{Carry-Aware Cube Rigidity and Hierarchy Identification}
\label{app:cube-rigidity}

This appendix supplies the cube arguments used in
Sec.~\ref{subsec:cube-response}.
We first derive the cube response and the pointwise
carry decomposition. We then establish the consequences
of plane compatibility and prove separation on a
critical affine subspace. Finally, we combine these
results to exclude a collision between distinct
hierarchy levels.

Throughout, $\deg$ denotes Boolean algebraic degree,
and ``quadratic'' means degree at most two.
For a Boolean function $F$, $A_F$ denotes its integer
algebraic-normal-form lift: the same monomials are
summed over the integers rather than modulo two.
Equalities between phases are understood modulo one.

\subsection{Cube Responses and Pointwise Carries}
For a cube $C=a+V$, choose a linear isomorphism
$M:\mathbb F_2^3\to V$ and define
\begin{equation}
    W_\ell(F)
    :=
    \sum_{y\in\mathbb F_2^3}
    (-1)^{\ell\cdot y}F(a+My),
    \qquad
    0\ne\ell\in\mathbb F_2^3.
    \label{eq:app-cube-walsh-contrast}
\end{equation}
For phase-valued $F$, the contrast is interpreted modulo
one when used inside a cosine. For integer-valued lifts,
we use the ordinary integer sum.
Changing the origin changes a contrast only by a sign,
and hence leaves its cosine unchanged.
We subsequently identify the cube with these coordinates.

For a quadratic Boolean function $H$ in affine coordinates,
its polar form is
\begin{equation}
    B_H(u,v)
    :=
    H(u+v)\oplus H(u)\oplus H(v)\oplus H(0).
    \label{eq:app-polar-form}
\end{equation}
Its radical is
$\operatorname{rad}(B_H)
=\{w:B_H(w,v)=0\text{ for every }v\}$.

\begin{lemma}[cube contribution and pointwise transfer]
\label{lem:app-cube-transfer}
The cube contribution is
\[
 P_\phi(C)=192\sum_{\ell\ne0}\cos(2\pi W_\ell(\phi)).
\]
For any Boolean $D$,
$P_{\phi+D/2}(C)=(-1)^{\sigma_3(D;C)}P_\phi(C)$.
If $H|_C$ is affine, $P_{\phi+H/4}(C)=P_\phi(C)$.
If $H|_C$ is quadratic of polar rank two, with radical direction $w$
and $a_H=\Delta_wH$, then
\begin{equation}
 P_\phi(C)+P_{\phi+H/4}(C)
 =384\sum_{\substack{\ell\ne0\\\ell(w)=1+a_H}}
             \cos(2\pi W_\ell(\phi)).
 \label{eq:app-breaking}
\end{equation}
\end{lemma}
\begin{proof}
There are $168$ ordered bases of a binary three-space. Each basis and
each basepoint gives a nonzero character contrast; the $1344$ terms
give $192$ copies of each of seven cosines.
Modulo two all contrasts of $D$ equal $\sigma_3(D)$.
An affine Boolean $H$ has contrasts divisible by four.
For quadratic rank two, the sign Walsh transform of $H$ has values
$0,\pm4$, supported on $\ell(w)=a_H$. For nonzero $\ell$,
$W_\ell(H)=-\frac12\sum_y(-1)^{H(y)+\ell(y)}$.
Thus adding $H/4$ reverses exactly those supported cosines; the
unsupported characters survive in the sum of the two contributions.
The stated Walsh spectrum follows by summing first along $w$, then
evaluating the four-point quadratic sum on its quotient.
\end{proof}

\begin{lemma}[The carry and its rank]
\label{lem:app-carry}
For $H=\bigoplus_i m_i$ in Boolean ANF, let $A_H=\sum_i m_i$ over
the integers. Then
\[
 C_H=(A_H-H)/2\bmod2=\bigoplus_{i<j}m_im_j.
\]
Consequently
\[
 A_H/4+A_J/2=H/4+K_{\rm pt}/2,\qquad K_{\rm pt}=J\oplus C_H .
\]
If $H$ is quadratic with polar form $B_H$, then $\deg C_H\le4$;
its quartic coefficient on $i,j,k,l$ is
\[
 B_{ij}B_{kl}+B_{ik}B_{jl}+B_{il}B_{jk}.
\]
In particular $\deg C_H\le3$ if $\operatorname{rank}B_H\le2$.
For affine $H$, $\deg C_H\le2$.
\end{lemma}
\begin{proof}
At a point with $a=A_H$ active monomials,
$\lfloor a/2\rfloor\equiv\binom a2\pmod2$. This proves both pointwise
identities. Degree four can arise only from products of disjoint
quadratic monomials, giving the displayed Pfaffian. A rank-at-most-two
alternating form has all four-dimensional Pfaffians zero.
On any four-flat, therefore,
$\sigma_4(C_H)$ is the Pfaffian of the restricted polar form.
\end{proof}
For example $H=y_1y_2\oplus y_1y_3$ has $C_H=y_1y_2y_3$.
On the full cube,
$P_0=1344$, $P_{A_H/4}=-192$, whereas $P_{H/4}=192$.
This exact example rules out replacement of $K_{\rm pt}$ by $J$.
\subsection{Consequences of Plane Compatibility}

\begin{lemma}[Local cubic rigidity]
\label{lem:app-local-cube}
If $\sigma_3(H;C)=1$ and every $H$-active plane is erased for
the dyadic function $g=4\phi$, then
$g=\beta+G/2$ on $C$ and $G\oplus H$ is affine there.
\end{lemma}
\begin{proof}
The cubic and quadratic coefficients of $H$ are those of a unique
point indicator $\delta_q$; the residual is affine. Translate $q$
to zero and normalize $z_0=e(g(0)-g(0))=1$.
The seven active planes are the seven Fano lines of nonzero vertices
together with zero.
Lemma~\ref{lem:app-plane-normal} says that the three other values on
each such plane are $\{-1,t,t^{-1}\}$ or $\{t,-t,t^2\}$.
If a value $t$ has maximal power-of-two order at least four, the
three pairs opposite its vertex must each be of types
\[
 A=(-1,t^{-1}),\qquad B=(-t,t^2),
\]
with either orientation. The alternative in which $t$ is a square
of another vertex would violate maximality of its order.

Here is the full finite polynomial reduction; it covers all dyadic
orders, not a bounded root enumeration.
Label the chosen vertex $1$, with pairs $(2,3),(4,5),(6,7)$.
For each of $2^3$ type choices and $2^3$ orientations assign $z_i$
by these pairs. Form the four Laurent polynomials
\[
 e_2(1,z_a,z_b,z_c),
\]
with $(a,b,c)$ equal to $(2,4,6)$, $(2,5,7)$, $(3,4,7)$,
or $(3,5,6)$.
Clear negative powers of $t$ in each and compute their monic gcd
over $\mathbb Q[t]$. The complete gcd distribution is
\begin{center}
\begin{tabular}{c r}
\toprule
gcd & multiplicity\\
\midrule
$(t-1)(t+1)$ &16\\
$t+1$ &16\\
$t-1$ &12\\
$1$ &12\\
$t(t-1)$ &4\\
$t$ &4\\
\bottomrule
\end{tabular}
\end{center}
This is reproducible by the following exact prescription: iterate
the three choices from $\{A,B\}$, swap each chosen ordered pair
independently, compute $e_2=\sum_{i<j}z_iz_j$, and repeatedly apply
the Euclidean polynomial gcd to the four numerators.
All inputs are displayed and there are exactly $64$ iterations.
Every nonzero common root is $1$ or $-1$. Clearing Laurent powers
introduces only the irrelevant root zero. Thus the assumed $t$
cannot exist. All $z$ are signs, so $g=\beta+G/2$.
The erased planes give
$\operatorname{Act}_2(H)\subseteq\operatorname{Act}_2(G)$.
Lemma~\ref{lem:app-boolean} makes $G\oplus H$ affine.
\end{proof}

\begin{lemma}[Globalization for a nonquadratic selector]
\label{lem:app-high-selector}
Suppose $\deg H\ge3$ and every $H$-active plane is erased for $4\phi$.
Then $4\phi=\beta+G/2$ globally and $G\oplus H$ is affine.
If $k(U_{\phi})\le K$, write coefficientwise
$\phi=\gamma+A_G/8+A_Q/4+A_R/2$, with $\deg Q\le K-1$.
On every $H$-active cube,
\[
 P_{\phi+A_H/4}
   =(-1)^{1+\sigma_3(Q)}P_\phi,\qquad P_\phi\ne0.
\]
Thus a cube collision
$P_\phi=(-1)^{\sigma_3(J)}P_{\phi+A_H/4}$ with $\deg J>K$
forces $\deg H\le2$.
\end{lemma}
\begin{proof}
If $4\phi$ has nonconstant denominator $2^M$, $M\ge2$, its top bit
$P$ is affine by erased-plane parity and Boolean intersection.
It is nonconstant. Some $H$-active cube must see it vary.
Otherwise all third differences containing a direction outside
$\ker P$ vanish. For $z\notin\ker P$ and $u,v,w\in\ker P$,
compare the cubes with directions $(u+z,v,w)$, $(z,v,w)$
at $a$ and $(z,v,w)$ at $a+u$. The Boolean difference identity
forces $\Delta_u\Delta_v\Delta_wH=0$ as well. Then all third
differences vanish, contradicting $\deg H\ge3$.
Local cubic rigidity on the varying cube forces its top bit constant,
a contradiction. Hence $4\phi$ is half-valued up to a constant.
Plane support rigidity gives $G\oplus H$ affine.

The canonical degree budget gives $\deg G\le K-2$ and $\deg Q\le K-1$.
On an $H$-active cube, $W_\ell(A_G)$ is odd and
$W_\ell(A_G)\equiv W_\ell(A_H)\pmod4$: the ANFs differ only in
affine terms, whose cube contrasts are multiples of four.
Every cosine is $\pm1/\sqrt2$, so their seven-term sum is nonzero.
Put $u=W_\ell(A_G)$ and $v=W_\ell(A_Q)$.
Adding the quarter lift changes the cosine index from $u+2v$ to
$3u+2v$ modulo eight, since $W_\ell(A_H)\equiv u\pmod4$.
For odd $u$,
$\cos(\pi(3u+2v)/4)=(-1)^{1+v}\cos(\pi(u+2v)/4)$.
All $v$ have parity $\sigma_3(Q)$, proving the displayed factor.
A collision then makes $J\oplus H\oplus Q$ inactive on all $H$-active
cubes. Its degree is $\deg J>K$, since $\deg H=\deg G\le K-2$, so Boolean intersection contradicts
$\deg H\ge3$.
\end{proof}

\begin{lemma}[Radical rigidity and its global alternatives]
\label{lem:app-radical}
Let $W$ be an affine space with chosen coordinates,
let $g:W\to\mathbb R/\mathbb Z$ be dyadic-valued,
and let $H:W\to\mathbb F_2$ be quadratic with
nonzero polar form $B:=B_H$.
Suppose every $H$-active plane is erased for $g$.
If $\operatorname{rank}B\ge4$, then $g=\beta+P/2$ with
$P\oplus H$ affine.
If $\operatorname{rank}B=2$, with radical $R$, then either the same
conclusion holds, or $g$ descends, up to a constant, to $W/R$.
In the latter case its erased planes are exactly the $H$-active planes.
\end{lemma}
\begin{proof}
First work on a rank-two cube in coordinates $(y,w)$ with radical $w$.
Its eight active planes are graphs $w=f(y)$ for affine $f$.
Write the two phase factors $e(g(y,0))$ and
$e(g(y,1))$ over each of the four values of $y$
as $a_i$ and $b_i$, respectively and put
$m_i=(a_i+b_i)/2$, $n_i=(a_i-b_i)/2$.
A graph selects $m_i+n_i\epsilon_i$ with $\prod_i\epsilon_i=1$.
Vanishing of $e_2$ on all eight selections gives its character equations
\[
 n_i\sum_{j\ne i}m_j=0,\qquad n_in_j+n_kn_l=0,
\]
where $\{i,j,k,l\}=\{1,2,3,4\}$.
Exactly two or three nonzero $n_i$ violate a complementary equation.
Exactly one gives a zero sum of three dyadic roots, impossible by
antipodal pairing. If all four are nonzero, the linear equations
give all $m_i$ equal, then $3m_i=0$, so all $m_i=0$.
If none is nonzero, $a_i=b_i$.
Thus $g(y,w+1)-g(y,w)$ is constant, either zero or one half.

For rank at least four and any $w\ne0$, choose $u,v\in w^\perp$ with
$B(u,v)=1$. Such a pair exists because passage to $w^\perp$ removes
at most two from the rank. The preceding cube argument makes every
edge difference along $w$ half-valued. Taking edges from a fixed
origin gives $g=\beta+P/2$ globally. Boolean support rigidity gives
$P\oplus H$ affine.

For rank two fix a symplectic pair $u,v$. For each $w\in R$ the same
argument makes $\Delta_wg$ constant on every translate of
$\langle w,u,v\rangle$. Replacing $u$ by $u+t$, $t\in R$,
and comparing intersecting translates propagates this constant
along $t$; propagation along $u,v$ is already given by the cube.
It is therefore globally zero or one half. The constants are additive
in $w$, so $g=\bar g\circ\pi+L/2$ with $L$ affine.
If $L|_R\ne0$, tilt each transverse plane along a radical vector
on which $L$ is one. All eight even sign patterns of its four
quotient phases must have zero $e_2$. Character separation gives
$z_iz_j+z_kz_l=0$ for each complementary pairing, hence the four
phases are signs times one common phase. Thus $g$ is globally
half-valued and support rigidity applies. Otherwise absorb $L$ into
$\bar g$.
A plane of quotient rank zero has $e_2=6\alpha^2\ne0$.
For rank one it has phases $\alpha,\alpha,\gamma,\gamma$ and
$e_2/(\alpha\gamma)=4+2\operatorname{Re}(\alpha/\gamma)>0$.
Rank-two planes are active for $H$ and are erased by hypothesis.
\end{proof}

\subsection{Separation for a Fixed Phase}

We next prove fixed-base separation before using it in any hierarchy theorem.
A cube is called erased when its contribution is zero.

\begin{lemma}[Galois parity and critical slices]
\label{lem:app-galois-slice}
At denominator $N=2^r\ge8$, the even- and odd-index parts of a
vanishing cosine sum vanish separately, and a zero sum of odd-index
cosines has an even number of terms.
Let $\phi=G/2^M$, $M\ge4$, with pointwise digits
$G=P+2Q+4R+\cdots$ and $\deg P\le2$.
An erased cube has $\sigma_3(Q)=0$ if $P$ is affine there.
For rank two with radical $w$ it has
$\sigma_3(Q)=1+\Delta_wP$.

If $D$ has full degree $n$, there is a unique $q_D$ with
$\deg(D\oplus\delta_{q_D})\le n-2$.
For $w\ne0$ and nonzero $L$ with $L(w)=0$, $\Delta_wD$ on
$\{L=L(q_D)\}/\langle w\rangle$ has full degree $n-2$.
On the other slice its degree is at most $n-3$.
\end{lemma}
\begin{proof}
Apply the automorphism $\zeta_N\mapsto-\zeta_N$ for the first claim.
For the second, antipodal pairing of the exponents in
$\sum_j(X^{a_j}+X^{-a_j})$ pairs the odd classes $\{a,-a\}$
with distinct classes, since $2a=N/2$ has no odd solution.
On a cube all $W_\ell(G)$ are even, and
\[
 W_\ell(G)/2\bmod2
    =\sigma_3(Q)+W_\ell(P)/2\bmod2.
\]
For affine $P$ the latter term is zero. For rank two it is
$1+\Delta_wP+\ell(w)$.
Among the seven nonzero characters, $\ell(w)=0$ has three
members and $\ell(w)=1$ has four. Odd-index parity excludes
the three-member odd class, proving the law.
The top two ANF degrees of a full-degree $D$ uniquely match a point
indicator. Its derivative is
$1_{\{q_D,q_D+w\}}$ plus degree at most $n-3$.
The two points lie on precisely the asserted slice and become a
point indicator after quotienting.
\end{proof}

\begin{lemma}[Quadratic dual compatibility]
\label{lem:app-dac}
Let $n=K+1$, $K\ge3$, and let all $D$-active cubes be erased for
$\phi=G/2^M$ with $M\ge4$, $k(U_{\phi})\le K$, and $\deg D=n$.
Then the top bit $P=G\bmod2$ is affine.
\end{lemma}
\begin{proof}
If a $D$-active cube were also $P$-active, its seven odd-index
cosines could not vanish. Boolean intersection therefore gives
$\deg P\le2$.

Write $B=B_P$. For $w\ne0$ choose $L_w=B(w,\cdot)$ when nonzero,
and any nonzero form annihilating $w$ otherwise.
On the critical slice $\Sigma_w=\{L_w=L_w(q_D)\}$ the constant
$a_w=\Delta_wP$ is well-defined.
Lift an active plane of $E_w=\Delta_wD$ from the quotient slice
to an erased cube. Galois parity gives
\[
 \sigma_2(\Delta_wQ)=(1+a_w)\sigma_2(P).
\]
The function $F_w=\Delta_wQ\oplus(1+a_w)P$ descends to the quotient:
its $P$ term occurs only when $\Delta_wP=0$.
It is inactive on all $E_w$-active planes. Since $E_w$ has degree
$n-2\ge2$, Boolean intersection makes $F_w$ affine there.

If $K\le4$, the canonical budget
$\deg P\le K-M+1$ already makes $P$ affine.
Otherwise $n\ge6$. Suppose $B\ne0$, translate $q_D$ to zero,
and put $p(w)=P(w)\oplus P(0)$.
Choose $e,f$ with $B(e,f)=1$ and distinct nonzero
$w_1,w_2\in\{e,f\}^\perp$ with $B(w_1,w_2)=0$.
They exist since that space has dimension $n-2\ge4$.
Choose the slice forms for $w_1,w_2,w_1+w_2$ to annihilate $e,f$,
and also $w_2$ for $w_1$. Nonradical vectors use their prescribed
polar forms; for radical vectors a form annihilating the indicated
at-most-four-dimensional span exists.
Affineness of $F_w$ implies
$\Delta_e\Delta_f\Delta_wQ(x)=1+p(w)$ on its critical slice.
Evaluate at $x=w_2$ for $w_1$, and at zero for the other two.
The difference identity gives
\[
 1+p(w_1+w_2)=(1+p(w_1))+(1+p(w_2)).
\]
But quadratic refinement and $B(w_1,w_2)=0$ make its two sides
differ by one. Thus $B=0$.
\end{proof}

\begin{lemma}[Quadratic Walsh star function]
\label{lem:app-walsh-star}
On a four-space centered at zero, for quadratic Boolean $Q$ put
$j_Q(a)=\operatorname{wt}(Q|_{\ker a})/2\bmod2$ for $a\ne0$.
This extends to a quadratic function on the dual, and its polar
form vanishes if and only if $B_Q=0$.
On a four-flat $X$ with $\sigma_4(D;X)=1$, the active cubes are
$C_a=q+\ker a$ for a unique $q$, and
\[
 t_F(a):=\sigma_3(F;C_a)=\sigma_4(F;X)+a(v_F)
 \]
for some $v_F$, for every Boolean $F$.
\end{lemma}
\begin{proof}
Let $\mathcal W(a)=\sum_y(-1)^{Q(y)+a(y)}$.
The indicator of $\ker a$ gives
$j_Q(a)=(\mathcal W(0)+\mathcal W(a))/8\bmod2$.
The numerator is divisible by eight. If $B_Q$ has rank zero,
$\mathcal W$ is supported at one point with value $\pm16$, and $j=0$.
If its rank is two, $\mathcal W$ has values $\pm8$ on an affine
two-plane $T$ in the dual and zero elsewhere; hence
$j_Q(a)=1_T(0)+1_T(a)$. The indicator of a codimension-two affine
plane is quadratic with nonzero polar form.
If its rank is four, $\mathcal W(a)=\mathcal W(0)(-1)^{Q^*(a)}$
with $\mathcal W(0)=\pm4$ and $Q^*$ nondegenerate quadratic,
so $j_Q=1+Q^*$. These Walsh formulas follow by splitting into
symplectic coordinate pairs for $B_Q$ and summing each four-point
factor; linear terms translate the support, and completing the
quadratic square gives $Q^*$.
The assertion about $D$ follows from its quartic and cubic jet.
Finally $1_{\ker a}(y)=1+a(y)$ over $\mathbb F_2$, proving the
affine expression for $t_F$.
\end{proof}

\begin{theorem}[Fixed-base separation]
\label{thm:app-fixed-base}
If $W$ has dimension $K+1$, $K\ge3$, $k(U_{\phi})\le K$, and $D$ has
full degree on $W$, some $D$-active cube has $P_\phi\ne0$.
\end{theorem}
\begin{proof}
Suppose every $D$-active cube is erased.
After removing a constant phase, write
$\phi=G/2^M$, where $2^M$ is the largest reduced
denominator of a nonconstant coefficient.
Use the pointwise binary expansion
$G=P+2Q+4R+\cdots$, with Boolean digit functions
$P,Q,R,\ldots$.
If $M\ge4$,
Lemma~\ref{lem:app-dac} makes the top bit $P$ affine.
Galois parity and Boolean intersection make the next pointwise bit
$Q$ quadratic.
On an erased active cube all $W_\ell(G)$ are multiples of four.
Apply odd-index parity at the effective denominator $2^{M-2}$.
For $M\ge5$ the number of odd indices is even.
For $M=4$, even indices give signs and odd indices zero, so the
number of odd indices is odd (seven minus an even number).
Summing these index parities gives
\begin{equation}
 \sigma_3(R)=\epsilon_M+\chi_P(C)+j_Q(C),
 \label{eq:app-carry-descent}
\end{equation}
Here $j_Q(C):=\operatorname{wt}(Q|_C)/2\pmod2$,
where $\operatorname{wt}$ counts the points on which
$Q$ equals one. On a star cube $C_a=q+\ker a$,
this is the function of the normal $a$ described in
Lemma~\ref{lem:app-walsh-star}, after translating $q$
to the origin.
We set $\epsilon_4=1$ and $\epsilon_M=0$ for $M\ge5$.
The indicator $\chi_P(C)$ equals one precisely when
$P|_C$ is nonconstant.
Indeed $\sum_{\ell\ne0}W_\ell(Q)=8Q(0)-\operatorname{wt}(Q)$,
and an affine nonconstant $P$ has one nonzero contrast $\pm4$.

On each $D$-active four-flat, $t_R$ is affine in the normal $a$.
If the linear part $p$ of $P$ were nonzero there, choose a
two-dimensional subspace $L$ of the dual with $p\notin L$ and with
zero restricted polar form for $j_Q$. To construct it, choose
$u\notin\langle p\rangle$ and $v\in u^\perp$ outside
$\langle u,p\rangle$; $u^\perp$ has dimension at least three.
On the four points of $p+L$, the sums of $t_R,\epsilon_M,j_Q$
are zero, whereas $\chi_P$ is zero at $p$ and one at the other
three. This contradicts \eqref{eq:app-carry-descent}.
Thus $P$ is constant there. The same equation makes $j_Q$ agree
with an affine function at every nonzero dual point. They agree also
at zero: a nonzero function supported only there has degree four,
whereas their difference has degree at most two.
Hence $B_Q=0$ on the four-flat.
Full degree of $D$ supplies an active translate in every
four-dimensional direction space. Every direction and pair of
directions belongs to such a space; therefore $P$ is globally
constant and $Q$ globally affine. Discard the constant top bit
as a global phase and repeat. This lowers the denominator only
after proving that the discarded bit is constant.

At denominator at most two no cube is erased: its contribution is
a sum of seven signs. At denominator four, erased active cubes
force $\sigma_3(Q)=1$ for the quarter bit $Q$.
Boolean support rigidity gives $\deg(D\oplus Q)\le2$.
Thus $Q$ has full degree $K+1$, violating the canonical quarter
budget $\deg Q\le K-1$.

At denominator eight write $\phi=(P+2Q+4R)/8$ pointwise.
Odd-index parity first gives $\deg P\le2$.
For affine $P|_C$, erasure is equivalent to $\sigma_3(Q)=1$.
For rank two with radical $w$, the character indices at denominator
four have parity $1+\Delta_wP+\ell(w)+\sigma_3(Q)$.
The nonzero even-index class cannot have size three.
It follows that $\sigma_3(Q)=\Delta_wP$; the four remaining signs
have product $(-1)^{\Delta_wP}$, so cancellation requires
$\Delta_wP=0$ and $\sigma_3(Q)=0$.
On a critical four-flat, polar rank zero gives $t_Q=1$ on all
fifteen star cubes. Rank two gives $t_Q=1$ on the three
rank-zero cubes whose normals form a dual plane. In either case
their affine star law yields $\sigma_4(Q)=1$.
Rank four has a rank-two cube for each nonzero radical $w$;
the required $\Delta_wP=0$ on the cube centered at $q$ gives
$P(q+w)=P(q)$ for all $w$, contradicting rank four.
Hence $\operatorname{Act}_4(D)\subseteq\operatorname{Act}_4(Q)$,
and Boolean support rigidity forces $Q$ to have full degree $K+1$.
The coefficientwise quarter bit is $Q\oplus C_P$.
For $K=3$ the budget makes $P$ affine and $\deg C_P\le2$;
for $K\ge4$, $\deg C_P\le4<K+1$.
A full-degree quarter coefficient therefore survives, again
contradicting its level budget.
\end{proof}

\subsection{Separation in the Presence of a Quarter-Valued Difference}

We say that a cube $C$ separates the pair $(\phi,H)$ if
\begin{equation}
    P_\phi(C)+P_{\phi+H/4}(C)\ne0.
    \label{eq:app-pair-separation}
\end{equation}
For brevity, we also call such a cube a breaking cube.

\begin{lemma}[Breaking Star Law]
\label{lem:app-breaking-star}
Let $\phi=\gamma+(P+2S+4T)/8$ pointwise, with $P,H$ quadratic,
$B_P=B_H\ne0$, and $P\oplus H$ affine. Suppose that
$P_\phi(C)+P_{\phi+H/4}(C)=0$
for every $D$-active cube $C$.
Then every $D$-active four-flat satisfies
$\sigma_4(S)=1$.
\end{lemma}
\begin{proof}
On a critical four-flat of polar rank zero, all star cubes have
$H$ affine; nonbreaking is erasure and forces $t_S=1$.
In rank two the three rank-zero star cubes likewise have $t_S=1$.
Their normals form a two-plane, giving $\sigma_4(S)=1$.

In rank four, put $B:=B_P=B_H$ and
$\lambda:=P\oplus H$.
Let $\lambda_1$ be the linear part of the affine
function $\lambda$, so
$\lambda_1(w)=\lambda(q+w)\oplus\lambda(q)$.
Write $a=B(w,\cdot)$,
$a_H=H(q+w)\oplus H(q)$, and $a_P=a_H+\lambda_1(w)$.
For the character class $\ell(w)=1+a_H$ in
\eqref{eq:app-breaking}, the effective index at denominator four
has parity $\lambda_1(w)+t_S(a)$.
If it is odd all terms vanish. If it is even and $a_H=1$,
three signs cannot cancel. If it is even and $a_H=0$,
four signs have product $(-1)^{a_P}$, so cannot cancel when $a_P=1$.
Indeed, for any integer $F$,
$\sum_{\ell(w)=1}W_\ell(F)=4(F(0)-F(w))$.
Summing the effective indices and dividing by two leaves parity
$P(0)-P(w)=a_P$; the $S$ and $T$ contributions are even.
Thus nonbreaking forces
$t_S(B(w,\cdot))=1+\lambda_1(w)$ whenever $a_H(w)=1$ or
$\lambda_1(w)=1$.
The left side plus the right side is affine in $w$ and vanishes
on $\{a_H=1\}$. This set is not contained in an affine hyperplane:
a nondegenerate quadratic restricted to any three-dimensional
hyperplane has polar rank at least two and is nonconstant, so it
takes the value one on both sides of every hyperplane.
The affine function is therefore identically zero.
At $w=0$ its value is $\sigma_4(S)+1$, giving the conclusion.
\end{proof}

\begin{theorem}[Robust critical-flat separation]
\label{thm:app-robust}
Let $W$ have dimension $K+1$, $K\ge3$, let $k(U_{\phi})\le K$, and
let $H$ be quadratic with every $H$-active plane erased for $4\phi$.
For every full-degree Boolean $D$ on $W$, some $D$-active cube has
$P_\phi+P_{\phi+H/4}\ne0$.
\end{theorem}
\begin{proof}
Suppose no such cube exists. If $H$ is affine,
Lemma~\ref{lem:app-cube-transfer} reduces the assertion to
Theorem~\ref{thm:app-fixed-base}.
Otherwise use Lemma~\ref{lem:app-radical}.
In its half-valued branch $4\phi=\beta+P/2$ with $P\oplus H$ affine.
Write pointwise $\phi=\gamma+(P+2S+4T)/8$.
The coefficientwise quarter bit $Q$ satisfies $S=Q\oplus C_P$.
The breaking star law and equal Pfaffians imply
\[
 \operatorname{Act}_4(D)\subseteq
       \operatorname{Act}_4(Q\oplus C_H).
\]
Support rigidity gives $\deg(D\oplus Q\oplus C_H)\le3$.
Since $P$ has nonzero quadratic polar form, its quadratic terms with reduced denominator eight require $K\ge4$. But $\deg Q\le K-1$,
$\deg C_H\le4\le K$, and $\deg D=K+1$, a contradiction.

It remains to prove the rank-two quotient branch explicitly.
In coordinates with $\pi:W\to\mathbb F_2^2$ the first two coordinates,
write
\[
 \phi=\psi\circ\pi+A_Q/4+A_R/2,\qquad \deg Q\le K-1.
\]
Choose $\psi(y)=\phi(y,0)$; the remainder is quarter-valued because
$4\phi$ descends. Its quarter ANF coefficients involving other
coordinates retain the degree budget, and the two-coordinate
terms also satisfy it. Half phases do not affect zero breaking sums.
On a $D$-active four-flat $X$ centered at $q$, put
$t_Q(a)=\sigma_3(Q;q+\ker a)$, an affine function of $a$.

If $\dim\pi(X-q)=0$, the quotient phase is constant and nonbreaking
gives $t_Q(a)=1$ for every nonzero $a$, hence $\sigma_4(Q;X)=1$.
If that dimension is one, one normal $p$ makes the cube projection
zero and gives $t_Q(p)=1$. The other fourteen cubes see two core
values $\psi_0,\psi_1$. Set $r=e(4(\psi_1-\psi_0))$.
For such a cube, $H$ is affine, so nonbreaking means erasure.
The six characters other than the core character have cosine
zero when $t_Q=1$, or a sign when $t_Q=0$.
The remaining character is, up to sign,
$\sin(8\pi(\psi_1-\psi_0))$ in the first case and
$\cos(8\pi(\psi_1-\psi_0))$ in the second.
The six signs have an even sum; cancellation with a number in
$[-1,1]$ requires that number zero.
Consequently $r\in\mu_4$ and $(-1)^{t_Q}=-r^2$.
All fourteen values of $t_Q$ are the same. A nonconstant affine
function on a four-space takes each value at only eight points.
Thus $t_Q$ is constant and its value at zero is one.

If the projection dimension is two, the three normals
$a_1,a_2,a_1+a_2$ in $\pi^*((\mathbb F_2^2)^*)$ give cubes
of projection rank one. Apply the preceding two-value calculation
to the three ratios $r_i$ from $\pi(q)$ to the other three points:
each $r_i\in\mu_4$, with $t_Q(a_i)=1$ exactly when $r_i^2=1$.
Quotient plane compatibility gives $e_2(1,r_1,r_2,r_3)=0$.
The erased-plane normal form has product $-\lambda^4=-1$,
since all four roots belong to $\mu_4$. Hence an even number of
the ratios are imaginary. The sum of the three $t_Q$ values is
one, and the affine star law gives $\sigma_4(Q;X)=1$.
All projection ranks therefore yield
$\operatorname{Act}_4(D)\subseteq\operatorname{Act}_4(Q)$.
Support rigidity contradicts $\deg Q\le K-1<\deg D=K+1$.
\end{proof}

\subsection{Completion of the Hierarchy Identification Proof}

\begin{theorem}[Hierarchy Identification from Affine Responses]
\label{thm:app-identification}
Let $U_{\vartheta_0}$ and $U_{\vartheta_1}$ be diagonal
gates belonging to finite levels of the Clifford hierarchy.
If their labelled line, plane, and cube responses agree,
then
\begin{equation}
    \lambda(U_{\vartheta_0})
    =
    \lambda(U_{\vartheta_1}).
    \label{eq:app-identification-label}
\end{equation}
\end{theorem}
\begin{proof}
First suppose, towards a contradiction, that
\begin{equation}
    3\le K_0:=k(U_{\vartheta_0})
    <k(U_{\vartheta_1}).
    \label{eq:app-cross-level-assumption}
\end{equation}
Under this assumption, we first establish the residual
degree bounds in Proposition~\ref{prop:cube-rigidity},
and then apply Theorem~\ref{thm:app-robust}.

Align the phases by Lemma~\ref{lem:app-gram}, using the common sign
and constant symmetries. Their difference is quarter-valued.
Remove the common half coefficients from the lower-level phase:
$\vartheta_0=\phi+A_T/2$, with $\deg T\le K_0$ and $k(U_{\phi})\le K_0$.
Write the aligned difference as $A_H/4+A_J/2$.
Plane transfer makes all $H$-active planes erased.
The plane degree theorem gives $\deg H\le K_0-1$.
Canonical coefficient comparison now forces $\deg J>K_0$ if the
other level is larger: terms with reduced denominator at least eight retain
an odd numerator and the same hierarchy contribution; quarter terms
have degree at most $K_0-1$, and the original half terms at most $K_0$.
Only a new half coefficient above degree $K_0$ can raise the level.
Lemma~\ref{lem:app-high-selector} then gives $\deg H\le2$.

If $K_0\ge4$, the carry degree at most four cannot cancel the
degree of $J$. If $K_0=3$ and $B_H$ had rank at least four,
radical globalization would give $4\phi=\beta+P/2$ with
$B_P=B_H\ne0$, requiring a quadratic term with reduced denominator eight and
level at least four. Thus its rank is at most two, its carry has
degree at most three, and again $\deg K_{\rm pt}=\deg J>K_0$.
Extract an active $(K_0+1)$-flat for $K_{\rm pt}$.
On it robust separation produces an active breaking cube.
But equality of the cube  response and pointwise carry transfer require
\[
 P_\phi(C)=(-1)^{\sigma_3(K_{\rm pt};C)}P_{\phi+H/4}(C),
\]
contradicting its breaking property.

Finally suppose one gate is Clifford. Its labelled line response has constant
$e(4\vartheta)$, so the other differs by $A_H/4+A_J/2$.
All Clifford planes have centered plane contribution $72\ne0$.
Plane transfer therefore forces $H$ affine.
The coefficient lift $A_H/4$ is a diagonal Clifford, so it can be
removed. Clifford cube contributions are $1344$; half transfer forces
$\sigma_3(J)=0$ on every cube, hence $\deg J\le2$.
In dimensions below three this last degree bound is automatic.
The other gate is Clifford as well. This argument is separate from
critical-flat separation and closes the boundary without circularity.
\end{proof}

\section{Rank-Compressed Affine Reconstruction}
\label{app:rank-compressed}
This appendix constructs the local decoder used in
Sec.~\ref{subsec:protocol-rejection-certificates} and
proves the query bound in
Eq.~\eqref{eq:protocol-local-decoder-cost}.

We work in affine coordinates on a $q$-dimensional
support, write $N=2^q$, and let $\vartheta$ be the
restricted phase of a diagonal gate belonging to a
finite level of the Clifford hierarchy. Put
$g=4\vartheta\pmod1$.

Each query returns the exact global $F_2$ response
of a uniform affine stabilizer probe, with one
application of the gate per output state.
All remaining operations are classical computations
on the exact responses.

The decoder first reconstructs the line responses,
then determines the plane responses by linear
constraints, and finally resolves the remaining
ambiguity using cube responses.

\subsection{The Remaining Ambiguity after Plane Constraints}

\begin{theorem}[Universal plane defect]
\label{thm:app-plane-defect}
For any dyadic $g$ on a binary $q$-space with $N=2^q$, let $R_2(g)$
be the span over $\mathbb F_2$ of incidence vectors of its non-erased
planes, and let $\mathcal K_2(g)=R_2(g)^\perp$.
Then $\operatorname{RM}_1\subseteq\mathcal K_2(g)$ and
\[
 d_2(g):=\dim\mathcal K_2(g)-(q+1)\le1.
\]
\end{theorem}
\begin{proof}
Every affine function has even sum on a plane.
For nonaffine $H\in\mathcal K_2$, all its active planes are erased.
If $\deg H\ge3$, Lemma~\ref{lem:app-high-selector} gives
$g=\beta+P/2$ with $P\oplus H$ affine.
If $H$ is quadratic, Lemma~\ref{lem:app-radical} gives either the
same alternative or the rank-two quotient alternative.
In both cases the erased planes are exactly $\operatorname{Act}_2(H)$:
in the sign case use Lemma~\ref{lem:app-plane-normal}, and in the
quotient case use the final calculation of the radical lemma.
For any other nonaffine $F\in\mathcal K_2$,
$\operatorname{Act}_2(F)\subseteq\operatorname{Act}_2(H)$.
Boolean support rigidity makes $F\oplus H$ affine.
Thus $\mathcal K_2$ is either $\operatorname{RM}_1$ or
$\operatorname{RM}_1+\langle H\rangle$.
No hierarchy-identification theorem was used.
\end{proof}

\subsection{Adaptive Reconstruction and Query Complexity}

\begin{theorem}[Constructive decoder and exact-response query count]
\label{thm:app-decoder}
The complete labelled family of line, plane, and cube
responses, and hence the hierarchy label
$\lambda(U_\vartheta)$ defined in
Eq.~\eqref{eq:hierarchy-label}, can be reconstructed
adaptively in at most
\[
 A(q)=
 \begin{cases}
 0,&q=0,\\
 1,&q=1,\\
 6,&q=2,\\
 5\cdot2^q-3q-2\binom q2-6,&q\ge3
 \end{cases}
\]
exact $F_2$ queries. The procedure requires no prior
upper bound on the reduced denominator exponents
or the hierarchy level.
\end{theorem}
\begin{proof}
\emph{Step 1: Reconstruct the line responses.}
Fix a point $0$ and query its $N-1$ lines. Extract
$c_x=\cos(2\pi(g(x)-g(0)))$.
If all $c_x^2=1$, these determine all pair cosines.
Otherwise choose $p$ with $c_p^2\ne1$ and query its $N-2$ new lines.
Let $d_x$ be the extracted cosine between $p$ and $x$. Then
\[
 c_{xy}=c_xc_y+
 \frac{(d_x-c_pc_x)(d_y-c_pc_y)}{1-c_p^2}.
\]
This is obtained by eliminating the sine coordinates from
$d_x=c_pc_x+s_ps_x$. Thus $2N-3$ queries recover the line response and
a representative $g$ up to its common orthogonal symmetry.

\emph{Step 2: Reconstruct the plane responses.}

Whenever a plane or cube is queried, its exact-hull
contribution is obtained from the returned response
using Eq.~\eqref{eq:affine-primitive-recursion}.
All lower-dimensional contributions needed for this
subtraction have already been reconstructed.

Choose a reference phase $\vartheta_{\rm ref}$ satisfying
$4\vartheta_{\rm ref}=g\pmod1$ pointwise.
An aligned true phase differs by $H/4+J/2$ pointwise.
Compute all reference plane contributions.
On a non-erased plane, the observed centered contribution divided by
the reference centered contribution is $(-1)^{\sigma_2(H)}$.
Choose an incidence row basis of the non-erased planes and query it.
The number of rows is
$r_2=N-q-1-d_2$. Linear elimination recovers $H$ modulo
$\mathcal K_2$ and hence every plane contribution.
By the defect theorem its possibilities modulo affine functions are
at most two, represented by $H_1,\ldots,H_m$, $m\le2$.

\emph{Step 3: Reconstruct the cube responses.}
For $\vartheta_j=\vartheta_{\rm ref}+H_j/4$,
compute its entire cube vector
$b_j=(P_{\vartheta_j}(C))_C$.
Changing $H_j$ by affine Boolean $L$ changes the phase by $L/4$
and a half-valued function, since Boolean addition creates a carry.
The phase $L/4$ is Clifford: the integer expansion of a parity
has linear coefficients $1$ and quadratic coefficients $-2$ modulo
four. Its cube contrasts are integral.
Thus the true cube vector lies in one of at most $m$ orbits
\[
 \mathcal O(b_j)=\{((-1)^{\sigma_3(J;C)}b_j(C))_C:J\text{ Boolean}\}.
\]
Identical orbits can be merged.

For completeness we give a finite separator for distinct orbits.
If their coordinate magnitudes differ, that cube separates them.
Otherwise omit zero coordinates and solve the linear sign system
that would identify the two vectors.
If it is inconsistent, a row basis and one inconsistent additional
row form a separating query set of size at most $r_3+1$, where
\[
 r_3\le N-1-q-\binom q2.
\]
This inequality holds because all cube incidences annihilate
$\operatorname{RM}_2$, of dimension $1+q+\binom q2$.
Query such a separator for two remaining orbits; the answers delete
at least one. At most $m-1$ rounds suffice.
In the surviving orbit, query a row basis on its nonzero coordinates
to determine all signs, costing at most $r_3$ more queries.
Already queried coordinates may be reused.
Hence the cube cost is at most
$(m-1)(r_3+1)+r_3=m(r_3+1)-1$.
\emph{Step 4: Count the queries.}
If $d_2=0$, then $m=1$ and the total is at most
$4N-2q-\binom q2-5$.
If $d_2=1$, the total is at most
$5N-3q-2\binom q2-6$, larger by
$N-q-\binom q2-1\ge1$ for $q\ge3$.
For $q=2$, five line queries and at most one plane query suffice;
for $q=1$ there is one line.
\emph{Step 5: Recover the hierarchy label.}
Finally an actual finite label decoder can be specified without a
hidden phase oracle. Enumerate the four fourth roots at each point
of the recovered $e(g)$, modulo a fixed global phase. These are
finitely many dyadic phase candidates. Keep those with the reconstructed
response. Compute each candidate's canonical coefficients by
multilinear M\"obius inversion, or equivalently by multiplicative
products of its phase roots with integer exponents.
Repeated squaring determines the order of each nonconstant coefficient
root, terminating because the gate belongs to a finite
level of the Clifford hierarchy.
If all nonconstant reduced terms have weight at most
two, return the label "$k\le2$".
Otherwise return the maximum weight $|S|+m-1$.
Theorem~\ref{thm:app-identification} guarantees the same label for
every survivor. All queried choices depend only on previous responses.
This is a constructive finite algorithm; neither polynomial classical
time nor a finite-shot sample bound is asserted.
\end{proof}

\section{Arithmetic Certificates for Randomized Identification}
\label{app:arithmetic-protocol}

This appendix proves the arithmetic certificates used
in Sec.~\ref{subsec:protocol-rejection-certificates}.
We first show that a random affine restriction exposes
a phase component whose hierarchy contribution exceeds
the candidate threshold. We then prove that such
restrictions violate a necessary arithmetic condition
for lower-level gates: a cyclotomic lattice condition
for thresholds $s\ge4$, and an integrality condition
for $s=3$.

Throughout, $G_\vartheta$ is the rescaled response
defined in Eq.~\eqref{eq:G-affine-response}.
All tests use exact algebraic responses.

\subsection{Random Restrictions above a Candidate Level}

Write the nonconstant terms of the reduced phase
polynomial as $c_SM_S/2^{m_S}$, with $c_S$ odd.
For each denominator exponent $m$, define
\begin{equation}
    P_m:=\bigoplus_{S:\,m_S=m}M_S.
    \label{eq:app-denominator-selector}
\end{equation}
Thus $P_m$ records the monomials whose reduced
coefficients have denominator $2^m$.

\begin{lemma}[Random activation probability]
\label{lem:app-activation}
If $k(U_\theta)>s$, $s\ge3$, choose the largest
denominator exponent $m_*$ for which
$\delta:=\deg P_{m_*}>s-m_*+1$.
A uniformly random affine $\delta$-flat activates its top coefficient
with probability greater than $1/4$.
On such a flat $B$, the restricted phase admits
a decomposition
\[
    \theta|_B=\alpha+H/2^{m_*},
    \qquad
    \deg_{\rm nc}\alpha\le s,
    \qquad
    \sum_{b\in B}H(b)\equiv1\pmod2,
\]
where $H$ is integer-valued. Moreover,
$k(U_{\theta|_B})>s$.
Sampling the dimension uniformly from $1,\ldots,n$ makes this event
have probability greater than $1/(4n)$.
\end{lemma}
\begin{proof}
The degree-$\delta$ polarization of $P_{m_*}$ is a nonzero
alternating $\delta$-linear form. Dependent direction tuples give zero.
A nonzero alternating $j$-form has radical of codimension at least $j$:
a tuple on which its value is one gives $j$ independent contraction
functionals. Sequential independent uniform vector draws therefore
keep the remaining contraction nonzero with probability at least
$\prod_{j=1}^{\delta}(1-2^{-j})>1/4$.
For $\delta\ge2$ the first two factors give $3/8$ and the remaining
product exceeds $1-\sum_{j\ge3}2^{-j}=3/4$; for $\delta=1$ it is
$1/2$. Conditioning on linear independence improves the probability,
since every successful tuple is independent.
The top derivative is constant in the basepoint, so random translation
does not reduce this probability.

All higher-resolution selectors satisfy their degree budget by
maximality of $m_*$; their sum is $\alpha$ of level at most $s$.
Put all remaining terms into the integer numerator $H$ at resolution
$m_*$. Lower-resolution numerators are even and cannot change the
activated parity. A canonical degree-$\delta$ coefficient at resolution
$m_*$ survives: the background has no coefficient of this weight,
and lower-resolution terms cannot cancel its odd numerator.
This proves the restricted level excess and the decomposition.
Finally the dimension sampler chooses $\delta$ with probability $1/n$.
\end{proof}
We call a restriction obtained in the successful event
of Lemma~\ref{lem:app-activation} an activated restriction.
The following results show how its response excludes
the candidate threshold.

\subsection{Arithmetic Certificates for Thresholds at Least Four}

\begin{lemma}[Dyadic valuations and exponential sums]
\label{lem:app-arithmetic}

For $M\ge1$, write
$\zeta_{2^M}:=e(1/2^M)$,
$R_M:=\mathbb Z[\zeta_{2^M}]$, and
$\pi_M:=1-\zeta_{2^M}$.

In $R_M=\mathbb Z[\zeta_{2^M}]$, $\pi_M=1-\zeta_{2^M}$ is prime,
$2$ is a unit times $\pi_M^{2^{M-1}}$, and the normalized valuation
$v_2$ satisfies $v_2(2)=1$.
For an odd $c$,
$v_2(1-\zeta_{2^m}^c)=2^{1-m}$.
If a phase $f$ on $\mathbb F_2^d$ has nonclassical degree at most
$t\ge1$, then
\[
 v_2\left(\sum_y e(f(y))\right)\ge d/2^{t-1}.
\]
Zero has infinite valuation.
A sum over an $r$-dimensional direction subspace lowers
nonclassical degree by $r$; multiplying a phase by two lowers it
by one.
\end{lemma}
\begin{proof}
The quotient $R_M/(\pi_M)$ is $\mathbb F_2$, because the minimal
polynomial is $X^{2^{M-1}}+1$ and setting $X=1$ gives two.
Every odd conjugate of $1-\zeta$ is associated to it:
their quotient is an algebraic integer of norm one, hence a unit.
Multiplying all conjugates gives two, proving the factorization.
For an embedded smaller root, its norm in the larger field is
$2^{2^{M-m}}$, giving the valuation formula.
Primality gives the product rule for powers of $\pi_M$; the
factorization of two makes the valuation finite on every nonzero
integer of this ring and extends it to its fraction field.

Write the canonical phase, modulo a constant, as
$\sum_S c_SM_S/2^{m_S}$. Expand
$e(f)=\prod_S(1+u_SM_S)$, with
$u_S=e(c_S/2^{m_S})-1$.
A selected family $I$ with union $J$ contributes
$2^{d-|J|}\prod_{S\in I}u_S$ to the sum.
Its valuation is at least
\[
 d-|J|+\sum_{S\in I}2^{1-m_S}
 \ge d-|J|+\frac{\sum_{S\in I}|S|}{2^{t-1}}
 \ge \frac d{2^{t-1}}.
\]
Here $|S|+m_S-1\le t$ implies
$|S|2^{m_S-1}\le2^{t-1}$, and $|J|\le d$.
The ultrametric inequality proves the bound.
Finally summing along $h$ gives
$f(x)+f(x+h)=2f(x)-\Delta_hf(x)$.
Both terms lower degree by one, by the normal form and the
definition by additive differences. Iteration proves subspace descent.
\end{proof}

\begin{theorem}[Low-level lattice containment]
\label{thm:app-lattice}
For $s\ge4$, $q\ge2^{s-1}$, and $\deg_{\rm nc}\alpha\le s$,
\[
 G_\alpha(\mathbb F_2^q)\in256R_s.
\]
In the standard power basis its coefficients have absolute value
at most $2^{4q}$.
\end{theorem}
\begin{proof}
For each triple of directions, the third derivative has degree at
most $s-3$. Its sum over basepoints has valuation at least
$q/2^{s-4}$. In $R_s$ this is $\pi_s$-valuation at least $8q$.
Summing over triples preserves it, and $8q\ge8\cdot2^{s-1}$ is
the $\pi_s$-valuation of $256$. The scalar is in $R_s$ because
the nonconstant denominators of $\alpha$ are at most $2^s$;
constants cancel in derivatives.
There are $2^{4q}$ root terms. Reducing each exponent by
$\zeta_{2^s}^{2^{s-1}}=-1$ contributes $\pm1$ to one power-basis
coefficient, proving the bound.
\end{proof}

For a $j$-dimensional affine subspace $C=a+V$,
choose coordinates $M:\mathbb F_2^j\to V$ and write
\begin{equation}
    W_\ell(\alpha;C)
    :=
    \sum_{y\in\mathbb F_2^j}
    (-1)^{\ell\cdot y}\alpha(a+My).
    \label{eq:app-general-walsh-contrast}
\end{equation}
This extends the cube contrast from
Eq.~\eqref{eq:app-cube-walsh-contrast}
to lines and planes.

\begin{lemma}[Level-set degree and trace-star parity]
\label{lem:app-trace-star}
For a phase of nonclassical degree at most $t$, the indicator of
any level set has Boolean degree at most $2^t-1$.
Let $\tau_s:R_s\to\mathbb Z$ extract the constant power-basis
coefficient. For $\deg_{\rm nc}\alpha\le s$, $s\ge4$, and
$q\ge2^{s-1}$, define, on a $j$-flat $C$ for $1\le j\le3$,
\[
 b_j(C)=\sum_{\ell\ne0}
 \tau_s\!\left(\cos(2\pi\,2^{3-j}W_\ell(\alpha;C))\right).
\]
Each $b_j(C)$ is integral and, for each point $x$,
$\sum_{C\ni x}b_j(C)$ is odd.
Consequently if $\sum_xH(x)$ is odd for an integer function $H$,
then $\sum_C\sigma_j(H\bmod2;C)b_j(C)$ is odd.
\end{lemma}
\begin{proof}
Translate the level to zero and write the phase as $F/2^M$,
with integer canonical numerator and $b=t-M+1\ge1$.
A coefficient $a_S$ of valuation $v$ has $|S|\le b+v\le b2^v$.
In the Boolean polynomial ring,
\[
 (1+z)^F=\prod_S[1+M_S((1+z)^{a_S}-1)].
\]
The factor for $S$ begins at $z^{2^v}$.
Hence the coefficient of $z^r$ has degree at most $br$.
By the binary binomial formula the $j$th bit of $F$ is the
coefficient of $z^{2^j}$, of degree at most $b2^j$.
The zero-level indicator is the product of one plus each of the
$M$ bits, of degree at most $b(2^M-1)\le2^t-1$.
The last inequality follows by induction on $b$ from
$b(2^M-1)\le2^{M+b-1}-1$.

The trace of a dyadic cosine is $1,-1$, or zero, according as
its phase is zero, one half, or neither.
Modulo two it is therefore the indicator that twice its phase is zero.
For a fixed $x$, a pair consisting of a $j$-flat through $x$
and a nonzero character corresponds to a $(j-1)$-subspace $W$
and a nonzero coset $v+W$ outside it.
Set
$\gamma_W(y)=2^{3-j}\sum_{w\in W}\alpha(y+w)$, a phase on the
quotient of degree at most $s-2$ by subspace descent.
The relevant doubled contrast is
$2(\gamma_W(x+v)-\gamma_W(x))$, of degree at most $s-3$.
The quotient dimension $q-j+1$ is larger than
$2^{s-3}-1$. Its zero-level indicator therefore has even total
sum: any Boolean polynomial of degree below the dimension sums
to zero modulo two. Omitting the zero coset, where the indicator
is one, gives odd parity.
The number of $(j-1)$-subspaces is odd: the Gaussian binomial
$\prod_{i=0}^{j-2}(2^{q-i}-1)/(2^{j-1-i}-1)$ has odd numerator
and denominator. Summing over $W$ proves the star parity.
Finally exchange the sums over points and flats to obtain the
last assertion.
\end{proof}

\begin{theorem}[Activated lattice exclusion]
\label{thm:app-exclusion}
Let $s\ge4$, $q\ge2^{s-1}$,
$\deg_{\rm nc}\alpha\le s$, and let $H$ be integer-valued with odd
total sum. For any $m\ge1$, put $\theta=\alpha+H/2^m$.
Then $G_\theta\notin256R_s$.
This is a sufficient exclusion certificate, not a characterization
of every phase above level $s$.
\end{theorem}
\begin{proof}
For $m=1,2,3$ set $j=4-m$.
contributions below dimension $j$ are unchanged.
At dimension $j$ the perturbation shifts every cosine by
$H$-parity times one half; the coefficient of the cosine sum is
$c_1=2,c_2=24,c_3=192$.
Thus
\[
 \tau_s(G_\theta-G_\alpha)
  =-2c_j\sum_C\sigma_j(H\bmod2;C)b_j(C)+E,
\]
where $E$ has higher two-adic valuation.
The sum is odd by Lemma~\ref{lem:app-trace-star}.
For higher-dimensional contributions all traces are integral:
their phases are dyadic, so each cosine trace is $0,\pm1$.
Their coefficients are $24$ or $192$, of valuations three or six,
strictly greater than the leading valuations for the applicable
$j$. The leading valuations of the displayed trace are,
for $m=1,2,3$, respectively $7,4,2$.
The background trace is divisible by $256$, proving exclusion.

For $m\ge4$ work in a common cyclotomic ring containing both phases.
Write $Z_\eta=\sum_x e(4\eta(x))$.
The exponential-sum bound gives
$v_2(Z_\alpha)\ge q/2^{s-3}\ge4$.
With $w=\zeta_{2^{m-2}}$,
\[
 Z_\theta-Z_\alpha=(w-1)
       \sum_x e(4\alpha(x))\,\frac{w^{H(x)}-1}{w-1}.
\]
The second factor reduces modulo the common uniformizer to
$\sum_xH(x)=1$ in $\mathbb F_2$, so is a unit there.
Hence $v_2(Z_\theta)=2^{3-m}$ and
$v_2(|Z_\theta|^2)=2^{4-m}\le1$; conjugation preserves valuation.
The sum of point and line contributions is
$6N^2-6N+|Z_\theta|^2$, $N=2^q$.
Its integer part has valuation $q+1\ge2$.
Every plane contribution has valuation at least two and every cube
contribution at least five, since a dyadic cosine is half a sum of
two algebraic integers and their coefficients are $24,192$,
respectively (the plane constant is $96$).
Thus $|Z_\theta|^2$ is the unique term of least valuation in $G_\theta$,
and $v_2(G_\theta)=2^{4-m}<8$. Membership in $256R_s$ is impossible.
The residue calculation used the common uniformizer, rather than
assuming that the background has the same original denominator.
\end{proof}

\subsection{The Level-Three Integrality Test}

\begin{theorem}[Unconditional level-three integrality]
\label{thm:app-level-three}
For a $q$-flat, every level-at-most-three phase satisfies
$G_\beta/2^{2q}\in\mathbb Z$.
An activated flat arising from the largest violating resolution
above threshold three violates this integrality condition.
\end{theorem}
\begin{proof}
A nonclassical quadratic phase $h$ has flat Walsh magnitudes.
Indeed $D_v e(h)=\gamma(v)(-1)^{B(v,y)}$ for a symmetric
bilinear form $B$ (its diagonal may be nonzero).
Expanding $|\widehat{e(h)}(z)|^2$ and summing over $y$ leaves only
$v$ in the radical. On that radical $\gamma$ is a real character,
so character orthogonality gives values zero or $2^{-\operatorname{rank}B}$,
on an affine coset of size $2^{\operatorname{rank}B}$.
For $\beta$ of degree at most three, each directional derivative
is quadratic. Therefore
$F_2=\sum_x2^{-\operatorname{rank}B_x}$ and
$G_\beta=2^{3q}\sum_x2^{-\operatorname{rank}B_x}$ is divisible
by $2^{2q}$.

Let $m_*$ be the largest resolution violating threshold three,
and let $q$ be its activated Boolean degree; in the notation of
Lemma~\ref{lem:app-activation}, $q=\delta$, so the activated flat
is a $q$-flat.
If $m_*\ge3$, all nonconstant terms have denominator at most $2^{m_*}$:
higher resolutions would violate the threshold even at degree one.
Write $\theta=F/2^{m_*}$ with odd total numerator.
For $\zeta=\zeta_{2^{m_*}}$ put
$L(u)=2-\zeta^u-\zeta^{-u}$.
At zero phase, the changes of line, plane, and cube contributions are
respectively sums with coefficients $L(4u)$, $12L(2u)$,
and $96L(u)$.
Since $L(u)=-\zeta^{-u}(1-\zeta^u)^2$,
their uniformizer valuations are at least
$8$, $2\cdot2^{m_*-1}+4$, and $5\cdot2^{m_*-1}+2$.
After division by $\pi^8$, the line contribution reduces to the
sum of its numerator differences modulo two, which is
$(2^q-1)\sum_xF(x)=1$.
All other changes have larger valuation. Both the zero-phase
value $2^{4q}$ and $2^{2q}$ have valuation greater than eight:
$q\ge2$ when $m_*=3$, and $q\ge1$ otherwise.
Thus $v_\pi(G_\theta)=8< v_\pi(2^{2q})$, excluding integrality.

If $m_*=2$, then $q\ge3$. The background contains only linear
eighth terms, modulo lower-level terms assigned to the perturbation.
Its centered plane contribution divided by $24$ is odd:
$e(4\alpha)$ is a sign-valued affine character and the plane
formula gives $\pm3$ or $\pm1$.
The quarter perturbation leaves lines fixed and changes each active
plane by an odd multiple of $48$.
The number of active planes is odd, since its parity equals the
odd numerator sum times the odd number of planes through a point.
Cube changes are multiples of $192$: at denominator eight the
background third contrasts are half-integral, and a quarter
perturbation makes each cosine $0,\pm1$.
The background is divisible by $2^{2q}$, so
$v_2(G_\theta)=4<2q$.

If $m_*=1$, then $q\ge4$ and the background has level at most three.
Its cube contribution divided by $192$ is an odd sum of seven signs.
The half perturbation changes active cubes by $384$ times an odd
integer, with an odd number of active cubes.
The other contributions are fixed, and the background is divisible
by $2^{2q}$. Thus $v_2(G_\theta)=7<2q$.
These arguments establish the special test directly; no general
conditional integrality conjecture is invoked.
\end{proof}

\subsection{Correctness and Query Complexity}

\begin{theorem}[Exact predicate, amplification, and stopping]
\label{thm:app-randomized}
The finite set $\mathcal V_{q,s}$ in
Eq.~\eqref{eq:protocol-finite-cyclotomic-set} contains every low-level
large-flat response and excludes every activated response above.
The threshold tests in Proposition~\ref{prop:protocol-one-sided-test}
have perfect completeness and rejection probability greater than
$1/(4n)$ above threshold.
Let $K:=k(U_\theta)$.
Protocol~\ref{prot:cap-free-hierarchy} returns the correct
hierarchy label with probability at least $1-\varepsilon$.
For $K\ge3$, it stops no later than threshold $s=K$;
for $K\le2$, it stops at the initial Clifford test.
Its query count satisfies the bounds in
Theorem~\ref{thm:cap-free-randomized-identification}.
\end{theorem}
\begin{proof}
The lattice theorem and coefficient bound give exactly the finite set
specified in the main text. It is finite in a publicly known basis,
so finite exact equality comparisons decide membership.
At threshold three the integer predicate is also finite:
$0\le G/2^{2q}\le2^{2q}$, so it suffices to compare with the
integers in this interval. For small flats the constructive decoder of
Theorem~\ref{thm:app-decoder} returns their label; restriction cannot
raise the hierarchy level. Large flats use
Theorems~\ref{thm:app-lattice} and~\ref{thm:app-exclusion}.
Threshold three uses Theorem~\ref{thm:app-level-three}.
Lemma~\ref{lem:app-activation} gives the common rejection probability.
The Clifford case is handled exactly by
Eq.~\eqref{eq:protocol-clifford-test}, as justified in
Sec.~\ref{subsec:identification-proof-strategy}.

At threshold $s<K$, all $R_s$ independent trials miss with probability
at most $\exp(-R_s/(4n))\le\eta_s=\varepsilon2^{1-s}$.
At $s=K$ no trial rejects. Summing the error budgets over $s<K$
is less than $\varepsilon$, and halting needs no supplied cap.
A trial costs one query at $s=3$ and at most
$5\cdot2^{2^{s-1}-1}+1$ at $s\ge4$ by the small-flat bound.
Also $R_s\le4n((s-1)\ln2+\ln(1/\varepsilon))+1$.
The sum of these doubly exponential costs through $K$ is bounded
by an absolute constant times its last cost: the ratios of successive
powers $2^{2^{s-1}}$ are at least $16$ for $s\ge4$.
Thus
$Q\le Cn(K+\ln(2/\varepsilon))2^{2^{K-1}}$ for $K\ge4$.
Absorbing $K$ into the doubly exponential factor gives
$2^{O(2^K)}n\log(2/\varepsilon)$.
For $K=3$ the count is $O(n\log(2/\varepsilon))$, and for $K\le2$
one query suffices. These are exact-response query bounds only.
\end{proof}

\section{Higher-Order Hermitian-Pauli Gowers Identities}
\label{app:pauli-gowers}
Here all Fourier transforms and Gowers norms on a binary space are
normalized by uniform averages. Complex conjugation at an odd-weight
vertex is denoted $c^{[\omega]}$ as in the main text.

\subsection{Fourier Cubes and the Arbitrary-State Identity}

We write $\mathcal Z_s^{(m)}$ for the constrained
label tuples defined in Eq.~\eqref{eq:pauli-label-cube},
with each label in $\mathbb F_2^m$.
When the ambient dimension is $n$, we abbreviate
$\mathcal Z_s^{(n)}$ to $\mathcal Z_s$.

\begin{lemma}[Constrained Fourier cubes]
\label{lem:app-fourier-cubes}
For any complex function $h$ on $\mathbb F_2^m$ and $s\ge2$,
\[
 \|h\|_{U^s}^{2^s}
 =\sum_{\mathbf z\in\mathcal Z_s^{(m)}}
                  \prod_\omega\widehat h(z_\omega)^{[\omega]} .
\]
The space $\mathcal Z_s^{(m)}$ has dimension
$m(2^s-s-1)$. For $\mathbf z\in\mathcal Z_s^{(n)}$,
$E_x(\mathbf z)=\sum_\omega(-1)^{|\omega|}
\langle x,z_\omega\rangle_{\mathbb Z}$ is even.
\end{lemma}
\begin{proof}
Insert $h(y)=\sum_z\widehat h(z)(-1)^{z\cdot y}$ at every vertex
of the Gowers average. Orthogonality in the basepoint gives
$\bigoplus_\omega z_\omega=0$; orthogonality in each direction
gives $\bigoplus_{\omega:\omega_j=1}z_\omega=0$.
There are no remaining factors.
The $s+1$ constraint rows are independent: evaluate a linear
combination at the zero vertex and then at the $s$ coordinate
vertices. This proves the dimension.
Modulo two the signs in $E_x$ disappear, and its value is
$x\cdot\bigoplus_\omega z_\omega=0$.
\end{proof}

\begin{theorem}[Arbitrary pure-state signed identity]
\label{thm:app-general-gowers}
For any normalized $n$-qubit pure state, $f_\psi=\sqrt{2^n}\psi$,
and $s\ge2$, the functional
\[
 \mathcal W_s(\psi)=2^{-n}\sum_x
 \sum_{\mathbf z\in\mathcal Z_s}
       (-1)^{E_x(\mathbf z)/2}\prod_\omega a_{x,z_\omega}
\]
satisfies
$\mathcal W_s(\psi)=\|f_\psi\|_{U^{s+1}}^{2^{s+1}}$.
In particular $\mathcal W_2=2^{-n}F_2$.
\end{theorem}
\begin{proof}
The Pauli--Walsh identity in
Eq.~\eqref{eq:general-state-pauli-walsh} gives
$\widehat{D_xf_\psi}(z)=i^{-\langle x,z\rangle_{\mathbb Z}}a_{x,z}$.
All $a_{x,z}$ are real because the Paulis are Hermitian.
Consequently the conjugated product of these unphased coefficients is
$i^{-E_x}\prod_\omega a_{x,z_\omega}
=(-1)^{E_x/2}\prod_\omega a_{x,z_\omega}$.
Lemma~\ref{lem:app-fourier-cubes} makes the inner sum
$\|D_xf_\psi\|_{U^s}^{2^s}$.
Averaging over $x$ is precisely the derivative recursion for
$U^{s+1}$, valid for arbitrary complex functions, without a
constant-modulus assumption.
For $s=2$ the constraints force the four labels equal and $E_x=0$,
giving the claimed fourth-moment identity.
\end{proof}

\subsection{Support Normalization and Pauli Phase Corrections}

\begin{proposition}[Support normalization]
\label{prop:app-support-gowers}
In the setting of Lemma~\ref{lem:app-response}, use
the phase correction from
Eq.~\eqref{eq:rephased-pauli-response}:
\[
    \check a_{x,z}
    :=
    i^{-\langle x,z\rangle_{\mathbb Z}}a_{x,z},
    \qquad x\in V.
\]
Then
\[
 2^{-r(2^s-s-1)}
 \sum_{\mathbf z\in\mathcal Z_s}\prod_\omega
                       \check a_{x,z_\omega}^{[\omega]}
       =\|g_x\|_{U^s(\mathbb F_2^{n-r})}^{2^s}.
\]
The ambient signed functional is related to these sectors by
\[
 \mathcal W_s(U_\vartheta\psi)
 =2^{r(2^s-s-2)}
       \mathbb E_{x\in V}\check{\mathcal G}_{s,x}.
\]
\end{proposition}
\begin{proof}
The map $z\mapsto M^T(z+z_x)$ sends constrained physical tuples
onto constrained Walsh tuples. Constants cancel in each constraint,
whose row lengths are even. A linear right inverse gives a lift,
and the kernel has dimension $r(2^s-s-1)$, by the constraint rank
calculation applied to $\ker M^T$.
By Eq.~\eqref{eq:app-response},
\[
    \check a_{x,z}
    =
    \gamma_x(-1)^{(z+z_x)\cdot a}
    \widehat g_x(M^T(z+z_x)).
\]
The factors $\gamma_x$ cancel because the product has
equally many conjugated and unconjugated vertices.
The character factors cancel by the total-label
constraint. Thus the constrained product agrees with
the corresponding product of Walsh coefficients.
Equation~\eqref{eq:app-response} and Fourier orthogonality prove
the first identity.

The same cancellation shows that the ambient inner sum is
$2^{r(2^s-s-1)}\check{\mathcal G}_{s,x}$. Inaccessible $x$ contribute zero.
Multiplying the sum over $2^{n-r}$ accessible labels by $2^{-n}$
gives the second formula.
This also checks the normalization for proper affine support:
for one qubit at $s=3$, $\mathcal W_3(|0\rangle)=8$ whereas
$\mathcal W_3(|+\rangle)=1$, although every normalized support
sector is saturated. Ambient and support norms are distinct.
\end{proof}

\begin{proposition}[The Hermitian obstruction]
\label{prop:app-hermitian-obstruction}
The uncorrected Hermitian constrained product has the same value
as the rephased one for $s=2,3$, but can fail at $s=4$.
\end{proposition}
\begin{proof}
The possible one-coordinate bit patterns of a constrained tuple
are the binary code orthogonal to $1,\omega_1,\ldots,\omega_s$.
For $s=2$ there are two patterns, constant zero and constant one;
their alternating integer sums vanish.
For $s=3$ there are sixteen patterns: the values of the sixteen
affine Boolean functions of $\omega$. Their alternating sums
are $0,4,-4$. Thus $E_x$ is always divisible by four.
The reference characters and phases cancel as in the preceding
proposition.

For $s=4$ choose the pattern with ones at
$0110,0111,1001,1011,1101,1110$ and zeros elsewhere.
It satisfies each xor constraint but its alternating integer sum
is $-2$. The residual phase is therefore minus one.
More concretely, for $T|+\rangle$ in the $x=1$ sector,
both Hermitian responses are $1/\sqrt2$.
There are $2^{16-5}=2048$ constrained one-bit patterns.
Their uncorrected product sum is $2048/256=8$.
The signed count is $256$, giving corrected sum one, as required
for this quadratic phase derivative.
The signed count can also be checked without enumeration by
the Fourier-cube identity applied to
$g(0)=e(-1/8)$, $g(1)=e(1/8)$: its nonclassical degree is two,
so its $U^4$ power is one.
\end{proof}
\subsection{Hierarchy Criteria}
\begin{theorem}[Intrinsic and Restricted Hierarchy Criteria]
\label{thm:app-saturation}
Let $s\ge2$. For a unit-modulus phase $e(\theta)$,
$\|e(\theta)\|_{U^{s+1}}=1$ if and only if
$\deg_{\rm nc}\theta\le s$.
For a full-support diagonal phase state this is equivalent to
$k(U_\theta)\le s$.
For a general stabilizer probe, sector saturation characterizes
the degrees activated on its affine support; intrinsic level at
most $s$ implies saturation in every accessible sector, while
a nonsaturated sector certifies intrinsic level greater than $s$.
\end{theorem}
\begin{proof}
Every product in the Gowers average has modulus one.
The average equals one exactly when every product equals one:
its real part is at most one, with equality only at one.
This says all additive $(s+1)$-fold phase differences vanish,
which is the definition of nonclassical degree at most $s$.
The normal form \cite{TaoZiegler2012} and diagonal hierarchy
classification \cite{Cui2017} identify that degree with the
maximum weight of a nonconstant monomial in the reduced phase polynomial.
On full support, every first derivative has degree at most $s-1$
exactly when the original phase has degree at most $s$.
A full-support stabilizer contributes only a diagonal Clifford
phase, which does not change these conclusions for $s\ge2$.
On proper support only the restrictions $g_x$ enter.
Their degrees cannot exceed the original degree minus one;
they may be strictly smaller because restriction can remove terms.
Thus the converse there concerns the restricted hierarchy level in
Definition~\ref{def:activated-level}. At the scalar Clifford boundary the identified
label remains the class $k\le2$.
The example in Proposition~\ref{prop:app-support-gowers} proves
that the higher ambient functionals are not Clifford-invariant
magic monotones.
\end{proof}

\section{Affine Gowers Decomposition and Stabilizer-Probe Completeness}
\label{app:affine-gowers}
\newcommand{\gbinom}[2]{\genfrac{[}{]}{0pt}{}{#1}{#2}_2}

The results in this appendix hold for arbitrary
$\vartheta:\F_2^n\to\mathbb R/\mathbb Z$ unless a dyadic or Boolean
hypothesis is stated explicitly. They do not use
Theorem~\ref{thm:affine-hierarchy-identifiability}.

\subsection{The global diagonal Clifford extension}
\label{app:stabilizer-extension}

Here we justify the extension used in
Proposition~\ref{prop:stabilizer-phase-reduction}. By
Lemma~\ref{lem:app-response}, the computational-basis support of a pure
stabilizer state is $A=a+V$, with constant magnitude on $A$.
Extend a basis of $V$ to a basis of $\F_2^n$, and let $T$ be the resulting
invertible matrix. The permutation
\[
 C|b\rangle=|T^{-1}(b+a)\rangle
\]
is implemented by $X$ gates and CNOT gates and is therefore Clifford.
The state $C|\psi\rangle$ has support
$\F_2^q\times\{0\}^{n-q}$ and factors as
$|\psi_q\rangle\otimes|0\rangle^{\otimes(n-q)}$. Projecting its
stabilizer labels to the first $q$ qubits gives a pure full-support
stabilizer state $|\psi_q\rangle$.

For completeness, the quadratic phase normal form of
Dehaene--De Moor \cite{DehaeneDeMoor2003}, in the nonclassical convention
of Labib \cite{Labib2022}, can be integrated directly from the
eigenrelations. Full support makes the $X$-projection of the stabilizer
label space surjective. Choose labels $(e_i,z_i)$ and write
$\psi_q(e_i)/\psi_q(0)=i^{t_i}$, $t_i\in\mathbb Z_4$. The eigenrelation
gives, at every $y$,
\[
 \frac{\psi_q(y+e_i)}{\psi_q(y)}
     =i^{t_i}(-1)^{z_i\cdot y}.
\]
Applying this ratio twice implies $(z_i)_i=t_i\bmod2$.
Commutation implies $(z_i)_j=(z_j)_i$ for $i\ne j$.
Set $\kappa_{ij}=(z_i)_j$ and
\[
 Q(y)=\sum_i\frac{t_i y_i}{4}
           +\sum_{i<j}\frac{\kappa_{ij}y_iy_j}{2}.
\]
The ratio $e(Q(y+e_i)-Q(y))$ is exactly the preceding edge ratio.
Since the binary cube is connected, $e(Q(y))$ equals the stabilizer
phase up to one constant. Thus
$|\psi_q\rangle=e^{i\gamma}D_q|+\rangle^{\otimes q}$, where
$D_q$ is a product of $S_i^{t_i}$ and $\mathrm{CZ}_{ij}^{\kappa_{ij}}$.
Consequently,
\[
 D=C^\dagger(D_q\otimes I)C
\]
is Clifford. It is diagonal because conjugating a diagonal matrix by
a computational-basis permutation preserves diagonality. Its action
on $|A\rangle$ gives $|\psi\rangle$ up to the same constant.
For $q=0$, take $D_q=1$.

For arbitrary diagonal $U$, commutation gives
$U|\psi\rangle=e^{i\gamma}D\,U|A\rangle$.
For each Hermitian Pauli $P$, $D^\dagger P D=\pm P'$ for a uniquely
determined Pauli label $P'$. Thus squared expectation values are
permuted. This proves all integer moment equalities in
Eq.~\eqref{eq:stabilizer-probe-moment-reduction}; the same argument
also gives equality of any magnitude moment with positive real
exponent where defined.

This reduction uses the stabilizer hypothesis. For example, on one
qubit the identity gate gives $F_2=2$ on $|+\rangle$ but $F_2=3/2$ on
the nonstabilizer state $T|+\rangle$, although both supports are full.

\subsection{Affine incidence inversion and closed reconstruction}
\label{app:affine-inversion}

For a nonempty flat $B$, the definition
in Eq.~\eqref{eq:affine-exact-hull-primitive} is independent of any
containing flat. If its direction space has positive dimension, a
spanning triple contains a nonzero $h_i$. Translation of the basepoint
by $h_i$ conjugates its summand: it permutes cube vertices and
reverses their parity. Hence summing over basepoints makes
$P_\vartheta(B)$ real. The point contribution is one because the only
direction triple is $(0,0,0)$ and all four phase factors cancel their
four conjugates. The contribution need not be positive: for example the
CCZ cube contribution is $-1344$.

The unique-hull partition proves
Eq.~\eqref{eq:primitive-decomposition} for all dimensions. For flats
$C\subseteq B$, choose an origin in $C$. The interval of intermediate
flats is then the lattice of subspaces of $V_B/V_C$. Let
\[
 \gbinom{s}{k}=\prod_{i=0}^{k-1}
                       \frac{2^{s-i}-1}{2^{k-i}-1}
\]
be the binary Gaussian coefficient, with value zero outside
$0\le k\le s$. It counts $k$-dimensional subspaces.
The standard subspace-lattice M\"obius coefficient
\cite[Example 3.10.2]{Stanley2011EC} depends only on
$r=\dim B-\dim C$ and is
\[
 \mu(C,B)=(-1)^r2^{r(r-1)/2}.
\]
Indeed, the recurrence
$ \gbinom{r}{k}=\gbinom{r-1}{k-1}+2^k\gbinom{r-1}{k}$ gives
\[
 \sum_{k=0}^r \gbinom{r}{k}(-1)^k2^{k(k-1)/2}=0
 \qquad(r\ge1):
\]
after shifting the index in the first summand of the recurrence,
the two sums cancel term by term. Together with $\mu(C,C)=1$ this
is precisely the defining incidence-inverse recurrence.
It proves Eq.~\eqref{eq:affine-primitive-inversion}, including all
degenerate-direction contributions.

A closed formula follows by substituting that inversion into
Eq.~\eqref{eq:primitive-decomposition}. A fixed $j$-flat $C\subseteq A$
is contained in $ \gbinom{q-j}{k}$ flats of dimension $j+k$ in $A$:
these correspond to subspaces of $V_A/V_C$, with no coset factor.
For $q=\dim A\ge3$,
\begin{equation}
 \begin{aligned}
 G_\vartheta(A)
 &=\sum_{j=0}^3 c_{q,j}
       \sum_{\substack{C\subseteq A\\\dim C=j}}G_\vartheta(C),\\
 c_{q,j}
 &=\sum_{k=0}^{3-j}(-1)^k2^{k(k-1)/2}\gbinom{q-j}{k} .
 \end{aligned}
 \label{eq:affine-closed-reconstruction}
\end{equation}
Writing $N=2^q$, the coefficients reduce to
\begin{equation}
 \begin{aligned}
 c_{q,0}&=-\frac{(N-2)(N-4)(N-8)}{21},\\
 c_{q,1}&=\frac{(N-4)(N-8)}{12},\\
 c_{q,2}&=2-\frac N4,\qquad c_{q,3}=1 .
 \end{aligned}
 \label{eq:affine-reconstruction-coefficients}
\end{equation}
These expressions follow by inserting the products defining
$ \gbinom{q-j}{k}$ for $k\le3$ and collecting terms.
At $q=3$ only $c_{q,3}=1$ survives. At $q=4$ the vector is
$(-64,8,-2,1)$. Dividing by $|A|^4$ and using
$G(C)=2^{4\dim C}\rho(C)$ gives
\begin{equation}
 \begin{aligned}
 \rho_\vartheta(A)
 &=\frac1{16}\sum_{\substack{C\subset A\\\dim C=3}}\rho_\vartheta(C)
 -\frac1{128}\sum_{\substack{C\subset A\\\dim C=2}}\rho_\vartheta(C)\\
 &\quad+\frac1{512}\sum_{\substack{C\subset A\\\dim C=1}}\rho_\vartheta(C)
 -\frac1{64}.
 \end{aligned}
 \label{eq:affine-four-flat-consistency}
\end{equation}

These relations are exact constraints on a complete response function.
The inversion does not characterize which arbitrary arrays of
small-flat values can be realized by one phase. Nor does algebraic
reconstruction reduce the cost of measuring a higher-dimensional
response if its many small subflats must first be measured.

\subsection{Uniform conditioning of response extension}
\label{app:affine-stability}

\begin{proposition}[Uniform response-extension bound]
\label{prop:affine-response-stability}
For arbitrary phases $\vartheta,\eta$, if
$|\rho_\vartheta(B)-\rho_\eta(B)|\le\varepsilon$ on every labelled
line, plane, and cube, then for every pure stabilizer state $|\psi\rangle$,
\begin{equation}
 \frac{|F_2(U_\vartheta|\psi\rangle)
       -F_2(U_\eta|\psi\rangle)|}{2^n}
 \le\frac{134}{21}\,\varepsilon .
 \label{eq:affine-response-stability}
\end{equation}
\end{proposition}

\begin{proof}
We prove Proposition~\ref{prop:affine-response-stability}.
The number of $j$-flats in a $q$-flat is
$2^{q-j}\gbinom{q}{j}$. Point responses of two phases agree exactly.
For $q\ge3$, the triangle inequality in
Eq.~\eqref{eq:affine-closed-reconstruction} therefore gives
\[
 |\rho_\vartheta(A)-\rho_\eta(A)|\le L_q\varepsilon,
\]
where
\begin{equation}
 L_q=\sum_{j=1}^3
       |c_{q,j}|\,2^{4(j-q)}\,2^{q-j}\gbinom{q}{j} .
 \label{eq:affine-extension-row-sum}
\end{equation}
Substitution of Eq.~\eqref{eq:affine-reconstruction-coefficients}
gives
\begin{equation}
 \begin{aligned}
 L_q
 &=\frac{64}{21}(1-N^{-1})(1-2N^{-1})(1-4N^{-1})\\
 &\quad+\frac83(1-N^{-1})(1-2N^{-1})(1-8N^{-1})\\
 &\quad+\frac23(1-N^{-1})(1-4N^{-1})(1-8N^{-1}).
 \end{aligned}
 \label{eq:affine-extension-bound-exact}
\end{equation}
All factors lie in $[0,1)$ for $N\ge8$ except possible zero factors,
so $L_q<64/21+8/3+2/3=134/21$.
In particular $L_3=1$, $L_4=205/64$, and
$\lim_{q\to\infty}L_q=134/21$. For $q\le2$ the hypothesis itself
gives the bound, with zero error at $q=0$.
Phase reduction then proves it for every pure stabilizer input.
\end{proof}
The row sum is exact for the linear map acting on unrestricted
small-flat error arrays: choose each error with the sign of its
coefficient. Physical response arrays satisfy further phase
compatibility constraints, so this calculation does not assert
that $134/21$ is optimal for pairs of diagonal gates.

\subsection{Response symmetries and an additional ambiguity}
\label{app:affine-kernel}

Adding a global diagonal-Clifford phase preserves every response by
Clifford invariance and commutation. Complex conjugation also preserves
every response: it conjugates all Gowers summands and the total is
real. Neither fact gives a complete description of response
equivalence.

There is a complete answer in the half-valued subclass.
\begin{lemma}[Half-valued response kernel]
\label{lem:affine-half-kernel}
For Boolean $F,H:\F_2^n\to\F_2$, the phases $F/2,H/2$ give the same
labelled affine $F_2$ response function if and only if
$\deg(F\oplus H)\le2$.
\end{lemma}
\begin{proof}
Every flat of dimension at most two has a Clifford half phase, so its
response is $2^n$. On a cube $C$, the contribution is
$1344(-1)^{\sigma_3(F;C)}$, where
$\sigma_3(F;C)$ is the XOR of the eight Boolean values.
This is also the half-phase case of
Lemma~\ref{lem:app-cube-transfer}. Equal cube responses thus give
$\sigma_3(F\oplus H;C)=0$ for every cube.
Third Boolean differences with dependent directions vanish identically;
with independent directions they are exactly these cube parities.
Vanishing of all third differences is equivalent to Boolean degree
at most two. To see the converse implication on coefficients directly,
any higher-order difference is a further difference of a third one;
evaluation at zero in coordinate directions extracts every ANF
coefficient of degree at least three.
Conversely, a Boolean phase of degree at most two divided by two is
diagonal Clifford. Phase multiplication therefore preserves all
responses. For $n<3$ every Boolean function already has degree at
most two.
\end{proof}

We now exhibit an additional ambiguity beyond
diagonal-Clifford multiplication and complex conjugation.
On three qubits, write $x=b_1$, $y=b_2$, $z=b_3$, and set
\begin{equation}
    \vartheta=\frac{xy}{8}+\frac{xz}{4},
    \qquad
    \eta=\vartheta+\frac{xyz}{2}.
    \label{eq:affine-additional-kernel}
\end{equation}
On every line or plane the difference is a half-valued quadratic
phase, so the responses agree. The only affine three-flat is the
whole binary cube. By Lemma~\ref{lem:app-cube-transfer},
\[
 P_\vartheta(\F_2^3)
 =192\sum_{\ell\ne0}\cos(2\pi W_\ell(\vartheta)).
\]
Ordering vertices by $x+2y+4z$, the integer numerator table $8\vartheta$
is $(0,0,0,1,0,2,0,3)$. Its seven Walsh contrasts, ordered by the
nonzero character labels $1,\ldots,7$, are
\[
 (-6,-2,2,-4,4,0,0).
\]
Their cosines at angles $\pi W/4$ are
$(0,0,0,-1,-1,1,1)$ and sum to zero.
Thus $P_\vartheta(\F_2^3)=0$.
Adding $xyz/2$ reverses the cube contribution and hence leaves it zero.
All proper contributions agree by recursion, so the full cube response
agrees as well. Line--plane--cube completeness
(Theorem~\ref{thm:affine-three-skeleton}) and phase reduction give
every claimed three-qubit stabilizer response equality.

For $n>3$, let $\pi$ project onto the first three coordinates.
On a cube $C$ with $\operatorname{rank}(\pi|_{V_C})<3$, the restriction
of $xyz\circ\pi$ has Boolean degree at most two, so its half-valued
phase is Clifford. If that rank is three, $\pi$ is an affine
bijection from $C$ onto $\F_2^3$, and
$P_\vartheta(C)=P_\vartheta(\F_2^3)=0$. In either case the cube
responses agree; the same degree argument handles all lines and
planes. Completeness gives equality on all higher flats and all pure
stabilizer inputs.

Both phases have hierarchy level four, due to the reduced term $xy/8$.
Their difference is $xyz/2$, of level three. Their sum is
$xy/4+xz/2+xyz/2$, also of level three. Therefore the gates are related
by neither diagonal-Clifford multiplication nor conjugation followed
by diagonal-Clifford multiplication, even allowing global phase.
This is an explicit additional ambiguity, not a classification of
the general kernel and not a cross-level counterexample.

\subsection{The general order incidence identity}
\label{app:general-gowers-skeleton}

The incidence argument extends to any Gowers order, independently
of Pauli moments. For $r\ge1$ and any
$h:\F_2^n\to\mathbb C$, define
\[
 G_h^{(r)}(A):=|A|^{r+1}\|h|_A\|_{U^r}^{2^r}.
\]
Its expansion uses one basepoint and $r$ directions. Group its terms
by $B=b+\operatorname{span}\{h_1,\ldots,h_r\}$, defining a contribution
$P_h^{(r)}(B)$ with exactly that hull. Then
\begin{equation}
 G_h^{(r)}(A)
   =\sum_{\substack{B\subseteq A\\\dim B\le r}}P_h^{(r)}(B).
 \label{eq:general-gowers-skeleton}
\end{equation}
The point contribution is $|h(b)|^{2^r}$.
The same incidence inverse recovers each contribution from all subflats
of dimension at most $r$. For $q\ge r$, the closed reconstruction
coefficient of a $j$-flat is
\[
 c_{q,j}^{(r)}
 =\sum_{k=0}^{r-j}(-1)^k2^{k(k-1)/2}\gbinom{q-j}{k} .
\]
These statements follow from the same unique-hull partition and
interval count as in Appendix~\ref{app:affine-inversion}.
They are identities for Gowers functionals; no relation to
$F_\alpha$ for $\alpha>2$ or to a magic monotone is inferred.

\bibliographystyle{quantum}
\bibliography{reference}

\end{document}